\IfFormatAtLeastTF{2023-06-01}{\let\REVkernelLabel\label}{}
\documentclass[aps,prl,reprint,superscriptaddress,amsmath,amssymb,floatfix]{revtex4-2}
\usepackage[T1]{fontenc}
\usepackage{lmodern}
\usepackage{bm,mathtools,graphicx,xcolor,mathrsfs,needspace}
\makeatletter
\IfFormatAtLeastTF{2023-06-01}{\let\label\REVkernelLabel\let\ltx@label\label}{}
\makeatother
\usepackage{booktabs,array,xurl,placeins}
\newcommand{\Tr}{\operatorname{Tr}}
\usepackage[colorlinks=true,citecolor=blue!50!black,linkcolor=blue!50!black,urlcolor=blue!50!black]{hyperref}
\newcommand{\SMsec}[1]{SM Sec.~\ref{SM-#1}}
\graphicspath{{figures/}}
\DeclareRobustCommand{\ii}{\mathrm i}
\DeclareRobustCommand{\dd}{\mathrm d}
\DeclareRobustCommand{\cK}{\mathcal{K}}
\DeclareRobustCommand{\cH}{\mathcal H}
\DeclareRobustCommand{\cG}{\mathcal G}
\DeclareRobustCommand{\bq}{\bm q}
\DeclareRobustCommand{\bd}{\bm d}
\DeclareRobustCommand{\DD}{Q_{\mathrm{DD}}}
\DeclareRobustCommand{\blueheading}[1]{\textcolor{blue!65!black}{#1}}
\begin{document}
\makeatletter
\let\originaladdcontentsline\addcontentsline
\renewcommand{\addcontentsline}[3]{\def\tempa{#1}\def\tempb{toc}\ifx\tempa\tempb\else\originaladdcontentsline{#1}{#2}{#3}\fi}
\makeatother
	\title{Probing Gerbe Topology through Third-Order Current Injection in Four Dimensions}
	\author{Yan-Qing Zhu}
	\email{zhuyq1992@gmail.com}
	\affiliation{Key Laboratory of Atomic and Subatomic Structure and Quantum Control (Ministry of Education), Guangdong Basic Research Center of Excellence for Structure and Fundamental Interactions of Matter, School of Physics, South China Normal University, Guangzhou 510006, China}
	\affiliation{Guangdong Provincial Key Laboratory of Quantum Engineering and Quantum Materials, Guangdong-Hong Kong Joint Laboratory of Quantum Matter, Frontier Research Institute for Physics, South China Normal University, Guangzhou 510006, China}
	\affiliation{CFisUC, Department of Physics, University of Coimbra, Rua Larga, 3004-516 Coimbra, Portugal}
	
	\author{Giandomenico Palumbo}
	\email{giandomenico.palumbo@gmail.com}
	\affiliation{CFisUC, Department of Physics, University of Coimbra, Rua Larga, 3004-516 Coimbra, Portugal}
	\date{\today}
	
	\begin{abstract}
		We show that third-order coherent current injection provides a direct probe of gerbe topology via a geometric channel requiring at least four independent parameter dimensions. Interference between one- and two-quantum transitions yields a fully antisymmetric real part of the injection tensor probing a gauge-invariant, spectrally weighted interband three-form flux through resonant shells. For chiral three-band tensor monopoles, this three-form is proportional to the gerbe curvature, yielding the quantized Dixmier--Douady (DD) charge from either absorption channel of the lowest band after normalization by a factor depending only on the driving frequencies, without frequency integration. In a four-band model, the response can be reversed by changing the filling or canceled through spectral tuning at fixed band projectors and their topological charges. We construct a two-dimensional Lieb lattice with two periodic control parameters supporting a single tensor monopole in a nonorientable four-dimensional Brillouin zone. We propose extracting its local DD charge from two physical currents in cold atoms using a lattice-dependent projection factor and validate population-based current reconstruction through finite-pulse simulations.
	\end{abstract}
	\maketitle
	
	\blueheading{\emph{Introduction.---}}
	Quantum geometry characterizes Bloch states beyond their energy
	spectra~\cite{Provost1980,Berry1984}.
	The quantum metric and Berry curvature, encoded in the quantum
	geometric tensor, govern dynamical and optical phenomena and can
	be probed through periodic driving and
	spectroscopy~\cite{OzawaGoldman2018,TranGoldman2017,OzawaGoldman2019},
	optical conductivity and magnetic circular
	dichroism~\cite{Ghosh2024,Bac2025}, with both accessed in artificial
	quantum systems~\cite{TanMetric2019,YuQGT2020}.
	Nonlinear optics reveals additional interband
	geometry~\cite{MorimotoNagaosa2016,YangLiu2014}, such as rank-four
	Hermitian curvature in third-order photovoltaic Hall
	responses~\cite{Ahn2022}.
	Distinct response channels thus probe different geometric
	structures, including higher-form geometry~\cite{Bzdusek2026}.
	
	Interference between one- and two-photon transitions produces
	third-order current injection~\cite{Aversa1994,Aversa1995},
	theoretically studied~\cite{Atanasov1996,Rioux2011,Muniz2014}
	and experimentally demonstrated~\cite{Hache1997,Fraser1999,SunGraphene2010,Bas2015}
	in semiconductors, graphene, and topological insulators, including
	three-color excitation.
	Related phenomena include nonlinear responses of Dirac and Weyl
	systems~\cite{Parker2019,Cheng2020}, quantum-geometric
	transport~\cite{LiQuadrupole2024,LiuQuadrupole2025}, and topological
	harmonic generation~\cite{Kruk2019,Smirnova2019}.
	Cyclic interband products also enter bicircular
	photocurrents~\cite{Ikeda2023,Ikeda2024,Guo2025} and projector-based
	response theory~\cite{GuoProjector2025}.
	
	In 3D multigap insulators, interband torsion is linked to quantized
	frequency-integrated shift responses and Chern--Simons
	invariants~\cite{Jankowski2024,JankowskiHopf2024}.
	Gerbe invariants can be probed through magnetoelectric and shift
	responses~\cite{Jankowski2026} and frequency-integrated optical
	chirality dichroism~\cite{JankowskiChirality2026}.
	In 4D, tensor monopoles are local sources of gerbe curvature,
	characterized by a Kalb--Ramond two-form connection and a
	Dixmier--Douady (DD) charge~\cite{PalumboGoldman2018,PalumboGoldman2019}.
	Such nodes support unconventional semimetals, parity magnetic
	responses, and negative
	magnetoresistance~\cite{ZhuGoldmanPalumbo2020,DingZhu2020}.
	
	Higher-dimensional topology provides parent descriptions of
	lower-dimensional phases~\cite{QiHughesZhang2008,ZhuPRL2022}
	and is accessible through tunable couplings and synthetic
	dimensions~\cite{ZhangZhuAdvPhys2018,CooperDalibardSpielman2019,GoldmanBudichZoller2016,OzawaPhotonics2019,OzawaPrice2019}.
	4D Hall physics has been realized via topological
	pumping~\cite{Lohse2018,Zilberberg2018} and internal-state synthetic
	dimensions~\cite{Bouhiron2024}.
	Tensor monopoles have been realized in superconducting, diamond,
	and acoustic systems~\cite{Tan2021,ChenScience2022,MoAcoustic2025},
	and Floquet tensor monopoles in electric circuits~\cite{Yuan2026}.
	Parity magnetic responses have also been explored in quantum
	simulation~\cite{ZhangParity2024}.
	The quantized circular photogalvanic effect (CPGE) in Weyl
	semimetals exemplifies the extraction of topological charges
	through current injection at fixed frequency~\cite{deJuan2017}.
	This raises the broader question of how higher-form quantum
	geometry and topology manifest in nonlinear current responses
	in higher dimensions.
	
	We show that the fully antisymmetric real part of the third-order
	coherent injection tensor probes a gauge-invariant, spectrally
	weighted interband three-form flux in 4D.
	For chiral three-band tensor monopoles, either absorption channel
	from the lowest band yields the quantized DD charge after
	normalization by a factor determined solely by the driving
	frequencies, without frequency integration.
	A four-band model reveals response reversal and cancellation
	at fixed band projectors and nonzero DD charges.
	We construct a 2D Lieb lattice with two periodic control
	parameters, whose momentum--parameter
	glides~\cite{Chen2022,ZhangKNS2023,HuRP22024}
	define a symmetry-reduced nonorientable 4D Brillouin zone (BZ),
	given by the product of two Klein bottles $K^2\times K^2$,
	hosting a single tensor monopole without the
	signed-charge cancellation constraint of orientable BZs.
	We propose extracting its local DD charge from two physical
	currents via atomic center-of-mass (COM) motion or
	band-population-based current reconstruction.
	Microscopic response calculations verify the sum rule, while
	time-dependent Schr\"odinger equation (TDSE) simulations validate
	the population-based readout.

\begin{figure}[t]
		\centering
		\includegraphics[width=0.9\columnwidth]{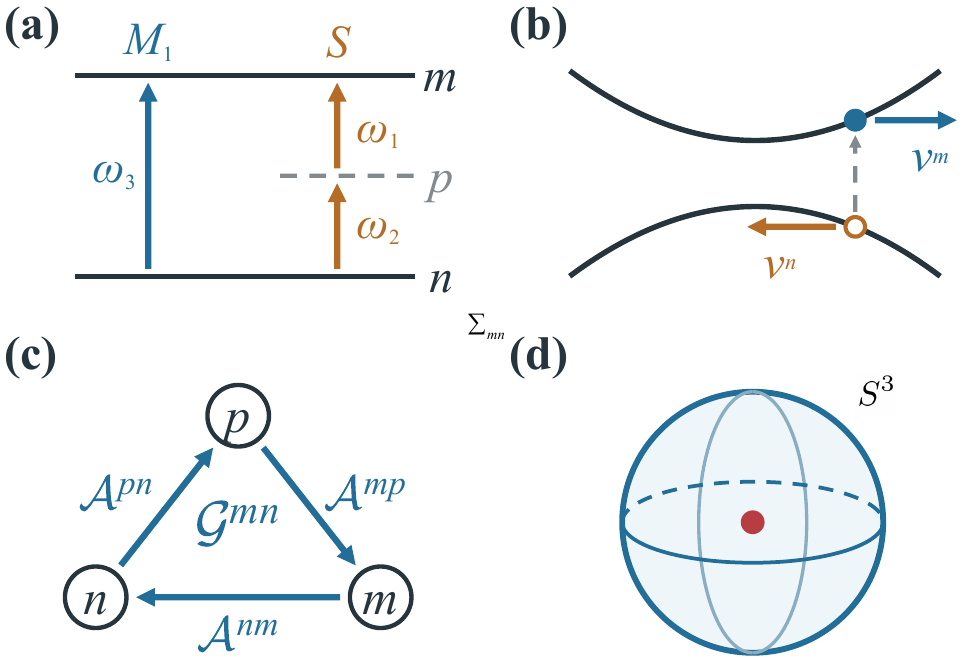}
		\caption{\textbf{From current injection to geometric flux.}
			(a) Interference between one- and two-quantum transitions
			with $\omega_3=\omega_1+\omega_2$ (one sequential ordering shown).
			(b) Population transfer changes the group velocity, giving
			rise to coherent current injection.
			(c) Cyclic interband Berry connections underlying the
			spectrally weighted three-form $\cG^{mn}$.
			(d) Three-form flux through a resonant shell
			$\Sigma_{mn}\simeq S^3$, defined by $\Delta_{mn}=\omega_3$,
			enclosing a tensor monopole in 4D.}
		\label{fig:general52}
	\end{figure}

	\blueheading{\emph{Probing three-form geometry through current injection.---}}
	Consider a nondegenerate $N$-band Hamiltonian
	$H(\bq)|u_n\rangle=E_n|u_n\rangle$ in four momentum or
	control coordinates $\bq$.
	We drive three coordinates $(\mu_1,\mu_2,\mu_3)
	=(\nu,\rho,\sigma)$ at frequencies $\omega_{1,2,3}$
	and probe the response along $\mu$
	[Fig.~\ref{fig:general52}(a,b)].
	The driven Hamiltonian is $H(t)=H[\bq+\bm\alpha(t)]$,
	with $\bm\alpha(t)=\sum_{j=1}^3
	A_j\bm e_{\mu_j}\cos(\omega_jt-\varphi_j)$,
	where $\bm e_\mu$ is the basis vector along $q^\mu$.
	The drives represent momentum shifts induced by electromagnetic
	or inertial forces, or modulations of synthetic parameters.
	We take $\omega_3=\omega_1+\omega_2$,
	$\omega_1\ne\omega_2$, and $\omega_j>0$, with Fourier
	amplitudes $\alpha_j=(A_j/2)e^{\ii\varphi_j}$ and
	$\hbar=1$ hereafter.
	
	Absorption of one quantum at $\omega_3$ or two at $\omega_1,\omega_2$ connects the same initial and final bands $n,m$. The transition amplitudes $M_1^{mn},M_2^{mn}$ interfere~\cite{Atanasov1996,Rioux2011,Fraser1999,Guo2025}, with relative phase $\varphi_1+\varphi_2-\varphi_3$. For $\Delta_{mn}=E_m-E_n$, the selected third-order rate is $\Gamma_{m\leftarrow n}^{(3)}=4\pi\delta(\Delta_{mn}-\omega_3)\operatorname{Re}[(M_1^{mn})^*M_2^{mn}]$. See Supplemental Material (SM)~\cite{Suppl} for the derivation. We define the local observable $j_\mu(\bq)=\langle\partial_\mu H\rangle_{\bq}$ (particle current for momentum coordinates and generalized response for control parameters) and $J_\mu=\int_{\bq}j_\mu$, with $\int_{\bq}=\int_{\mathcal U}\dd^4q/(2\pi)^4$. Each transition changes the band expectation value by $\partial_\mu\Delta_{mn}$, giving the integrated injection rate
	\begin{equation}
		\begin{aligned}
			\dot J_\mu^{(3)}&=\int_{\bq}\sum_{n\to m}(\nu_n-\nu_m)
			(\partial_\mu\Delta_{mn})\Gamma_{m\leftarrow n}^{(3)}\\
			&=\operatorname{Re}[\eta_{\mu;\nu\rho\sigma}^{(3)}
			\alpha_1^\nu\alpha_2^\rho(\alpha_3^\sigma)^*],
		\end{aligned}
		\label{eq:current91}
	\end{equation}
	where $\nu_n$ is the initial occupation and $n\to m$
	denotes absorption.
	For a fixed drive configuration (no sum over input indices),
	coherent-control perturbation theory gives
	$M_1^{mn}=V_\sigma^{mn}\alpha_3^\sigma$ and
	$M_2^{mn}=\alpha_1^\nu\alpha_2^\rho
	(W_{\nu\rho}^{mn}-S_{\nu\rho}^{mn})$,
	where $V_\mu=\partial_\mu H$,
	$W_{\nu\rho}=\partial_\nu\partial_\rho H$,
	and $mn$ labels band matrix elements.
	The kernel $S$ includes both virtual-transition time orderings
	[Fig.~\ref{fig:general52}(a)]~\cite{Suppl,NoteVirtual132}.
	
	We form the fully antisymmetric combination of the injection rates. At zero relative phase, the selected third-order rate for each drive configuration is $\dot J_{\mu;\nu\rho\sigma}^{(3)}=|\alpha_1\alpha_2\alpha_3|\operatorname{Re}\eta_{\mu;\nu\rho\sigma}^{(3)}$. Summing over the four response components and the six permutations of the input indices for each component, we define
	\begin{equation}
		\begin{aligned}
			\cK_{\rm full}^{(3)}&=-\frac{(2\pi)^4}{4\pi}
			\epsilon^{\mu\nu\rho\sigma}
			\frac{\dot J_{\mu;\nu\rho\sigma}^{(3)}}{|\alpha_1\alpha_2\alpha_3|}\\
			&=-\frac{(2\pi)^4}{4\pi}\operatorname{Re}[\epsilon^{\mu\nu\rho\sigma}\eta_{\mu;\nu\rho\sigma}^{(3)}].
		\end{aligned}
		\label{eq:fullInjection133}
	\end{equation}
	Here $\epsilon^{\mu\nu\rho\sigma}$ is the Levi--Civita symbol with $\epsilon^{1234}=1$. Full antisymmetrization requires four distinct parameter
	directions, giving 24 signed response terms in 4D and a vanishing response in lower dimensions. The normalization removes the phase-space and golden-rule prefactors.
	
	In the microscopic expression for Eq.~\eqref{eq:fullInjection133}, antisymmetrization cancels the direct quadratic contribution since $W_{\nu\rho}=W_{\rho\nu}$. On resonance, the terms with intermediate bands $p=n,m$ cancel in the real antisymmetric part for each output $\mu$~\cite{Suppl}. The remaining integrand for each transition is $(\nu_n-\nu_m)\delta(\Delta_{mn}-\omega_3)\operatorname{Re}[\epsilon^{\mu\nu\rho\sigma}T_{\mu;\nu\rho\sigma}^{mn}]$, with $T_{\mu;\nu\rho\sigma}^{mn}=(\partial_\mu\Delta_{mn})V_\sigma^{nm}S_{\nu\rho}^{mn}$.
	Using $\mathcal A^{mn}=\ii\langle u_m|\dd u_n\rangle$ and
	$V_\mu^{mn}=\ii\Delta_{mn}\mathcal A_\mu^{mn}$ for $m\ne n$, we obtain the on-shell identity
	\begin{subequations}\label{eq:generalform52}
		\begin{align}
			&\operatorname{Re}\!\left[
			\epsilon^{\mu\nu\rho\sigma}T_{\mu;\nu\rho\sigma}^{mn}
			\right]\dd^4q
			=\dd\Delta_{mn}\wedge\cG^{mn},\\
			&\cG^{mn}=\operatorname{Re}\!\left[
			\ii\sum_{p\ne n,m}w^{mnp}
			\mathcal A^{nm}\wedge\mathcal A^{mp}\wedge\mathcal A^{pn}
			\right].
		\end{align}
	\end{subequations}
	For off-resonant intermediate states, the real spectral weight is $w^{mnp}=\Delta_{mn}\Delta_{mp}\Delta_{pn}(\omega_2-\omega_1)/[(\Delta_{pn}-\omega_2)(\Delta_{pn}-\omega_1)]$. Bloch phases cancel around the loop $n\to p\to m\to n$ [Fig.~\ref{fig:general52}(c)], making $\mathcal{G}^{mn}$ a gauge-invariant three-form of spectrally weighted interband torsion. Unlike the rank-four geometry of third-order Hall responses~\cite{Ahn2022}, the fourth index arises from the gap gradient. The response requires at least three bands, distinct lower frequencies, and off-resonant intermediate states.
	
	Using Eq.~\eqref{eq:generalform52}, the resonance integral reduces to a three-form flux [Fig.~\ref{fig:general52}(d)]:
	\begin{equation}
		\cK_{\rm full}^{(3)}=\sum_{n\to m}(\nu_n-\nu_m)\int_{\Sigma_{mn}}\cG^{mn}.
		\label{eq:fullStat129}
	\end{equation}
	Here $\Sigma_{mn}$ is a complete regular resonant shell
	$\Delta_{mn}=\omega_3$, oriented by increasing gap, with constant
	occupations~\cite{Suppl}. Eq.~\eqref{eq:fullStat129} does not
	require chiral symmetry. For the three- and four-band tensor monopole
	models studied below, we establish
	\begin{equation}
		\cG^{mn}\big|_{\Sigma_{mn}}
		=\gamma^{mn}\cH^{(n)}\big|_{\Sigma_{mn}},
		\label{eq:criterion63}
	\end{equation}
	where $\cH^{(n)}=\dd B^{(n)}$ is the independently defined,
	closed, gauge-invariant tensor Berry curvature of band $n$,
	with local potentials $B^{(n)}$, and $\gamma^{mn}$ is constant
	on the resonant shell.
	Independent algebraic and tensor-gauge derivations reduce
	both forms, up to their respective coefficients, to the
	same Chern--Simons three-form, made invariant under
	Bloch rephasing by a specified reference orbital~\cite{Suppl}.
	For closed, consistently oriented shells homologous to a
	linking three-sphere $S^3$, the DD charge
	$Q_{\rm DD}^{(n)}=(2\pi^2)^{-1}
	\int_{S^3}\cH^{(n)}\in\mathbb Z$ gives
	\begin{equation}
		\cK_{\rm full}^{(3)}=2\pi^2\sum_{n\to m}
		(\nu_n-\nu_m)\gamma^{mn}Q_{\rm DD}^{(n)}.
	\end{equation}
	Under this condition, the sum rule extracts the lowest-band charge for nonzero total spectral weight, or a weighted sum of
	charges for multiple occupied bands. In more general multiband systems, spectral weights may vary along the resonant shell.

	\begin{figure}[!tb]
		\centering
		\includegraphics[width=1\columnwidth]
		{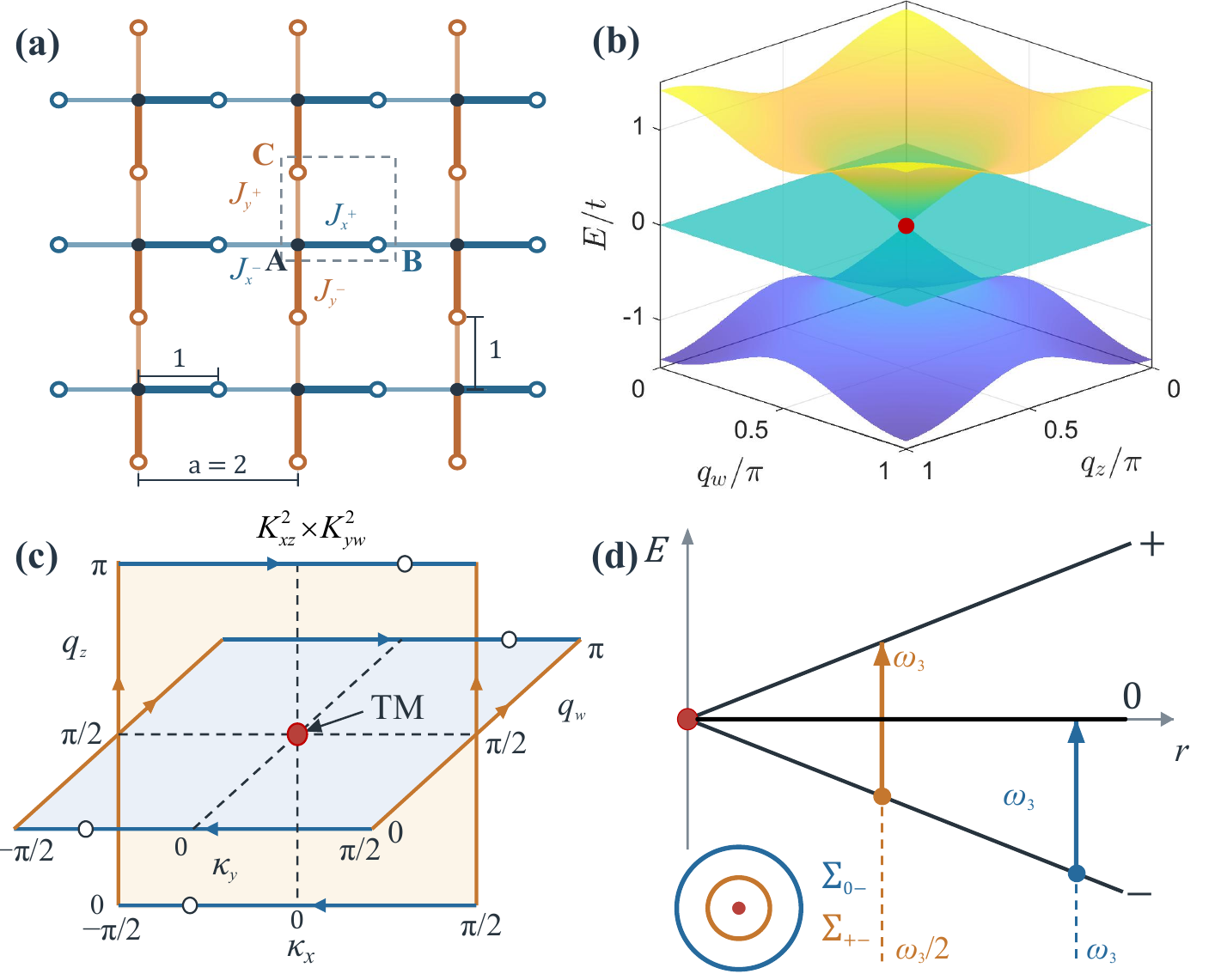}
		\caption{\textbf{Single tensor monopole and
				resonant absorption.}
			(a) Lieb lattice with nearest-neighbor spacing
			one and Bravais period $a=2$.
			(b) Energy spectrum at $M$ for $t_x=t_y=t$
			and $(q_z,q_w)\in[0,\pi)^2$.
			(c) Klein-bottle factors of the nonorientable
			BZ hosting a single tensor monopole (TM).
			Orange edges are periodically identified, while
			blue edges are identified with reversed orientation.
			(d) Absorption channels $-\to0$ and $-\to+$
			at the same sum frequency $\omega_3$,
			corresponding to resonant shells
			$\Sigma_{0-}$ ($r=\omega_3$) and
			$\Sigma_{+-}$ ($r=\omega_3/2$), respectively.
			The 2D section below illustrates
			both shells enclosing the same tensor monopole.}
		\label{fig:model}
	\end{figure}
	
	\blueheading{\emph{Chiral three-band tensor monopole and DD sum rule.---}}
	Consider the chiral three-band Hamiltonian
	\begin{equation}
		H_3(\bq)=\begin{pmatrix}0&f&g\\ f^*&0&0\\ g^*&0&0\end{pmatrix},\quad
		f=d_1+\ii d_2,\quad g=d_3+\ii d_4,
		\label{eq:H}
	\end{equation}
	where the $d_a(\bq)$ are real. An isolated zero of $\bd(\bq)$ with nonzero mapping degree defines a tensor monopole. The chiral symmetry operator $\Gamma=\mathrm{diag}(1,-1,-1)$ enforces $\{\Gamma,H_3\}=0$ and the spectrum
	$E_-= -r$, $E_0=0$, $E_+=r$, $r=|\bd|=\sqrt{\sum_{a=1}^4d_a^2}$.
	For the lower band, write $\cH\equiv\cH^{(-)}$ and $Q_{\rm DD}\equiv Q_{\rm DD}^{(-)}$. The tensor Berry curvature is $\cH=\epsilon_{abcd}n_a\,\dd n_b\wedge\dd n_c\wedge\dd n_d/3!$, with $n_a=d_a/r$ and $\epsilon_{1234}=1$. Its normalized flux through a linking three-sphere gives the degree of the map $\bm n:S^3\to S^3$, namely $Q_{\rm DD}$~\cite{NoteGauge131}.
	
	For the lowest-band preparation $\nu_-=1$, $\nu_0=\nu_+=0$,
	the two absorption channels have
	$\Delta_{0-}=r$ and $\Delta_{+-}=2r$. The resonant shells $r=\omega_3$ and $r=\omega_3/2$
	[Fig.~\ref{fig:model}(d)] are spherical in $\bd$ space but generally deformed in parameter space.
	Their geometric three-forms factorize as $\cG^{0-}=w_0\cH/2$ and $\cG^{+-}=w_+\cH/2$, 
	with spectral weights (frequency ratio $\xi=\omega_1/\omega_3$)
	$w_0=-2\omega_3^2(1-2\xi)/[(1+\xi)(2-\xi)]$  and $w_+=-\omega_3^2/(1-2\xi)$, 
	which are constant on the respective resonant  shells~\cite{Suppl}. This establishes Eq.~\eqref{eq:criterion63} pointwise for both absorption channels. If both shells enclose the same node with consistent orientation, Eq.~\eqref{eq:fullStat129} yields
	\begin{equation}
		\begin{split}
			\cK_{\mathrm{full}}^{(3)}
			&=-\pi^2\omega_3^2F(\xi)Q_{\mathrm{DD}},~F(\xi)=-\frac{w_0+w_+}{\omega_3^2}.
		\end{split}\label{eq:fullsum}
	\end{equation}
	Exchanging the lower frequencies gives
	$F(1-\xi)=-F(\xi)$, with $\xi=1/2$ excluded by
	intermediate resonance.
	The normalized response
	$-\mathcal{K}_{\rm full}^{(3)}/[\pi^2\omega_3^2F(\xi)]$,
	rather than $\mathcal{K}_{\rm full}^{(3)}$, is quantized.
	The sum rule survives smooth chiral-symmetry-preserving deformations
	maintaining occupations, regular enclosing shells,
	and off-resonant denominators, and applies to
	higher-order dispersions with arbitrary integer DD
	charges~\cite{DingZhu2020} [Fig.~\ref{fig:higherCharge154} in \hyperref[app:higherCharge]{End Matter}].
	Each channel independently yields
	$Q_{\rm DD}=\cK_m^{(3)}/(\pi^2w_m)$,
	where $\cK_m^{(3)}=\int_{\Sigma_{m-}}\cG^{m-}$~\cite{Suppl}.
	As in the quantized CPGE of Weyl semimetals~\cite{deJuan2017}, resonance reduces
	current injection to a geometric flux without frequency integration. Here, the flux involves a spectrally weighted three-form and yields the DD charge upon normalization by a factor depending only on the driving frequencies.
	Reversing the map orientation reverses the extracted charge
	at fixed drive configuration~\cite{Suppl}.

	\blueheading{\emph{Single tensor monopole in a Lieb lattice with a nonorientable BZ.---}}
	A 4D tensor monopole can be realized by extending a 2D
	lattice with two periodic control parameters. The Lieb lattice in Fig.~\ref{fig:model}(a) has hoppings
	$J_x^\pm=J_x\pm\delta_x$ and $J_y^\pm=J_y\mp\delta_y$, with $J_i>0$
	and $|\delta_i|\le J_i$. Set $t_i=2J_i$ and
	$\lambda_i=\delta_i/J_i$, with $\lambda_x=\cos q_z$ and
	$\lambda_y=\cos q_w$. At zero imbalance the lattice hosts a spin-1
	Maxwell point at $M=(\pi/2,\pi/2)$~\cite{ZhuMaxwell2017}.
	In the reciprocal-space domain $k_x,k_y\in[0,\pi)$, define $\bm\kappa=\bm k-M$. A constant orbital transformation $U=\mathrm{diag}(1,\ii,-\ii)$ gives $H_3=U\widetilde H_3(\bm\kappa+M;\bm\lambda)U^\dagger$, where $\widetilde H_3$ is the original Bloch Hamiltonian. This realizes Eq.~\eqref{eq:H} with
	$f=t_x(\cos q_z\cos\kappa_x+\ii\sin\kappa_x)$ and
	$g=t_y(\cos q_w\cos\kappa_y-\ii\sin\kappa_y)$, with reciprocal sewing retained~\cite{Suppl}.
	The middle band remains flat by chiral symmetry.
	The model admits two commuting momentum-parameter glides,
	\begin{equation}
		\begin{aligned}
			g_x:&\ (\kappa_x,q_z)\mapsto(-\kappa_x,q_z+\pi),\\
			g_y:&\ (\kappa_y,q_w)\mapsto(-\kappa_y,q_w+\pi),
		\end{aligned}
		\label{eq:glideLieb93}
	\end{equation}
	where $H_3(g_i\bq_c)=\mathcal M_iH_3(\bq_c)\mathcal M_i^\dagger$,
	$\bq_c=(\kappa_x,\kappa_y,q_z,q_w)$,
	$\mathcal M_x=\mathrm{diag}(1,-1,1)$, and
	$\mathcal M_y=\mathrm{diag}(1,1,-1)$.
	In the periodic extension, the glides define a nonorientable
	BZ $K^2_{xz}\times K^2_{yw}$ ($K^2$: Klein bottle),
	with fundamental domain
	$D=[-\pi/2,\pi/2)^2\times[0,\pi)^2$
	[Fig.~\ref{fig:model}(c)].
	The nonorientable BZ hosts a single tensor monopole at $\bm{\kappa}=0$ and $q_z=q_w=\pi/2$, with local charge $Q_{\rm DD}=+1$  [Fig.~\ref{fig:model}(b)].
	On a closed orientable BZ, the total DD charge must vanish
	if the tensor Berry curvature is globally defined and closed
	away from the nodes.
	Nonorientability circumvents this constraint, as
	illustrated by charge inversion of Weyl and exceptional points
	on nonorientable manifolds~\cite{FonsecaWeyl2024,Konig2026}.
	The DD charge is defined on a locally oriented linking $S^3$,
	with its sign depending on the local orientation.
	The single unit charge precludes an ordinary integral
	DD class on the punctured nonorientable BZ~\cite{Suppl}.
	
	This dimensional extension builds on 4D quantum Hall physics through 2D pumping~\cite{Lohse2018,Zilberberg2018}. Optical Lieb lattices support coherent band transfer, band mapping~\cite{Taie2015}, tunneling control~\cite{Taie2020}, and momentum-resolved spectroscopy~\cite{OzawaLieb2017}. Independent modulation of the two hopping imbalances at fixed mean hoppings could be implemented using optical superlattice control~\cite{Atala2013} or local periodic driving~\cite{Nixon2024}. Photonic and acoustic lattices~\cite{MukherjeeLieb2015,WuPhononicLieb2024}
	offer alternative platforms.

	\begin{figure}[!tb]
		\centering\includegraphics[width=1\columnwidth]{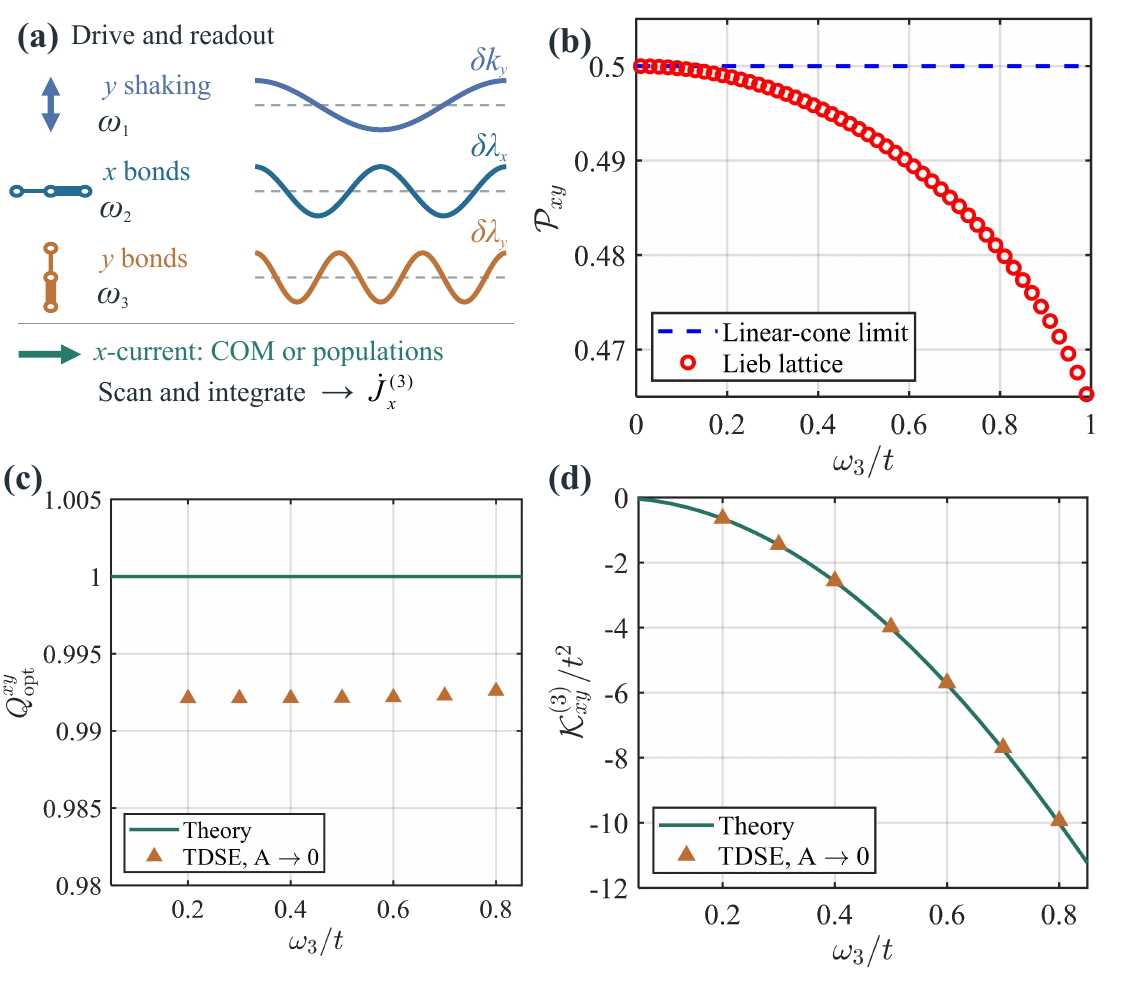}
		\caption{\textbf{Extraction of the DD charge from physical currents.}
			(a) Three-tone driving and current readout:
			lattice shaking along $y$ and modulation of both hopping
			imbalances (frequency ratio $1:2:3$).
			The $x$ current can be measured via COM motion or reconstructed
			from band populations and group velocities.
			(b) Two-current projection factor for the Lieb lattice,
			with the low-frequency limit (blue dashed line).
			(c,d) Extracted DD charge and third-order injection
			coefficient (in units of $t^2$), respectively.
			Analytical predictions (green lines) and population-based
			TDSE results extrapolated to the weak-drive limit
			(orange triangles) are shown for $\omega_3T/\hbar=640$
			and $\omega_3/t=0.2,0.3,\ldots,0.8$ at $t_x=t_y=t$ and $\xi=1/3$.
		}\label{fig:readout}
	\end{figure}
	
	\blueheading{\emph{Probing the DD charge in an optical Lieb lattice.---}}
	We propose extracting the DD charge from third-order
	particle-current injection in an optical Lieb lattice.
	We prepare a narrow momentum-space wave packet in the
	lowest band at $\bq^0=(k_x^0,k_y^0,\lambda_x^0,\lambda_y^0)$,
	with $\lambda_x^0=\cos q_z^0$ and
	$\lambda_y^0=\cos q_w^0$.
	To probe the $x$ current, we apply three weak phase-locked
	drives [Fig.~\ref{fig:readout}(a)]:
	$k_y(t)=k_y^0+A_1\cos(\omega_1t-\varphi_1)$,
	$\lambda_x(t)=\lambda_x^0+A_2\cos(\omega_2t-\varphi_2)$,
	and $\lambda_y(t)=\lambda_y^0+A_3\cos(\omega_3t-\varphi_3)$.
	These drives can be implemented by lattice shaking along
	$y$~\cite{OzawaLieb2017,Jotzu2014}
	and modulation of both hopping imbalances
	~\cite{Taie2020,Atala2013}
	at fixed mean hoppings~\cite{Suppl}.
	
	After a pulse of duration $T$, we restore the static
	Hamiltonian and obtain the current change
	$\Delta j_x(\bq,T)=j_x(\bq,T)-j_x(\bq,0)$
	either from the time-averaged COM velocity, with interband
	oscillations suppressed~\cite{AidelsburgerCOM2015},
	or by combining post-pulse band populations measured by band
	mapping with the corresponding group velocities~\cite{Suppl,Taie2015}.
	Phase cycling at zero reference relative phase isolates the mixed cubic response in the weak-driving
	regime, verified by amplitude scaling. Gap spectroscopy identifies the two sum-frequency
	resonant shells, separated from other resonances at $\xi=1/3$.
	Sampling the quasimomenta and hopping imbalances yields
	$\dot J_{x;\nu\rho\sigma}^{(3)}\simeq T^{-1}\int_{\bq}
	[\Delta j_{x;\nu\rho\sigma}^{(3)}(\bq,T)]_{\rm sel}$
	in the weak-drive secular regime, where ``${\rm sel}$''
	restricts the integration to the vicinity of the two
	resonant shells~\cite{Suppl}.
	We permute the three frequencies among the driven
	coordinates (six assignments per current) and repeat
	for the $y$ current (shaking along $x$) to obtain twelve
	injection rates $\dot J_{i;\nu\rho\sigma}^{(3)}$ ($i=x,y$).
	Antisymmetrization according to Eq.~\eqref{eq:fullInjection133},
	restricted to $\mu=x,y$, yields $\cK_{xy}^{(3)}$.
	Both shells are complete for
	$0<\omega_3<\min(t_x,t_y)$ on $0<q_z,q_w<\pi$.
	
	For the nearest-neighbor Lieb lattice, the two measured
	current components give the projected response
	\begin{equation}
		\cK_{xy}^{(3)}=\mathcal P_{xy}(\omega_3,\xi)
		\cK_{\rm full}^{(3)},
		\label{eq:project}
	\end{equation}
	where $\mathcal P_{xy}(\omega_3,\xi)=
	[w_0\Pi_{xy}(\omega_3)+w_+\Pi_{xy}(\omega_3/2)]/(w_0+w_+)$,
	and $\Pi_{xy}(r)$ is the fraction of the full shell response
	from the two physical currents, determined from the static
	Hamiltonian~\cite{Suppl,NoteProjection131}.
	The projection factor approaches $1/2$ at low frequency
	but is model dependent at finite frequency
	[Fig.~\ref{fig:readout}(b)].
	Together with Eq.~\eqref{eq:fullsum}, this yields the
	local DD-charge estimate
	\begin{equation}
		Q_{\mathrm{opt}}^{xy}=
		-\frac{\cK_{xy}^{(3)}}{\pi^2\omega_3^2F(\xi)
			\mathcal P_{xy}(\omega_3,\xi)}.
		\label{eq:estimator}
	\end{equation}
	The normalization is independent of the DD charge.
	For $t_x=t_y=t$, $\omega_3/t=0.8$, and $\xi=1/3$,
	$\mathcal P_{xy}\simeq0.480$. Using its low-frequency approximation of $1/2$
	would underestimate the DD charge by about $4\%$.
	Each resolved absorption channel yields
	$Q_{\rm opt}^{(m)}=
	\mathcal{K}_{xy,m}^{(3)}/[\pi^2w_m\Pi_{xy}(r_m)]$,
	with $r_0=\omega_3$ and $r_+=\omega_3/2$.
	Microscopic shell integrals verify both channel
	responses and their DD charges~\cite{Suppl}.

	To account for finite-pulse broadening, we solve
	the TDSE and reconstruct $\Delta j_i$ from post-pulse
	band populations and group velocities.
	Integrating the phase-cycled signals over the
	resonance windows and antisymmetrizing yields
	$\mathcal{K}_{xy}^{(3)}$~\cite{NotePhase131,NoteNorm131}.
	For $t_x=t_y=t=1$ and $\xi=1/3$, simulations at seven
	frequencies reproduce the predicted injection
	coefficients and yield $Q_{\rm opt}^{xy}$ within
	$0.84\%$ of unity [Fig.~\ref{fig:readout}(c,d)], with convergence
	at longer pulse durations [Fig.~\ref{fig:timeBenchmark128}]~\cite{Suppl}.
	
	Alternatively, the two additional dimensions can be
	encoded in coherently coupled atomic internal states,
	building on recent 4D quantum Hall
	experiments~\cite{OzawaPrice2019,Bouhiron2024}.
	In a periodic synthetic lattice, projective crystal
	symmetries can generate the same momentum-space
	glides~\cite{Suppl}.
	In the bulk Bloch regime, with access to all four
	current components and complete local resonant shells,
	the 24 signed response terms in
	Eq.~\eqref{eq:fullInjection133} yield the full
	antisymmetric response without the two-current
	projection factor.
	
	\blueheading{\textit{Robustness and spectral dependence.---}}
	To isolate spectral effects, consider the four-band continuum
	tensor monopole~\cite{ZhuGoldmanPalumbo2020},
	$H_a=\sum_{j=1}^{4}d_j\widetilde{\Gamma}_j=H_0+aH_1$, with $d_j=q_j$ in units of equal cone velocities, and
	$\widetilde{\Gamma}_1=\Gamma_{01}+a\Gamma_{10}$,
	$\widetilde{\Gamma}_2=\Gamma_{23}+a\Gamma_{32}$,
	$\widetilde{\Gamma}_3=\Gamma_{02}+a\Gamma_{20}$,
	and $\widetilde{\Gamma}_4=\Gamma_{13}+a\Gamma_{31}$,
	where $\Gamma_{ij}=\sigma_i\otimes\sigma_j$,
	$\sigma_{1,2,3}$ are the Pauli matrices,
	and $\sigma_0$ is the $2\times2$ identity matrix.
	Since $[H_0,H_1]=0$, varying $a$ within $0<a<1$
	changes the energy spectrum
	$r(-1-a,-1+a,1-a,1+a)$
	without changing the band projectors or DD charges.
	For each absorption channel, the spectrally weighted interband three-form
	is proportional to the tensor Berry curvature, with
	a spectral coefficient constant on the resonant shell.
	
	Summing the three and four absorption channels at quarter
	and half filling gives
	$\cK_{[1]}^{(3)}=2\pi^2\omega_3^2F_1(a,\xi)Q_{\rm DD}^{(1)}$
	and
	$\cK_4^{(3)}=\pi^2\omega_3^2F_4(a,\xi)Q_{\rm DD}^{\rm occ}$,
	respectively, where $Q_{\rm DD}^{(1)}$ is the lowest-band
	charge and $Q_{\rm DD}^{\rm occ}=2Q_{\rm DD}^{(1)}$ is the
	sum of the two occupied-band charges~\cite{Suppl}.
	Unlike the three-band case, $F_1$ and $F_4$ depend on both
	$a$ and $\xi$.
	Changing the filling at fixed Hamiltonian and drive
	frequencies can reverse the response, while spectral
	tuning can cancel it despite nonzero DD charges
	(see \hyperref[app:fourband]{Appendix C} in \hyperref[sec:endmatter]{End Matter}).
	For an invertible linear embedding and complete
	resonant shells, $D_{\rm phys}$ physical momentum
	directions yield $D_{\rm phys}/4$ of the full
	response; nonlinear embeddings require their own
	projection factors~\cite{Suppl}.
	TDSE simulations yield DD charges approaching 1
	and 2 at quarter and half filling, respectively [Fig.~\ref{fig:fourPulse163}(a,b)].
	
	\blueheading{\emph{Discussion.---}}
	The fully antisymmetric real part of the third-order coherent injection tensor provides a dimension-specific probe of resonant interband three-form geometry in 4D. Under suitable geometric and spectral conditions, the resulting flux relation yields quantized DD sum
	rules at fixed sum frequency without frequency integration, extending beyond the three- and four-band models studied here. The four-band model further reveals how nonlinear
	responses can be controlled through the excitation spectrum at fixed band geometry.
	Our 2D Lieb-lattice construction exploits nonorientability to realize a single tensor monopole
	in a 4D BZ, whose local DD charge can be extracted from physical currents measured directly or
	reconstructed from band populations. Periodic control parameters and internal-state
	synthetic dimensions offer complementary routes to probing higher-form topology in cold atoms.
	Our framework provides a starting point for exploring non-Abelian interband geometry in systems with
	degenerate bands. More broadly, it motivates the investigation of higher-order quantum geometric structures and their manifestations in nonlinear optical and transport responses.

	\par\smallskip
	This work is supported by the National Natural Science Foundation
	of China (Grant No.~12504588), the China Postdoctoral Science
	Foundation (Grant No.~2026M793690), the National Key R\&D Program of China
	(Grant No.~2022YFA1405304), and the Open Fund of the Key
	Laboratory of Atomic and Subatomic Structure and Quantum Control
	(Ministry of Education). This work was also financed through
	national funds by FCT---Funda\c{c}\~ao para a Ci\^encia e a Tecnologia, I.P.,
	in the framework of project UID/04564/2025
	(DOI: \href{https://doi.org/10.54499/UID/04564/2025}{10.54499/UID/04564/2025}).
	Y.~Q.~Z. acknowledges financial support from the China Scholarship Council.
	
	ChatGPT (OpenAI, GPT-6.2) was used to assist with manuscript
	revision, numerical code development, and cross-checking
	analytical derivations and numerical results.
	The authors directed and independently verified the scientific
	results and take full responsibility for the content of this work.

	\onecolumngrid
	\section*{End Matter}
	\label{sec:endmatter}
	\twocolumngrid
	
\begin{figure}[!ht]
		\centering
		\includegraphics[width=0.84\columnwidth]{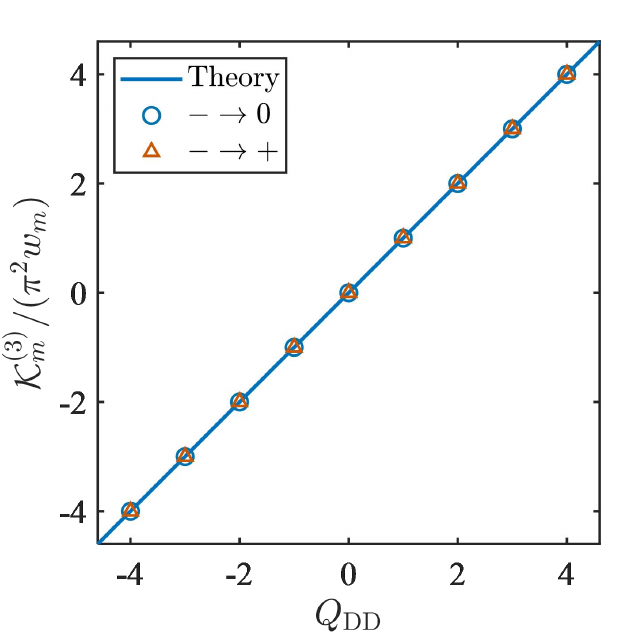}
		\caption{\label{fig:higherCharge154}\textbf{Optical extraction of integer DD charges.}
			Microscopic shell integrals for both absorption channels (symbols) at
			$(\omega_3,\xi)=(0.4,1/3)$ agree with the analytical sum rule (line).
			The zero-charge case corresponds to the merged monopoles.}
	\end{figure}

	\phantomsection\label{app:higherCharge}
	\emph{Appendix A: Higher-charge tensor monopoles.---}
	For $f=(q_x+\ii\chi q_y)^\ell$, $g=q_z+\ii q_w$, the map has degree
	$Q_{\rm DD}=\chi \ell$ ($\chi=\pm1$). The channel-resolved microscopic
	responses reproduce $\cK_m^{(3)}/(\pi^2 w_m)=\chi \ell$ for $\ell=1,2,3,4$.
	The response also vanishes for the topologically trivial crossing
	formed by merging two oppositely charged monopoles [Fig.~\ref{fig:higherCharge154}]~\cite{Suppl}.
	
	\begin{figure}[!ht]
		\centering
		\includegraphics[width=\columnwidth]{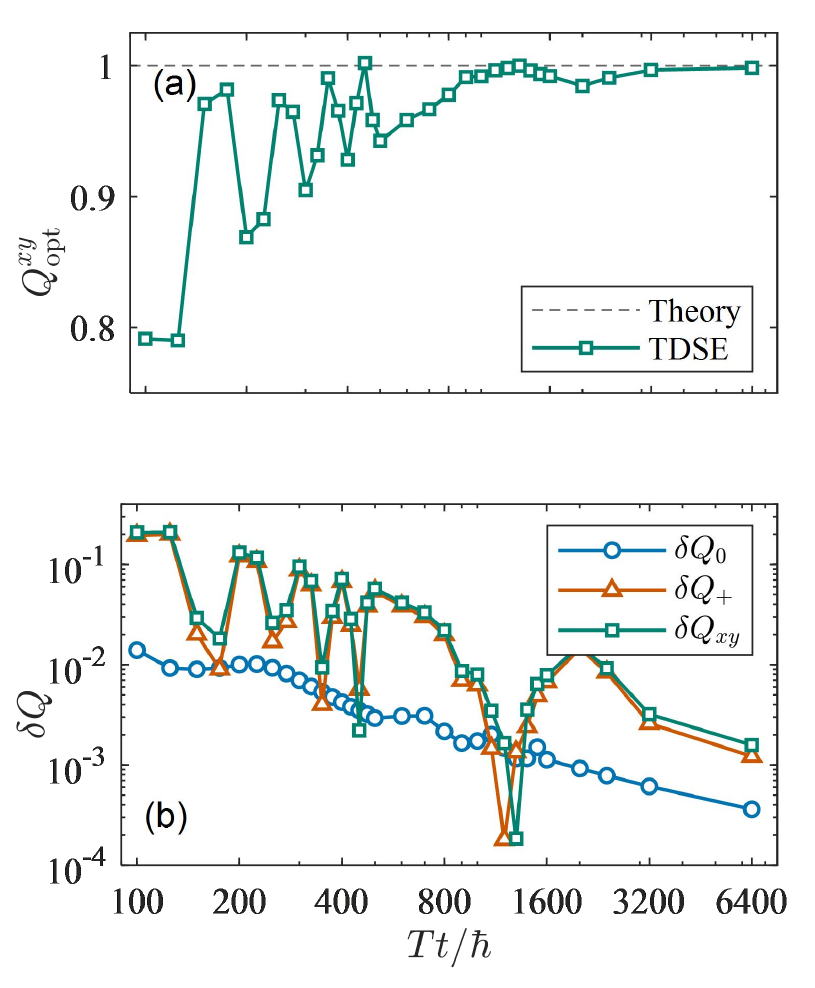}
		\caption{\label{fig:timeBenchmark128}\textbf{Finite-pulse extraction of the DD charge.}
			(a) DD charge extracted from population-based TDSE simulations. (b) Absolute deviations of the two absorption-channel contributions and the combined charge from their respective stationary values, using a common normalization. Lines connect computed points.}
	\end{figure}

	\phantomsection\label{app:finitePulse}
	\emph{Appendix B: Finite-pulse DD-charge extraction.---}
	At $\omega_3/t=0.4$ and $\xi=1/3$, population-based TDSE simulations show that the extracted DD charge approaches unity with increasing pulse duration [Fig.~\ref{fig:timeBenchmark128}(a)], reaching approximately $0.998$ at $Tt/\hbar=6400$. The deviations of both absorption-channel contributions from their stationary values decrease overall with pulse duration [Fig.~\ref{fig:timeBenchmark128}(b)]. The remaining deviation is dominated by finite-duration effects. At a representative upper-band resonance, increasing $\xi$ from $1/3$ to $0.45$ raises the local phase-cycled population signal $|P_+^{[111]}|$ from $1.55\times10^{-4}$ to $4.11\times10^{-4}$ at $ATt/\hbar=0.60$ and $Tt/\hbar=1600$, with a smaller intermediate detuning~\cite{Suppl}.

	\phantomsection\label{app:fourband}
	\emph{Appendix C: Four-band tensor monopoles.---}
	In the four-band model, the band projectors and DD charges are
	independent of $a$, whereas the spectral factors for quarter
	and half filling are given by
	\begin{align}
		F_1(a,\xi)&=f_{21}+f_{31}+f_{41},\\
		F_4(a,\xi)&=f_{31}+f_{41}+f_{32}+f_{42},
	\end{align}
	respectively, where
	\begin{equation}
		f_{mn}=-\frac{1-2\xi}{4}
		\sum_{p\ne n,m}
		\frac{b_{pn}(c_{mn}-b_{pn})}
		{(b_{pn}-\xi c_{mn})[b_{pn}-(1-\xi)c_{mn}]}.
	\end{equation}
	Here $c_{mn}=e_m-e_n$, $b_{pn}=e_p-e_n$, and
	$e_n=E_n/r$. Microscopic shell integrals reproduce the
	quarter- and half-filled sum rules given in the main text.
	At $a=0.4$ and $\xi=0.335$, we obtain
	$F_1\simeq-0.435$ and $F_4\simeq0.753$,
	so changing the filling reverses the optical response
	without changing the Hamiltonian.
	At the same $a=0.4$, $F_1$ and $F_4$ vanish at
	$\xi\simeq0.343277$ and $0.325308$, respectively.
	These zeros occur away from intermediate-state resonances
	and arise from cancellation between absorption channels
	despite nonzero DD charges.
	
	TDSE simulations yield
	optically extracted DD charges approaching $1$ and $2$
	at quarter and half filling, respectively, with increasing
	pulse duration [Fig.~\ref{fig:fourPulse163}(a,b)].
	The slower convergence for $a=0.4$ is associated with
	the narrower resonance window of the $1\to4$ absorption
	channel~\cite{Suppl}.

	\par
	\onecolumngrid
	\vspace{6pt}
	\noindent\begin{minipage}{\textwidth}
		\centering
		\makeatletter\def\@captype{figure}\makeatother
		\includegraphics[width=0.67\textwidth]{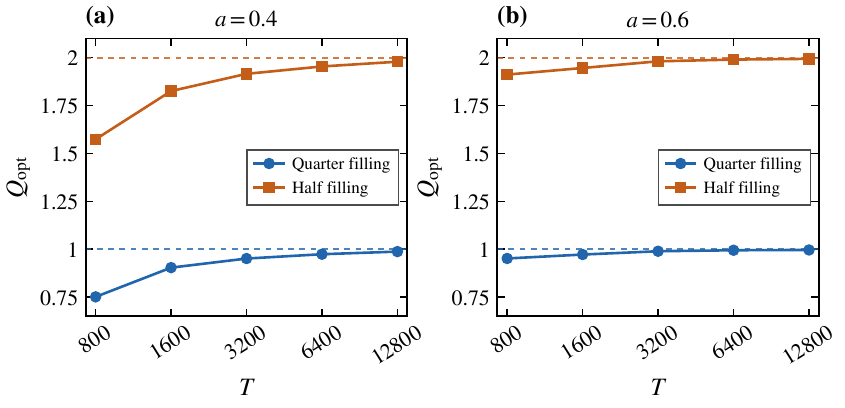}
		\caption{\label{fig:fourPulse163}
			\textbf{Optical extraction of DD charges in the four-band tensor monopole.}
			(a,b) DD charges extracted from band-resolved TDSE simulations
			at both quarter and half filling for $a=0.4$ (a) and $0.6$ (b),
			with $\omega_3=0.4$ and $\xi=0.15$.
			The dashed lines indicate the quantized values $Q_{\rm DD}^{(1)}=1$
			and $Q_{\rm DD}^{\rm occ}=2$.
			Solid lines connect computed points.}
	\end{minipage}\par
	\vspace{6pt}
\clearpage
\onecolumngrid
\let\addcontentsline\originaladdcontentsline
\setcounter{section}{0}
\setcounter{subsection}{0}
\setcounter{equation}{0}
\setcounter{figure}{0}
\setcounter{table}{0}
\renewcommand{\theHsection}{SM.\arabic{section}}
\renewcommand{\theHequation}{SM.\arabic{equation}}
\renewcommand{\theHfigure}{SM.\arabic{figure}}
\renewcommand{\theHtable}{SM.\arabic{table}}
\setcounter{secnumdepth}{3}
\setcounter{tocdepth}{2}
\renewcommand{\thesection}{S.\Roman{section}}
\renewcommand{\thesubsection}{\thesection.\Alph{subsection}}
\renewcommand{\thesubsubsection}{\thesubsection.\arabic{subsubsection}}
\renewcommand{\theequation}{S\arabic{equation}}
\renewcommand{\thefigure}{\arabic{figure}}
\renewcommand{\thetable}{\arabic{table}}
\makeatletter
\renewcommand{\p@subsection}{}
\renewcommand{\p@subsubsection}{}
\renewcommand{\fnum@figure}{SFig.~\thefigure}
\renewcommand{\fnum@table}{STable~\thetable}
\makeatother

	
	\begin{center}
{\Large\bfseries Supplemental Material for: Probing Gerbe Topology through Third-Order Current Injection in Four Dimensions\par}
\vspace{1em}
Yan-Qing Zhu$^{1,2,3,*}$ and Giandomenico Palumbo$^{3,\dagger}$\par
\vspace{0.6em}
{\small\itshape
$^1$Key Laboratory of Atomic and Subatomic Structure and Quantum Control (Ministry of Education), Guangdong Basic Research Center of Excellence for Structure and Fundamental Interactions of Matter, School of Physics, South China Normal University, Guangzhou 510006, China\par
$^2$Guangdong Provincial Key Laboratory of Quantum Engineering and Quantum Materials, Guangdong-Hong Kong Joint Laboratory of Quantum Matter, Frontier Research Institute for Physics, South China Normal University, Guangzhou 510006, China\par
$^3$CFisUC, Department of Physics, University of Coimbra, Rua Larga, 3004-516 Coimbra, Portugal\par}
\vspace{0.5em}
{\small $^*$\href{mailto:zhuyq1992@gmail.com}{zhuyq1992@gmail.com}\quad $^\dagger$\href{mailto:giandomenico.palumbo@gmail.com}{giandomenico.palumbo@gmail.com}\par}
\vspace{0.5em}
{\small (Dated: \today)}
\end{center}

	\makeatletter
	\renewcommand*\@pnumwidth{2.6em}
	\renewcommand*\@tocrmarg{3.5em}
	\renewcommand*\l@section{\@dottedtocline{1}{0em}{3.4em}}
	\renewcommand*\l@subsection{\@dottedtocline{2}{1.5em}{4.5em}}
	\renewcommand*\l@subsubsection{\@dottedtocline{3}{3em}{5em}}
	\makeatother
	\tableofcontents
	
	\section{General theory of third-order coherent current injection}
	\label{SM-sec:generalN}
	We derive the injection tensor for smooth, nondegenerate bands without assuming chiral symmetry, and establish its Dixmier--Douady (DD) sum rules for the tensor monopole models studied below.
	
	\subsection{Driven Hamiltonian and transition amplitudes}
	\label{SM-subsec:generalNoptics}
	Consider an $N$-band Hamiltonian $H(\bq)|u_n\rangle=E_n|u_n\rangle$ in four momentum or control coordinates $\bq=(q^1,q^2,q^3,q^4)$. Band indices are $m,n,p=1,\ldots,N$, coordinate indices are $\mu,\nu,\rho,\sigma=1,\ldots,4$, and $\Delta_{mn}=E_m-E_n$. The bands are nondegenerate in the sampled region around each resonant shell. We set $\hbar=1$ hereafter. The coherent drives obey $\omega_3=\omega_1+\omega_2$, $\omega_1\ne\omega_2$, and $\omega_j>0$:
	\begin{equation}
		H(t)=H[\bq+\bm\alpha(t)],\qquad
		\bm\alpha(t)=\sum_{j=1}^3 A_j\bm e_{\mu_j}\cos(\omega_jt-\varphi_j),
		\label{SM-eq:generalDrive}
	\end{equation}
	where $(\mu_1,\mu_2,\mu_3)=(\nu,\rho,\sigma)$, $\bm e_{\mu_j}$ is a coordinate basis vector, $\alpha_j^{\mu_j}=(A_j/2)e^{\ii\varphi_j}$ is the Fourier amplitude multiplying $e^{-\ii\omega_jt}$. The frequency slots are fixed while their coordinate assignments are permuted.
	
	Expanding in the parameter displacements, as in nonlinear optical response theory~\cite{SM-Aversa1994,SM-Aversa1995,SM-Parker2019}, gives
	\begin{equation}
		H[\bq+\bm\alpha(t)]
		=H+\underbrace{V_a\alpha^a(t)}_{V(t)}
		+\underbrace{\tfrac12 W_{ab}\alpha^a(t)\alpha^b(t)}_{W(t)}
		+O(\alpha^3),
		\label{SM-eq:drivingexpansion63}
	\end{equation}
	where repeated coordinate indices $a,b$ are summed, $V_a=\partial_a H$, $W_{ab}=\partial_a\partial_b H$, and $O^{mn}=\langle u_m|O|u_n\rangle$ for an operator $O$.
	
	For an initial band $n$, write $|\psi_n(t)\rangle=\sum_m c^{mn}(t)e^{-\ii E_mt}|u_m\rangle$ with $c^{mn}(0)=\delta_{mn}$. In the interaction picture, $O_I(t)=e^{\ii Ht}O(t)e^{-\ii Ht}$. The transition amplitude $c^{mn}(T)=\langle u_m|U_I(T)|u_n\rangle$, where $U_I(T)$ is the interaction-picture evolution operator, has the expansion
	\[
	c^{mn}(T)=\delta_{mn}+c_{(1)}^{mn}(T)+c_{(2)}^{mn}(T)+O(A^3),
	\]
	where $A$ denotes a characteristic drive amplitude (all $A_j$ scale with $A$). The subscripts $(1)$ and $(2)$ denote the order in the driving amplitudes. The Dyson expansion of $U_I(T)$ gives
	\begin{subequations}\label{SM-eq:DysonSteps64}
		\begin{align}
			c_{(1)}^{mn}(T)&=-\ii\sum_a\int_0^T\dd t\,
			e^{\ii\Delta_{mn}t}V_a^{mn}\alpha^a(t),\\
			c_{(2)}^{mn}(T)&=(-\ii)^2\sum_{p,a,b}\int_0^T\dd t\int_0^t\dd t'\,
			e^{\ii\Delta_{mp}t+\ii\Delta_{pn}t'}
			V_a^{mp}V_b^{pn}\alpha^a(t)\alpha^b(t')
			\notag\\
			&\quad-\frac{\ii}{2}\sum_{a,b}\int_0^T\dd t\,
			e^{\ii\Delta_{mn}t}W_{ab}^{mn}
			\alpha^a(t)\alpha^b(t).
		\end{align}
	\end{subequations}
	The two contributions to $c_{(2)}^{mn}$ are the sequential amplitude
	$c_{(2),\mathrm{seq}}^{mn}$ through band $p$ (the $b$ vertex acts first),
	and the direct amplitude $c_{(2),\mathrm{dir}}^{mn}$ from $W_{ab}$.
	For a rectangular pulse, define
	\begin{align}
		I_T(x)&=\int_0^T\dd t\,e^{\ii xt}=Te^{\ii xT/2}\operatorname{sinc}(xT/2),\label{SM-eq:singleTimeKernel}\\
		L_T(x,y)&=\int_0^T\dd t\int_0^t\dd t'\,e^{\ii xt+\ii yt'}
		=\frac{I_T(x+y)-I_T(x)}{\ii y},\label{SM-eq:doubleTimeKernel}
	\end{align}
	where $\operatorname{sinc}(x)=\sin x/x$ (with $\operatorname{sinc}(0)=1$) and $L_T(x,0)=\int_0^T\dd t\,t e^{\ii xt}$.
	
	Following the coherent-control mechanism of one- and two-quantum interference~\cite{SM-Atanasov1996,SM-Hache1997,SM-Fraser1999,SM-Rioux2011}, we select the sum-frequency resonance $\Delta_{mn}=\omega_3$ for fixed distinct inputs $(\nu,\rho,\sigma)$. Write $s=\Delta_{mn}-\omega_3$. For off-resonant intermediate states, the sequential two-quantum process proceeds through virtual states. Both the sequential and direct two-quantum amplitudes driven at $\omega_1$ and $\omega_2$ interfere with the one-quantum amplitude driven at $\omega_3$, producing the third-order injection response.
	
	\paragraph*{One-quantum and direct two-quantum transitions.}
	Selecting the absorption component $\alpha_3^\sigma e^{-\ii\omega_3t}$ in the first-order amplitude of Eq.~\eqref{SM-eq:DysonSteps64} gives
	\begin{equation}
		c_{(1),\mathrm{res}}^{mn}(T)=-\ii V_\sigma^{mn}\alpha_3^\sigma I_T(s).
	\end{equation}
	The subscript ``res'' denotes the selected sum-frequency resonant contribution.
	For the direct two-quantum transition, select the product $\alpha_1^\nu\alpha_2^\rho e^{-\ii(\omega_1+\omega_2)t}$ in the quadratic term of the same equation:
	\begin{align}
		c_{(2),\mathrm{dir,res}}^{mn}(T)
		&=-\frac{\ii}{2}(W_{\nu\rho}^{mn}+W_{\rho\nu}^{mn})
		\alpha_1^\nu\alpha_2^\rho I_T(s)\notag\\
		&=-\ii W_{\nu\rho}^{mn}\alpha_1^\nu\alpha_2^\rho I_T(s).
	\end{align}
	The Taylor factor $1/2$ cancels because $W_{\nu\rho}=W_{\rho\nu}$. This direct contribution is generally nonzero; other frequency combinations are outside the selected process.
	
	\paragraph*{Sequential two-quantum transitions.}
	Consider absorption of $\omega_2$ at $t'$ followed by $\omega_1$ at $t$ through band $p$. Substituting $\alpha_1^\nu e^{-\ii\omega_1t}$ and $\alpha_2^\rho e^{-\ii\omega_2t'}$ into the sequential term of Eq.~\eqref{SM-eq:DysonSteps64}, we obtain
	\begin{align}
		c_{(2),\mathrm{seq},p}^{mn}(T)
		&=-\alpha_1^\nu\alpha_2^\rho V_\nu^{mp}V_\rho^{pn}
		\int_0^T\dd t\,e^{\ii(\Delta_{mp}-\omega_1)t}
		\int_0^t\dd t'\,e^{\ii(\Delta_{pn}-\omega_2)t'}\notag\\
		&=\ii\alpha_1^\nu\alpha_2^\rho V_\nu^{mp}V_\rho^{pn}
		\frac{I_T(s)-I_T(\Delta_{mp}-\omega_1)}{\Delta_{pn}-\omega_2},
	\end{align}
	where we used $\Delta_{mp}+\Delta_{pn}=\Delta_{mn}$ and $\omega_1+\omega_2=\omega_3$. For off-resonant intermediate states, $I_T(\Delta_{mp}-\omega_1)$ remains bounded near $s=0$, whereas $I_T(0)=T$. Adding the reverse time ordering and summing over $p$, the selected resonant contribution is
	\begin{equation}
		c_{(2),\mathrm{seq,res}}^{mn}(T)
		=\ii\alpha_1^\nu\alpha_2^\rho S_{\nu\rho}^{mn}I_T(s),
	\end{equation}
	where
	\begin{equation}
		S_{\nu\rho}^{mn}=\sum_{p=1}^{N}\left[
		\frac{V_{\nu}^{mp}V_{\rho}^{pn}}{\Delta_{pn}-\omega_2}
		+\frac{V_{\rho}^{mp}V_{\nu}^{pn}}{\Delta_{pn}-\omega_1}\right].
		\label{SM-eq:generalS}
	\end{equation}
	All virtual-transition denominators are assumed nonzero on the resonant shell.
	
	\paragraph*{Resonant transition amplitudes.}
	Adding the direct and sequential two-quantum amplitudes gives
	\begin{align}
		c_{(2),\mathrm{res}}^{mn}(T)
		&=c_{(2),\mathrm{dir,res}}^{mn}(T)+c_{(2),\mathrm{seq,res}}^{mn}(T)\notag\\
		&=-\ii\alpha_1^\nu\alpha_2^\rho(W_{\nu\rho}^{mn}-S_{\nu\rho}^{mn})I_T(s).
	\end{align}
	Writing $c_{(j),\mathrm{res}}^{mn}(T)=-\ii M_j^{mn}I_T(s)$ for $j=1,2$, we identify the resonant vertices
	\begin{equation}
		M_1^{mn}=V_\sigma^{mn}\alpha_3^\sigma,\qquad
		M_2^{mn}=\alpha_1^\nu\alpha_2^\rho(W_{\nu\rho}^{mn}-S_{\nu\rho}^{mn}).
		\label{SM-eq:poleVertices72}
	\end{equation}
	The interference of $M_1^{mn}$ with the direct and sequential parts of $M_2^{mn}$ yields the cubic $VW$ and $VVV$ terms, respectively.
	
	\subsection{Third-order current injection}
	\label{SM-subsec:injectionPole72}
	Adding the one- and two-quantum resonant amplitudes
	through second order in the drive gives
	\begin{equation}
		\begin{aligned}
			c_{\mathrm{res}}^{mn}(T)
			&=c_{(1),\mathrm{res}}^{mn}(T)
			+c_{(2),\mathrm{res}}^{mn}(T)\\
			&=-\ii(M_1^{mn}+M_2^{mn})
			I_T(\Delta_{mn}-\omega_3).
		\end{aligned}
		\label{SM-eq:poleAmp72}
	\end{equation}
	Using Eq.~\eqref{SM-eq:singleTimeKernel}, the normalized finite-time resonance kernel is
	\begin{equation}
		\delta_T(s)=\frac{|I_T(s)|^2}{2\pi T}
		=\frac{T}{2\pi}\operatorname{sinc}^2(sT/2)
		\xrightarrow[T\to\infty]{\rm dist.}\delta(s).
		\label{SM-eq:finiteWidth158}
	\end{equation}
	The kernel has unit integral and width of order $T^{-1}$. The transition probability from band $n$ to band $m$ is $P_{m\leftarrow n}(T)=|c^{mn}(T)|^2$. For $m\ne n$, the zeroth-order amplitude vanishes, so through third order in the driving amplitudes,
	\[
	P_{m\leftarrow n}(T)=|c_{(1)}^{mn}(T)|^2
	+2\operatorname{Re}[(c_{(1)}^{mn}(T))^*c_{(2)}^{mn}(T)]+O(A^4).
	\]
	We focus on the cubic interference term in Eq.~\eqref{SM-eq:poleAmp72}.
	The selected rate is the distributional limit
	$\Gamma_{m\leftarrow n}^{(3)}=\lim_{T\to\infty}P_{m\leftarrow n,\mathrm{res}}^{(3)}(T)/T$
	after extracting the cubic coefficient in the weak-drive expansion.
	Using Eq.~\eqref{SM-eq:finiteWidth158}, Fermi's golden rule~\cite{SM-Atanasov1996,SM-Rioux2011,SM-RiouxReview2012}
	gives the probability and rate
	\begin{subequations}\label{SM-eq:poleProb72}
		\begin{align}
			P_{m\leftarrow n,\mathrm{res}}^{(3)}(T)
			&=2|I_T(\Delta_{mn}-\omega_3)|^2
			\operatorname{Re}[(M_1^{mn})^*M_2^{mn}],\\
			\Gamma_{m\leftarrow n}^{(3)}
			&=4\pi\delta(\Delta_{mn}-\omega_3)
			\operatorname{Re}[(M_1^{mn})^*M_2^{mn}].\label{SM-eq:reality63}
		\end{align}
	\end{subequations}
	The cubic contribution can have either sign. The finite-$T$ expression retains only the selected resonant term; other frequency channels and transients are included in the full pulse calculation below. At exact resonance the perturbative population scales as $T^2$, while the resonance width scales as $T^{-1}$, yielding a finite integrated rate. The weak-drive limit and parameter integration precede the long-time limit.
	
	For a band-diagonal noninteracting ensemble, forward absorption and reverse stimulated emission have conjugate vertices on the shell, since the emission time orderings interchange the real detunings. The net rate is therefore weighted by $\nu_n-\nu_m$, with $\nu_j$ the initial occupation (for fermions, $\nu_n(1-\nu_m)-\nu_m(1-\nu_n)=\nu_n-\nu_m$). The interference phase is $\Theta=\varphi_1+\varphi_2-\varphi_3$. A transition changes a diagonal observable by $O_{\mu,mm}-O_{\mu,nn}$, which equals $\partial_\mu\Delta_{mn}$ for $O_\mu=\partial_\mu H$.
	
	\paragraph{Current injection tensor.}
	Define $j_\mu(\bq)=\langle\partial_\mu H\rangle_{\bq}$ and $J_\mu=\int_{\bq}j_\mu$, with $\int_{\bq}=\int_{\mathcal U}\dd^4q/(2\pi)^4$ over an oriented integration region $\mathcal U$. Momentum derivatives give particle currents, whereas control derivatives give generalized responses. After the pulse, the third-order current change due to population redistribution reads
	\begin{equation*}
		\Delta J_\mu^{(3)}(T)
		=\int_{\bq}\sum_n\sum_{m\ne n}
		\nu_n(\partial_\mu\Delta_{mn})
		P_{m\leftarrow n}^{(3)}(T),
	\end{equation*}
	where interband oscillations are averaged out. Retaining the selected sum-frequency contribution, the secular injection rate is $\dot J_\mu^{(3)}=\lim_{T\to\infty}\Delta J_{\mu,\mathrm{res}}^{(3)}(T)/T$. For a fixed frequency assignment (no sum over the input indices $\nu,\rho,\sigma$), Eq.~\eqref{SM-eq:reality63} gives
	\begin{align}
		\dot J_\mu^{(3)}&=\int_{\bq}\sum_{n\to m}(\nu_n-\nu_m)
		(\partial_\mu\Delta_{mn})\Gamma_{m\leftarrow n}^{(3)}\notag\\
		&=\operatorname{Re}[\eta_{\mu;\nu\rho\sigma}^{(3)}
		\alpha_1^\nu\alpha_2^\rho(\alpha_3^\sigma)^*],\notag\\
		\eta_{\mu;\nu\rho\sigma}^{(3)}&=4\pi\int_{\bq}\sum_{n\to m}
		(\nu_n-\nu_m)\delta(\Delta_{mn}-\omega_3)
		(\partial_\mu\Delta_{mn})V_\sigma^{nm}
		(W_{\nu\rho}^{mn}-S_{\nu\rho}^{mn}).
		\label{SM-eq:etaSM91}
	\end{align}
	Here $n\to m$ denotes absorption channels with $\Delta_{mn}>0$.
	
	The tensor is defined for coordinate shifts rather than electric fields (see Refs.~\cite{SM-Aversa1995,SM-Ventura2017} for optical gauge conventions). Introducing the normalized field amplitude $\mathcal E^\mu(\omega)=\ii\omega\alpha^\mu(\omega)$, the drive product becomes $-\ii\mathcal E_1^\nu\mathcal E_2^\rho(\mathcal E_3^\sigma)^*/(\omega_1\omega_2\omega_3)$, changing the measured quadrature. For momentum coordinates, the physical electric field is recovered by restoring charge and momentum units; for control coordinates, this is a formal conversion.
	
	At zero relative phase, we define the rescaled
	Levi-Civita contraction of the injection tensor,
	involving all $4!=24$ permutations of the output
	and three input indices, as
	\begin{equation}
		\cK_{\rm full}^{(3)}=-\frac{(2\pi)^4}{4\pi}
		\operatorname{Re}[\epsilon^{\mu\nu\rho\sigma}\eta_{\mu;\nu\rho\sigma}^{(3)}],\qquad \epsilon^{1234}=1.
	\end{equation}
	The normalization removes the phase-space factor and the prefactor from Fermi's golden rule. The overall minus sign compensates for the sign of the sequential contribution in Eq.~\eqref{SM-eq:etaSM91}, which survives antisymmetrization. We retain only the resonant population-injection contribution; regular coherences and the explicit drive dependence of the current operator are excluded. Post-pulse averaging suppresses interband beating.
	
	\subsection{Antisymmetric response and interband quantum geometry}
	\label{SM-subsec:generalNtorsion}
	Substituting the microscopic injection tensor into the definition gives
	\begin{align}
		\cK_{\rm full}^{(3)}={}-\sum_{n\to m}\int_{\mathcal U}\dd^4q\,(\nu_n-\nu_m)\delta(\Delta_{mn}-\omega_3)
		\operatorname{Re}[\epsilon^{\mu\nu\rho\sigma}(\partial_\mu\Delta_{mn})V_\sigma^{nm}(W_{\nu\rho}^{mn}-S_{\nu\rho}^{mn})],
	\end{align}
	where $\dd^4q=\dd q^1\wedge\dd q^2\wedge\dd q^3\wedge\dd q^4$. The direct two-quantum transition contributes to the general injection tensor in Eq.~\eqref{SM-eq:etaSM91}, but cancels upon input antisymmetrization because $W_{\nu\rho}=W_{\rho\nu}$. Only the sequential contribution therefore enters the selected antisymmetric response. We define the reduced sequential injection kernel
	\begin{equation}
		T_{\mu;\nu\rho\sigma}^{mn}=(\partial_\mu\Delta_{mn})V_\sigma^{nm}S_{\nu\rho}^{mn}.
		\label{SM-eq:generalT}
	\end{equation}
	To evaluate the antisymmetric contribution of
	$S_{\nu\rho}^{mn}$ to Eq.~\eqref{SM-eq:generalT}, we introduce the
	velocity one-forms $V^{mn}=V_\mu^{mn}\dd q^\mu$,
	with $V^{nn}=\dd E_n$.
	Using Eq.~\eqref{SM-eq:generalS}, we obtain
	\begin{equation}
		S_{\nu\rho}^{mn}\dd q^\nu\wedge\dd q^\rho
		=\sum_p\left(
		\frac{1}{\Delta_{pn}-\omega_2}
		-\frac{1}{\Delta_{pn}-\omega_1}
		\right)V^{mp}\wedge V^{pn}.
	\end{equation}
	Repeated coordinate indices are summed over. On resonance, $\Delta_{mn}=\omega_3=\omega_1+\omega_2$,
	the endpoint intermediate bands $p=n,m$ have the same frequency coefficient. Their combined contribution is
	\begin{align}
		\left(\frac{1}{\omega_1}-\frac{1}{\omega_2}\right)
		\bigl(V^{mn}\wedge\dd E_n+\dd E_m\wedge V^{mn}\bigr)
		=-\left(\frac{1}{\omega_1}-\frac{1}{\omega_2}\right)
		V^{mn}\wedge\dd\Delta_{mn}.
		\label{SM-eq:endpoints63}
	\end{align}
	Contracting Eq.~\eqref{SM-eq:generalT} with the Levi-Civita tensor and using the differential-form representation gives
	\begin{equation}
		\epsilon^{\mu\nu\rho\sigma}
		T_{\mu;\nu\rho\sigma}^{mn}\dd^4q
		=
		\dd\Delta_{mn}\wedge
		(S_{\nu\rho}^{mn}\dd q^\nu\wedge\dd q^\rho)
		\wedge V^{nm}.
	\end{equation}
	Substituting Eq.~\eqref{SM-eq:endpoints63}, the combined endpoint contribution vanishes since
	$\dd\Delta_{mn}\wedge\dd\Delta_{mn}=0$. More strongly, for each fixed output $\mu$, the six input permutations select $V^{mn}\wedge\dd\Delta_{mn}\wedge V^{nm}$. This three-form is purely imaginary because $V^{nm}=(V^{mn})^*$ and $\dd\Delta_{mn}$ is real. Hence its real part vanishes separately for each output on resonance. At finite $T$, the direct quadratic vertex still cancels in the input-antisymmetrized cubic coefficient, whereas the endpoint terms need not vanish.
	The off-resonant frequency-ordering difference is
	\begin{equation}
		\Phi_{pn}(\omega_1,\omega_2)
		=\frac{1}{\Delta_{pn}-\omega_2}
		-\frac{1}{\Delta_{pn}-\omega_1}.
		\label{SM-eq:generalPhi}
	\end{equation}
	The input antisymmetrization converts the sum of time orderings into $\Phi_{pn}$. The full four-index contraction then gives
	\begin{align}
		&\operatorname{Re}\bigl[\epsilon^{\mu\nu\rho\sigma}
		T_{\mu;\nu\rho\sigma}^{mn}\bigr]\,
		\dd^4q
		=\dd\Delta_{mn}\wedge\cG^{mn},\label{SM-eq:general4form}\\
		&\cG^{mn}(q;\omega_1,\omega_2)
		\equiv\operatorname{Re}\sum_{p\ne n,m}\Phi_{pn}
		\bigl(V^{mp}\wedge V^{pn}\wedge V^{nm}\bigr).
		\label{SM-eq:general3formV}
	\end{align}
	This resonant identity requires neither chiral nor $\mathcal{PT}$ symmetry. The transition-resolved $\cG^{mn}$ is not in general a gerbe curvature.
	
	Define the Berry one-forms $\mathcal A^{mn}=\ii\langle u_m|\dd u_n\rangle$, $\mathcal A^n=\mathcal A^{nn}$, and the curvature $\mathcal F^n=\dd\mathcal A^n$. Using $V^{mn}=\ii\Delta_{mn}\mathcal A^{mn}$ for $m\ne n$ gives
	\begin{align}
		\cG^{mn}
		&=\operatorname{Re}\left[\ii\sum_{p\ne n,m}
		w^{mnp}\,\mathcal A^{nm}\wedge\mathcal A^{mp}\wedge\mathcal A^{pn}\right],
		\label{SM-eq:general3formr}\\
		w^{mnp}&=\Delta_{mn}\Delta_{mp}\Delta_{pn}
		\frac{\omega_2-\omega_1}
		{(\Delta_{pn}-\omega_2)(\Delta_{pn}-\omega_1)},
		\label{SM-eq:generalw}
	\end{align}
	The real part follows from the zero-relative-phase condition ($\Theta=0$) used in defining $\cK_{\rm full}^{(3)}$. Under $|u_j\rangle\mapsto e^{\ii\chi_j}|u_j\rangle$, $\mathcal A^{mn}\mapsto e^{\ii(\chi_n-\chi_m)}\mathcal A^{mn}$ for $m\ne n$, so every cyclic product is gauge invariant. The weights contain only spectral data and drive frequencies. For distinct bands define
	\begin{equation}
		\tau_{nmp}=\operatorname{Re}[\ii\mathcal A^{nm}\wedge\mathcal A^{mp}\wedge\mathcal A^{pn}],\qquad
		\cG^{mn}=\sum_{p\ne n,m}w^{mnp}\tau_{nmp}.
		\label{SM-eq:zgpquartertriangle}
	\end{equation}
	Cyclic permutation and reversal leave $\tau_{nmp}$ unchanged (the latter follows from Hermiticity and antisymmetry of the wedge product).
	
	\paragraph{Differential-form conventions.}
	With repeated parameter indices summed and normalized antisymmetrization in brackets, the form conventions are
	\begin{align}
		\mathcal A^{mn}&=\mathcal A_{\mu}^{mn}\,\dd q^\mu,\qquad
		\mathcal F^{n}=\tfrac12\mathcal F_{\mu\nu}^{n}\,\dd q^\mu\wedge\dd q^\nu,\notag\\
		B^{(n)}&=\tfrac12 B_{\mu\nu}^{(n)}\,\dd q^\mu\wedge\dd q^\nu,\qquad
		\cH^{(n)}=\tfrac1{3!}\cH_{\mu\nu\rho}^{(n)}\,\dd q^\mu\wedge\dd q^\nu\wedge\dd q^\rho,\notag\\
		\cG^{mn}&=\tfrac1{3!}\cG_{\mu\nu\rho}^{mn}\,\dd q^\mu\wedge\dd q^\nu\wedge\dd q^\rho.
		\label{SM-eq:components65}
	\end{align}
	Here $\mathcal F_{\mu\nu}^n=\partial_\mu\mathcal A_\nu^n-\partial_\nu\mathcal A_\mu^n$ and $\cH_{\mu\nu\rho}^{(n)}=3\partial_{[\mu}B_{\nu\rho]}^{(n)}$ when $B^{(n)}$ is defined. The components of $\cG^{mn}$ are $3!$ times the normalized antisymmetrization of the weighted cyclic product. The four-form identity holds in the ambient tangent space at resonant points; shell integration uses the pullback.
	
	\paragraph{Relation to interband torsion.}
	The complete eigenframe obeys
	$\dd\mathcal A=\ii\mathcal A\wedge\mathcal A$, giving
	\begin{align}
		\mathcal F^n
		&=\ii\sum_{p\ne n}
		\mathcal A^{np}\wedge\mathcal A^{pn},
		\label{SM-eq:berryCompleteness178}\\
		D^{nm}\mathcal A^{mn}
		&=\dd\mathcal A^{mn}
		+\ii(\mathcal A^n-\mathcal A^m)\wedge\mathcal A^{mn}
		=\ii\sum_{p\ne n,m}
		\mathcal A^{mp}\wedge\mathcal A^{pn}.
		\label{SM-eq:generalDr}
	\end{align}
	The real part of the interband torsion three-form
	$\mathscr K^{nm}=\mathcal A^{nm}\wedge
	D^{nm}\mathcal A^{mn}$~\cite{SM-Jankowski2024} is therefore
	\begin{equation}
		\operatorname{Re}\mathscr K^{nm}
		=\sum_{p\ne n,m}\tau_{nmp}.
		\label{SM-eq:generalKgeom}
	\end{equation}
	Thus $\mathcal G^{mn}$ is a spectrally weighted
	counterpart of the real interband torsion.
	
	\subsection{Resonant geometric flux and DD sum rule}
	\label{SM-subsec:generalsuff}
	Substituting the four-form identity into the antisymmetrized response yields
	\begin{equation}
		\cK_{\rm full}^{(3)}=\sum_{n\to m}\int_{\mathcal U}(\nu_n-\nu_m)\delta(\Delta_{mn}-\omega_3)\dd\Delta_{mn}\wedge\cG^{mn}.
	\end{equation}
	For a regular resonant shell $\Sigma_{mn}=\{\bq:\Delta_{mn}=\omega_3\}$, with $\dd\Delta_{mn}\ne0$ on $\Sigma_{mn}$, the coarea identity gives
	\begin{equation}
		\int_{\mathcal U}\delta(\Delta_{mn}-\omega_3)\dd\Delta_{mn}\wedge\cG^{mn}=\int_{\Sigma_{mn}\cap\mathcal U}\cG^{mn}.
		\label{SM-eq:generalcoarea}
	\end{equation}
	The shell is oriented by increasing gap, and $\mathcal G^{mn}$ on the right-hand side denotes its pullback to the shell. Thus for completely sampled shells with constant occupations,
	\begin{equation}
		\cK_{\rm full}^{(3)}=\sum_{n\to m}(\nu_n-\nu_m)\int_{\Sigma_{mn}}\cG^{mn}.
		\label{SM-eq:etaKSM91}
	\end{equation}
	For nonuniform occupations, the occupation difference stays inside the integral. The coarea identity requires regular, not necessarily closed, shells. This geometric flux relation is independent of the tensor-monopole models below. A regular three-dimensional resonant shell requires four parameter coordinates, in contrast to the frequency-integrated three-dimensional probes~\cite{SM-Jankowski2024,SM-Jankowski2026,SM-JankowskiChirality2026}.

	\paragraph*{Tensor gauge freedom and scalar-field construction.}
	Following the scalar-field construction of tensor Berry connections~\cite{SM-ZhuGoldmanPalumbo2020,SM-Jankowski2026}, we use
	\begin{equation}
		B^{(n)}=\phi_n\mathcal F^n,\qquad
		\cH^{(n)}=\dd B^{(n)}=\dd\phi_n\wedge\mathcal F^n,
	\end{equation}
	where $\dd\mathcal F^n=0$. The tensor gauge transformation
	$B^{(n)}\mapsto B^{(n)}+\dd\xi_n$, with a one-form $\xi_n$,
	leaves $\cH^{(n)}$ invariant since $\dd^2\xi_n=0$~\cite{SM-PalumboGoldman2018,SM-PalumboGoldman2019}.
	
	This tensor gauge freedom is distinct from the $U(1)$ Bloch gauge freedom.
	Under $|u_n\rangle\mapsto e^{\ii\chi_n}|u_n\rangle$,
	$\mathcal A^n\mapsto\mathcal A^n-\dd\chi_n$.
	A scalar field defined by $\kappa_n\int_{\gamma_{\bq}}\mathcal A^n$ would then shift, at fixed initial value, by
	$-\kappa_n[\chi_n(\bq)-\chi_n(\bq_0)]$, changing the local curvature by
	$-\kappa_n\dd\chi_n\wedge\mathcal F^n$ in general.
	To obtain a Bloch-gauge-invariant construction, choose a fixed reference orbital $|e_n\rangle$ with nonvanishing eigenstate overlap for the lower band of the three-band model and bands $1,2$ of the four-band model. Define
	\begin{equation}
		\vartheta_n=\arg\langle e_n|u_n\rangle,\qquad
		\overline{\mathcal A}^{n}=\mathcal A^n+\dd\vartheta_n.
		\label{SM-eq:referenceConnection178}
	\end{equation}
	Since $\vartheta_n\mapsto\vartheta_n+\chi_n$, $\overline{\mathcal A}^n$ is invariant under Bloch rephasing, with $\dd\overline{\mathcal A}^n=\mathcal F^n$.
	It equals the Berry connection in the reference gauge ($\vartheta_n=0$), specified in Secs.~\ref{SM-subsec:fixedGaugeSM} and \ref{SM-subsec:fourBandSign72}. A different reference orbital can change the local Chern--Simons representative.
	We therefore define the local scalar field by
	\begin{equation}
		\phi_n(\bq)=\phi_n(\bq_0)+\kappa_n\int_{\gamma_{\bq}}\overline{\mathcal A}^n,
	\end{equation}
	where $\gamma_{\bq}$ belongs to a prescribed, locally smooth path family from $\bq_0$ to $\bq$ and $\kappa_n$ fixes the normalization and orientation. For fixed reference orbital, path, and initial value, $\phi_n$, $B^{(n)}$, and $\cH^{(n)}$ are invariant under Bloch rephasing.
	
	The initial value can be set to zero. As in Ref.~\cite{SM-Jankowski2026}, moving the base point from $\bq_0$ to $\bq_1$ with compatible path concatenation gives $\phi_n'=\phi_n+C_n$, with
	\begin{equation}
		C_n=\phi'_n(\bq_1)-\phi_n(\bq_0)
		-\kappa_n\int_{\bq_0}^{\bq_1}\overline{\mathcal A}^n.
	\end{equation}
	Here the old path is the concatenation of the fixed connecting path $\bq_0\to\bq_1$ and the new path $\bq_1\to\bq$, so $C_n$ is independent of $\bq$. This induces the tensor gauge transformation
	\begin{equation}
		B^{(n)}\mapsto B^{(n)}+C_n\mathcal F^n
		=B^{(n)}+\dd\xi_n,\qquad
		\xi_n=C_n\overline{\mathcal A}^n.
	\end{equation}
	Thus $\cH^{(n)}$ is unchanged. More generally, consider two paths $\gamma_{\bq}$ and $\gamma'_{\bq}$ with the same base point, endpoint, and initial scalar-field value. Their difference defines a closed loop $\ell_{\bq}=\gamma'_{\bq}-\gamma_{\bq}$, traversing $\gamma'_{\bq}$ and returning along $\gamma_{\bq}$. The scalar field shifts as $\phi_n\mapsto\phi_n+f_n(\bq)$, where
	\begin{equation}
		f_n(\bq)=\kappa_n\oint_{\ell_{\bq}}\overline{\mathcal A}^n
		=\kappa_n\int_{\mathcal S_{\bq}}\mathcal F^n,
	\end{equation}
	provided the loop bounds an oriented surface $\mathcal S_{\bq}$ within the reference patch. The induced changes are
	\begin{equation}
		B'^{(n)}-B^{(n)}=f_n\mathcal F^n,\qquad
		\cH'^{(n)}-\cH^{(n)}=\dd f_n\wedge\mathcal F^n.
	\end{equation}
	If $\dd f_n\wedge\mathcal F^n=0$, the two-form
	$f_n\mathcal F^n$ is closed and hence locally exact
	by the Poincar\'e lemma. The path change thus induces
	a tensor gauge transformation
	\begin{equation}
		B'^{(n)}=B^{(n)}+\dd\xi_n,\qquad
		\dd\xi_n=f_n\mathcal F^n,
	\end{equation}
	with $\dd^2\xi_n=\dd f_n\wedge\mathcal F^n=0$,
	ensuring $\cH'^{(n)}=\cH^{(n)}$.
	In general, however, $\xi_n\ne f_n\overline{\mathcal A}^n$.
	Arbitrary path changes need not preserve the curvature.
	
	\paragraph*{Chern--Simons representation.}
	We now establish the Chern--Simons representation $\cH^{(n)}=\kappa_n\overline{\mathcal A}^n\wedge\mathcal F^n$. For nonzero $\kappa_n\mathcal F^n$, the relation $\dd\phi_n=\kappa_n\overline{\mathcal A}^n$ would imply $\dd^2\phi_n=\kappa_n\mathcal F^n\ne0$ and is therefore inconsistent. Since $\cH^{(n)}=\dd\phi_n\wedge\mathcal F^n$, the required condition is instead
	\begin{equation}
		(\dd\phi_n-\kappa_n\overline{\mathcal A}^n)\wedge\mathcal F^n=0,
	\end{equation}
	which we verify explicitly below.
	
	For the explicit eigenstates of Secs.~\ref{SM-sec:threebandSM} and \ref{SM-sec:fourbandSM}, we fix the Bloch gauge by requiring the reference-orbital component to be real and positive, so that $\vartheta_n=0$ and $\overline{\mathcal A}^n=\mathcal A^n$. In this gauge, the eigenstates consist of a normalized parameter-dependent two-component spinor $z$ and a normalized parameter-independent component or spinor, each with weight $1/2$. We parameterize $z$ as
	\begin{equation}
		z=\begin{pmatrix}\sqrt{1-\zeta}\,e^{-\ii\alpha}\\\sqrt{\zeta}\,e^{-\ii\beta}\end{pmatrix},\qquad 0\leq\zeta\leq1,
		\label{SM-eq:fgphase57}
	\end{equation}
	where $\zeta=|z_2|^2$ and $\alpha,\beta$ are spinor phases, not drive phases. In local phase coordinates the Berry forms are
	\begin{equation}
		\mathcal A^n=\frac{\ii}{2}z^\dagger\dd z=\tfrac12[\dd\alpha+\zeta\dd(\beta-\alpha)],\qquad
		\mathcal F^n=\tfrac12\dd\zeta\wedge\dd(\beta-\alpha).
		\label{SM-eq:fgAF57}
	\end{equation}
	For these models, we construct the scalar field on local phase branches of the spinor sphere $S_z^3$ and pull it back via $z=z(\bq)$. The prescribed paths are taken in $S_z^3$; no lift of each path to parameter space is required. Starting from the spinor-space base point $z_0$ with coordinates $(\zeta_0,0,0)$, where $0<\zeta_0<1$, first vary $\alpha,\beta$ at fixed $\zeta_0$ and then vary $\zeta$ at fixed phases. Eq.~\eqref{SM-eq:fgAF57} gives
	\begin{align}
		\phi_n&=\phi_n(z_0)+\tfrac{\kappa_n}{2}[(1-\zeta_0)\alpha+\zeta_0\beta],\\
		\dd\phi_n&=\kappa_n\mathcal A^n+\Lambda_n,\qquad
		\Lambda_n=\tfrac{\kappa_n}{2}(\zeta_0-\zeta)\dd(\beta-\alpha).
	\end{align}
	The identity $\dd^2\phi_n=0$ implies that the auxiliary
	one-form $\Lambda_n$ satisfies
	$\dd\Lambda_n=-\kappa_n\mathcal F^n$.
	Moreover, its explicit form gives
	$\Lambda_n\wedge\mathcal F^n=0$ by Eq.~\eqref{SM-eq:fgAF57}.
	Hence
	\begin{equation}
		\cH^{(n)}=\dd\phi_n\wedge\mathcal F^n
		=\kappa_n\mathcal A^n\wedge\mathcal F^n
		=\tfrac{\kappa_n}{4}\dd\alpha\wedge\dd\zeta\wedge\dd\beta.
	\end{equation}
	To illustrate a curvature-preserving path change at fixed endpoints, first move along $\zeta$ from $(\zeta_0,0,0)$ to $(\zeta_1,0,0)$, then vary the phases at fixed $\zeta_1$, and finally vary $\zeta$ to reach $(\zeta,\alpha,\beta)$. Since $\mathcal A^n$ has no $\dd\zeta$ component, the shift is
	\begin{equation}
		f_n=\tfrac{\kappa_n}{2}(\zeta_1-\zeta_0)(\beta-\alpha),
		\qquad \dd f_n\wedge\mathcal F^n=0,
	\end{equation}
	where $\zeta_1$ is fixed, with $0<\zeta_1<1$. Explicitly, on the local phase branch,
	\begin{equation}
		\xi_n=-\tfrac{\kappa_n}{8}(\zeta_1-\zeta_0)(\beta-\alpha)^2\dd\zeta,
		\qquad \dd\xi_n=f_n\mathcal F^n.
	\end{equation}
	Thus the two paths give tensor-gauge-equivalent potentials and the same curvature. For $\zeta_0=1/2$, the scalar field is proportional to the real part of the logarithmic scalar field of Ref.~\cite{SM-ZhuGoldmanPalumbo2020} evaluated in the same reference gauge, up to a constant.
	
	\paragraph*{Global tensor gauge structure.}
	The scalar field is only locally defined. Regular tensor gauge potentials on the patches $\zeta<1$ and $\zeta>0$ are
	\begin{align}
		B_N^{(n)}&=-\tfrac{\kappa_n}{4}\zeta\,\dd\alpha\wedge\dd\beta,&
		B_S^{(n)}&=\tfrac{\kappa_n}{4}(1-\zeta)\,\dd\alpha\wedge\dd\beta,\notag\\
		B_N^{(n)}-B_S^{(n)}&=-\tfrac{\kappa_n}{4}\dd\alpha\wedge\dd\beta,&
		\dd B_N^{(n)}&=\dd B_S^{(n)}=\cH^{(n)}.
		\label{SM-eq:fgpatch57}
	\end{align}
	These potentials are locally tensor-gauge equivalent to $\phi_n\mathcal F^n$ wherever the latter is defined. On the overlap $(0,1)\times T^2$, their difference is locally $\dd(-\kappa_n\alpha\,\dd\beta/4)$, with no globally single-valued primitive for $\kappa_n\ne0$. Splitting $S_z^3$ at $\zeta=\zeta_*$, with $0<\zeta_*<1$, gives two solid tori with common boundary $T^2_{\zeta_*}$. For orientation $\dd\alpha\wedge\dd\zeta\wedge\dd\beta$, the boundary is oriented by $-\dd\alpha\wedge\dd\beta$ from the $N$ side. Stokes' theorem gives
	\begin{equation}
		\int_{S_z^3}\cH^{(n)}
		=\int_{T^2_{\zeta_*}}(B_N^{(n)}-B_S^{(n)})
		=\kappa_n\pi^2.
	\end{equation}
	Nonzero flux excludes a globally smooth $B^{(n)}$. Under pullback to a closed oriented linking sphere, the flux is multiplied by the degree of the spinor map. The standard tensor-monopole normalization and orientation~\cite{SM-PalumboGoldman2018,SM-PalumboGoldman2019,SM-ZhuGoldmanPalumbo2020} fix $\kappa_-=2$ and $\kappa_{1,2}=-2$ independently of the response (Secs.~\ref{SM-subsec:fixedGaugeSM} and \ref{SM-subsec:fourBandSign72}). Restoring the reference-orbital representation, we obtain
	\begin{equation}
		\cH^{(n)}=\kappa_n\overline{\mathcal A}^n\wedge\mathcal F^n.
		\label{SM-eq:generalCSrepresentation}
	\end{equation}
	The curvature is closed since $\dd\cH^{(n)}=\kappa_n\mathcal F^n\wedge\mathcal F^n=0$ by Eq.~\eqref{SM-eq:fgAF57}. Independently, the interband algebra in Secs.~\ref{SM-subsec:fixedGaugeSM} and \ref{SM-subsec:fourBandSign72} yields
	\begin{equation}
		\tau_{nmp}=\begin{cases}
			\overline{\mathcal A}^-\wedge\mathcal F^-, & \text{three bands ($n=-$)},\\[2pt]
			\tfrac12\overline{\mathcal A}^n\wedge\mathcal F^n, & \text{four bands ($n=1,2$)}.
		\end{cases}
		\label{SM-eq:generalTriangleCS179}
	\end{equation}
	See Eqs.~\eqref{SM-eq:fgtriangle57} and \eqref{SM-eq:fourTriangleExample173} for the algebraic proofs. The two constructions thus agree through a common reference Chern--Simons form.

	\paragraph*{DD sum rule.}
	Combining Eqs.~\eqref{SM-eq:zgpquartertriangle}, \eqref{SM-eq:generalTriangleCS179}, and \eqref{SM-eq:generalCSrepresentation} gives the correspondence of the Letter,
	\begin{equation}
		\cG^{mn}\big|_{\Sigma_{mn}}=\gamma^{mn}\cH^{(n)}\big|_{\Sigma_{mn}}.
		\label{SM-eq:generalcriterion}
	\end{equation}
	For the three-band model, define $w_0=w^{0\,-\,+}|_{\Sigma_{0-}}$ and $w_+=w^{+\,-\,0}|_{\Sigma_{+-}}$ [Eq.~\eqref{SM-eq:w}]. The spectral coefficient, evaluated on the respective shell, is
	\begin{equation}
		\gamma^{mn}=\begin{cases}
			w_m/2, & \text{three-band model ($n=-$)},\\[3pt]
			-\dfrac14\displaystyle\sum_{p\ne n,m}w^{mnp}, & \text{four-band model ($n=1,2$)}.
		\end{cases}
		\label{SM-eq:geometricCoefficients}
	\end{equation}
	For the two models these coefficients depend only on the gaps and drive frequencies, are constant on each respective shell, and are determined independently of the DD charge. For constant occupations, Eq.~\eqref{SM-eq:etaKSM91} gives
	\begin{equation}
		\cK_{\rm full}^{(3)}=\sum_{n\to m}(\nu_n-\nu_m)\gamma^{mn}\int_{\Sigma_{mn}}\cH^{(n)}.
		\label{SM-eq:generalfluxcriterion}
	\end{equation}
	For closed shells consistently oriented and homologous to a linking sphere $S_n^3$ in the region where $\dd\cH^{(n)}=0$, Stokes' theorem equates their curvature fluxes. The normalized integral charge of the tensor monopole is
	\begin{equation}
		\DD^{(n)}=\frac{1}{2\pi^2}\int_{S_n^3}\cH^{(n)}\in\mathbb Z.
		\label{SM-eq:bandDD175}
	\end{equation}
	Thus
	\begin{equation}
		\cK_{\rm full}^{(3)}=2\pi^2\sum_{n\to m}(\nu_n-\nu_m)\gamma^{mn}\DD^{(n)}.
		\label{SM-eq:bandResolvedSum175}
	\end{equation}
	If different shells enclose different net charges, the curvature fluxes in Eq.~\eqref{SM-eq:generalfluxcriterion} must be evaluated separately. For a single occupied lowest band, its charge can be extracted if the total spectral weight is nonzero. Multiple occupied bands generally give a weighted sum rather than an unweighted total; in our four-band model the occupied-band charges are equal.
	
	The flux relation, Eq.~\eqref{SM-eq:etaKSM91}, applies to arbitrary
	$N$; the DD sum rule additionally requires the geometric and spectral
	conditions stated above.
	
	\section{Chiral three-band tensor monopoles}
	\label{SM-sec:threebandSM}
	\subsection{Eigenstates and tensor Berry curvature}\label{SM-subsec:eigen3}
	Consider a chiral three-band Hamiltonian with a $1+2$ sublattice decomposition
	\begin{equation}
		H_3=\begin{pmatrix}0&f&g\\f^*&0&0\\g^*&0&0\end{pmatrix},\quad
		f=d_1+\ii d_2,\quad g=d_3+\ii d_4,
	\end{equation}
	with real smooth coefficients $d_a$ ($a=1,2,3,4$) and chiral symmetry $\Gamma H_3\Gamma=-H_3$,
	$\Gamma=\mathrm{diag}(1,-1,-1)$. The functions $d_a(\bq)$ need not be linear or separable.
	The initial occupation is $\nu_-=1$, $\nu_0=\nu_+=0$.
	For $r=|\bd|>0$, the nondegenerate eigenstates and energies are
	\begin{equation}
		|u_\pm\rangle=\frac1{\sqrt2}
		\begin{pmatrix}1\\\pm f^*/r\\\pm g^*/r\end{pmatrix},\qquad
		|u_0\rangle=\begin{pmatrix}0\\-g/r\\f/r\end{pmatrix},\qquad
		E_\pm=\pm r,\quad E_0=0.
		\label{SM-eq:eigen}
	\end{equation}
	For the occupied lower band, define $\mathcal A^-=\mathcal A^{--}$ and $\mathcal F^-=\dd\mathcal A^-$. In Secs.~\ref{SM-sec:threebandSM} and \ref{SM-sec:liebProtocol149}, write $B\equiv B^{(-)}$, $\cH\equiv\cH^{(-)}$, and $\DD\equiv\DD^{(-)}$, with $\cH=\dd B$ on each tensor-gauge patch. In the eigenframe of Eq.~\eqref{SM-eq:eigen},
	\begin{equation}
		\mathcal A^{-}=\ii\langle u_-|\dd u_-\rangle
		=\frac{d_1\dd d_2-d_2\dd d_1+d_3\dd d_4-d_4\dd d_3}{2r^2}.
	\end{equation}
	With $n_a=d_a/r$, the tensor Berry curvature of the chiral three-band family is~\cite{SM-PalumboGoldman2018,SM-PalumboGoldman2019}
	\begin{align}
		\cH&=\frac{\epsilon_{abcd}}{3!}\,n_a\,
		\dd n_b\wedge\dd n_c\wedge\dd n_d
		\label{SM-eq:H3}\\
		&=\frac{\epsilon_{abcd}d_a}{3!r^4}\,
		\dd(d_b)\wedge\dd(d_c)\wedge\dd(d_d)
		\equiv\mathcal V_{\rm out},\quad\epsilon_{1234}=+1.\notag
	\end{align}
	Here $\mathcal V_{\rm out}$ denotes the outward-oriented angular three-form
	in $\bd$ space, obtained by pulling back the unit $S^3$ volume form
	under $\bd\mapsto\widehat{\bm d}$. In parameter space, $\cH$ is its
	pullback by $\bd(\bq)$.
	On a closed oriented linking shell, $\DD=(2\pi^2)^{-1}
	\int_\Sigma\cH=\deg(\widehat{\bm d})$.
	\subsection{Tensor gauge field and interband geometry}
	\label{SM-subsec:fixedGaugeSM}
	\label{SM-subsec:fixedgauge57}
	The eigenframe of Eq.~\eqref{SM-eq:eigen} is already in the reference gauge of Sec.~\ref{SM-subsec:generalsuff}: $|e_-\rangle=(1,0,0)^T$, $z=(f^*,g^*)^T/r$, and $|u_\pm\rangle=(1,\pm z)^T/\sqrt2$, with $\vartheta_-=0$. The outward volume form in Eq.~\eqref{SM-eq:H3} equals $\dd\alpha\wedge\dd\zeta\wedge\dd\beta/2$ in these coordinates. The local potentials in Eq.~\eqref{SM-eq:fgpatch57} with $\kappa_-=2$ therefore yield
	\begin{equation}
		\cH=2\overline{\mathcal A}^-\wedge\mathcal F^-=\tfrac12\dd\alpha\wedge\dd\zeta\wedge\dd\beta.
		\label{SM-eq:fgCS57}
	\end{equation}
	
	\paragraph*{Interband three-form.}
	In the reference eigenframe of Eq.~\eqref{SM-eq:eigen}, differentiation gives
	\begin{equation}
		\mathcal A^{+-}=\mathcal A^{-+}=-\mathcal A^-,\qquad \mathcal A^{0+}=-\mathcal A^{0-}.
		\label{SM-eq:fginterband57}
	\end{equation}
	The partner term $\mathcal A^{-+}\wedge\mathcal A^{+-}$ vanishes, so Eq.~\eqref{SM-eq:berryCompleteness178} yields $\mathcal F^-=\ii\mathcal A^{-0}\wedge\mathcal A^{0-}$. Thus
	\begin{align}
		\tau_{-0+}&=\operatorname{Re}[\ii\mathcal A^{-0}\wedge\mathcal A^{0+}\wedge\mathcal A^{+-}]\notag\\
		&=\mathcal A^-\wedge\mathcal F^-=\tfrac12\cH.
		\label{SM-eq:fgtriangle57}
	\end{align}
	Since reversal leaves the real triangle invariant,
	\begin{equation}
		\tau_{-0+}=\tau_{-+0}=\tfrac12\cH.
		\label{SM-eq:fgvolume57}
	\end{equation}
	Since both $\tau_{-mp}$ and $\cH$ are invariant under Bloch rephasings, their equality in Eq.~\eqref{SM-eq:fgvolume57} holds in any Bloch gauge. The reference Chern--Simons form in Eq.~\eqref{SM-eq:generalTriangleCS179} provides the common geometric representative. The two absorption channels from the lowest band thus probe the same geometric three-form, with different spectral weights.
	
	\subsection{Two resonant shells and DD sum rule}\label{SM-subsec:shell3}
	
	For the occupied band $n=-$, the two absorption channels have $(m,p)=(0,+)$ and $(+,0)$, respectively, where $p$ is the unique intermediate band distinct from $n$ and $m$ after antisymmetrization. Using the on-shell weights $w_m$ defined in Sec.~\ref{SM-subsec:generalsuff}, Eq.~\eqref{SM-eq:zgpquartertriangle} gives at resonant points
	\begin{equation}
		\cG^{m-}=w_m\tau_{-mp}=\tfrac{w_m}{2}\cH,
		\label{SM-eq:tri}
	\end{equation}
	The gap triples $(\Delta_{m-},\Delta_{mp},\Delta_{p-})$ are $(r,-r,2r)$ and $(2r,r,r)$ for $m=0,+$, respectively. Writing $\Delta_{m-}=c_mr$ with $c_0=1$, $c_+=2$ and $\xi=\omega_1/\omega_3$, Eq.~\eqref{SM-eq:generalw} gives the two resonant shells and their weights:
	\begin{subequations}\label{SM-eq:w}
		\begin{align}
			\Sigma_{0-}(\omega_3)&:\;r=\omega_3, & w_0&=-\frac{2\omega_3^2(1-2\xi)}{(1+\xi)(2-\xi)},\\
			\Sigma_{+-}(\omega_3)&:\;r=\omega_3/2, & w_+&=-\frac{\omega_3^2}{1-2\xi}.
			\label{SM-eq:wplus157}
		\end{align}
	\end{subequations}
	Thus $\gamma^{m-}=w_m/2$ in Eq.~\eqref{SM-eq:generalcriterion}. For complete, regular shells oriented by increasing gap and homologous to the same linking sphere, each channel separately measures the lower-band charge:
	\begin{equation}
		\cK_m^{(3)}=\int_{\Sigma_{m-}}\cG^{m-}=\pi^2 w_m \DD^{(-)},\qquad m=0,+.
	\end{equation}
	Summing the two contributions gives
	\begin{subequations}\label{SM-eq:fullsum}
		\begin{align}
			\cK_{\mathrm{full}}^{(3)}
			&=\cK_0^{(3)}+\cK_+^{(3)}
			=-\pi^2\omega_3^2F(\xi)\DD,\label{SM-eq:fullsumRule157}\\
			F(\xi)&=-\frac{w_0+w_+}{\omega_3^2}=\frac1{1-2\xi}
			+\frac{2(1-2\xi)}{(1+\xi)(2-\xi)}.
			\label{SM-eq:fullsumFactor157}
		\end{align}
	\end{subequations}
	Both channels probe the same initial-band charge $\DD^{(-)}$. The allowed ratios satisfy $0<\xi<1$ and $\xi\ne1/2$; at $\xi=1/2$ the upper-band channel has a resonant intermediate flat band. The two spectral weights have the same sign throughout the allowed frequency range, so their contributions cannot cancel when they probe the same nonzero DD charge. Exchanging the two lower frequencies gives $F(1-\xi)=-F(\xi)$.
	
	\paragraph*{Higher-charge tensor monopoles.}
	The sum rule does not require linear dispersion. Consider the higher-order chiral three-band family of Ref.~\cite{SM-DingZhu2020}, in local coordinates and with positive energy scales absorbed into the coordinates,
	\[
	f=(q_x+\ii\chi q_y)^\ell,\qquad
	g=q_z+\ii q_w,\qquad \ell=1,2,\ldots,\quad \chi=\pm1.
	\]
	The spectrum is $E_{0}=0$, $E_{\pm}=\pm r$, where
	\[
	r=\sqrt{(q_x^2+q_y^2)^\ell+q_z^2+q_w^2}.
	\]
	The only zero is at the origin. Both level sets $r=\omega_3$ and $r=\omega_3/2$ are compact and regular for $\omega_3>0$. A regular target point on the linking sphere with nonzero first complex component has $\ell$ preimages, each with local degree $\chi$; hence $\DD=\chi\ell$. The spectral weights in Eq.~\eqref{SM-eq:w} are unchanged, because the two absorption gaps remain $r$ and $2r$. Consequently,
	\[
	\cK_m^{(3)}=\pi^2 w_m\chi\ell\quad(m=0,+),\qquad
	-\frac{\cK_{\rm full}^{(3)}}{\pi^2\omega_3^2F(\xi)}=\chi\ell.
	\]
	These are full four-coordinate responses. For the continuum split with $q_x,q_y$ as momenta, the projection of Sec.~\ref{SM-sec:projSM} gives $\beta_x+\beta_y=(q_x^2+q_y^2)^\ell/r^2=(d_1^2+d_2^2)/r^2$. Away from $q_x=q_y=0$, the map covers the target sphere $\ell$ times with the same local orientation. This multiplicity cancels in the ratio of weighted to full flux, and the spherical average gives $\Pi_{xy}=1/2$ on either shell. Although the Jacobian vanishes on $q_x=q_y=0$ for $\ell>1$, the shells remain regular and the directional weight extends continuously there. A generic lattice embedding requires its own projection factor.
	
	Letter Fig.~\ref{fig:higherCharge154} uses stationary microscopic shell integration of Eq.~\eqref{SM-eq:etaSM91} after antisymmetrization. For reproducibility, use $q_x+\ii q_y=s e^{\ii\theta}$, $q_z+\ii q_w=v e^{\ii\phi}$ with $s=(r\sqrt{u})^{1/\ell}$, $v=r\sqrt{1-u}$, $u\in[0,1]$ and $\theta,\phi\in[0,2\pi)$. The measure is
	\[
	\dd^4q=\frac{r^{1+2/\ell}}{2\ell}u^{1/\ell-1}\,\dd r\,\dd u\,\dd\theta\,\dd\phi.
	\]
	The radial delta function fixes $r=\omega_3/c_m$ with weight $1/c_m$. Gauss--Legendre and periodic trapezoidal quadrature reproduce the integer charges in Fig.~\ref{fig:higherCharge154} of the Letter. For $f=q_x^2-\lambda+\ii q_y$ and $g=q_z+\ii q_w$, two tensor monopoles with opposite DD charges exist for $\lambda>0$, merge at $\lambda=0$, and are absent for $\lambda<0$. Including both inverse branches gives zero net tensor curvature flux on a regular shell enclosing both nodes.

	\section{Lieb-lattice realization and detection of the DD charge}
	\label{SM-sec:liebProtocol149}
	\subsection{Lieb-lattice realization and local monopole charge}
	\label{SM-subsec:liebModel}
	
	For the two-dimensional Lieb lattice, define the mean hopping $J_i=(J_i^++J_i^-)/2=t_i/2>0$, imbalances $\delta_x=(J_x^+-J_x^-)/2$, $\delta_y=(J_y^--J_y^+)/2$, and $\lambda_i=\delta_i/J_i$. The physical coordinates are $(k_x,k_y,\lambda_x,\lambda_y)$.
	
	We set the nearest-neighbor spacing to unity and the Bravais
	lattice constant to $a=2$, with $\bm a_x=(2,0)$,
	$\bm a_y=(0,2)$, $\bm r_A=(0,0)$, $\bm r_B=(1,0)$,
	and $\bm r_C=(0,1)$.
	The real-space Hamiltonian reads
	\begin{align}
		H_{\rm I}&=\sum_{\bm R}a_{\bm R}^\dagger
		(J_x^+b_{\bm R}+J_x^-b_{\bm R-\bm a_x}
		\notag
		+J_y^+c_{\bm R}+J_y^-c_{\bm R-\bm a_y})
		+\mathrm{H.c.},\\
		J_x^\pm&=J_x\pm\delta_x
		=\tfrac{t_x}{2}(1\pm\lambda_x),\qquad
		J_y^\pm=J_y\mp\delta_y
		=\tfrac{t_y}{2}(1\mp\lambda_y).
		\label{SM-eq:rtb}
	\end{align}
	All hopping amplitudes are nonnegative for $|\lambda_i|\leq1$,
	so no hopping-phase engineering is required.
	
	Using the Fourier transformation
	$c_{\bm R,\alpha}=N^{-1/2}\sum_{\bm k}
	e^{\ii\bm k\cdot(\bm R+\bm r_\alpha)}
	c_{\bm k,\alpha}$,
	we obtain the Bloch Hamiltonian
	\begin{align}
		\widetilde H_3&=
		\begin{pmatrix}
			0&\widetilde f&\widetilde g\\
			\widetilde f^*&0&0\\
			\widetilde g^*&0&0
		\end{pmatrix},\\
		\widetilde f&=
		t_x(\cos k_x+\ii\lambda_x\sin k_x),\qquad
		\widetilde g=
		t_y(\cos k_y-\ii\lambda_y\sin k_y),
		\label{SM-eq:physicalModel}
	\end{align}
	where $\widetilde f=J_x^+e^{\ii k_x}+J_x^-e^{-\ii k_x}$
	and $\widetilde g=J_y^+e^{\ii k_y}+J_y^-e^{-\ii k_y}$.
	
	The physical Brillouin zone is $[-\pi/2,\pi/2)^2$,
	or equivalently $[0,\pi)^2$.
	In the above Fourier convention, the Bloch Hamiltonian
	satisfies
	\[
	\widetilde H_3(\bm k+\pi\bm e_i)
	=\mathcal W_i\widetilde H_3(\bm k)\mathcal W_i^\dagger,
	\qquad i=x,y,
	\]
	where $\mathcal W_x=\mathrm{diag}(1,-1,1)$ and
	$\mathcal W_y=\mathrm{diag}(1,1,-1)$ are the boundary
	sewing matrices.
	
	Introduce periodic controls $\lambda_x=\cos q_z$, $\lambda_y=\cos q_w$, with $q_z,q_w\in[0,2\pi)$; these are not physical momenta in the control-parameter implementation. In the BZ $[0,\pi)^2$, set $k_i=\kappa_i+\pi/2$ and apply the constant unitary $U=\mathrm{diag}(1,\ii,-\ii)$:
	\begin{equation}
		U\widetilde H_3
		(\bm\kappa+\tfrac{\pi}{2}(1,1);\bm\lambda)
		U^\dagger
		=H_3(\kappa_x,\kappa_y,q_z,q_w),
		\label{SM-eq:unitary}
	\end{equation}
	with
	\begin{align}
		d_1&=t_x\cos q_z\cos\kappa_x,\quad
		d_2=t_x\sin\kappa_x,\notag\\
		d_3&=t_y\cos q_w\cos\kappa_y,\quad
		d_4=-t_y\sin\kappa_y.
		\label{SM-eq:dmap}
	\end{align}
	The constant transformation preserves eigenstate geometry and $\partial_{k_i}=\partial_{\kappa_i}$. At $\bm\kappa=0$ and $\lambda_x=\lambda_y=0$ there is a spin-1 Maxwell point at $M$~\cite{SM-ZhuMaxwell2017}. Mixed quadratic vertices in the physical controls are generally nonzero but cancel from the antisymmetric response (Sec.~\ref{SM-subsec:generalNtorsion}); the full driven Hamiltonian is used in the dynamics.
	
	The physical parameter space is $T^2\times[-1,1]^2$,
	whereas the periodic parametrization in
	Eq.~\eqref{SM-eq:dmap} defines a $T^4$ base space.
	For the measurement protocol, we use the ordered physical
	coordinates $(\kappa_x,\kappa_y,\lambda_x,\lambda_y)$
	with $\lambda_x$ and $\lambda_y$ treated as independent
	controls. The Jacobian determinant of the corresponding
	map to $\bm d$ is
	\begin{equation}
		\det\mathcal J
		=t_x^2t_y^2\cos^2\kappa_x\cos^2\kappa_y.
		\label{SM-eq:liebJac157}
	\end{equation}
	The map is orientation preserving and invertible in the interior of the physical chart $|\kappa_x|,|\kappa_y|<\pi/2$ and $|\lambda_i|<1$. The node at $\bm\kappa=0$, $\bm\lambda=0$ has $\DD=1$. Since $r\ge\min(t_x,t_y)$ on the boundary of the chart, both resonant shells are complete and diffeomorphic to $S^3$ for $0<\omega_3<\min(t_x,t_y)$. Hence Eq.~\eqref{SM-eq:fullsumRule157} applies. The periodic $T^4$ cover and its glide quotient are considered next.
	
	\subsection{Momentum--parameter glides and nonorientable Brillouin zone}
	\label{SM-sec:glides92}
	
	\noindent\textit{Momentum--parameter glide symmetries.---}
	In the periodic coordinates $\bq_c=(\kappa_x,\kappa_y,q_z,q_w)$, the two glides are
	\begin{align}
		g_x:\ \bq_c&\mapsto
		(-\kappa_x,\kappa_y,q_z+\pi,q_w),\\
		g_y:\ \bq_c&\mapsto
		(\kappa_x,-\kappa_y,q_z,q_w+\pi).
	\end{align}
	The corresponding symmetry operators act on the Hamiltonian as
	\begin{align}
		\mathcal M_i H_3(\bq_c)\mathcal M_i^\dagger=H_3(g_i\bq_c),
	\end{align}
	where $\mathcal M_x=\mathrm{diag}(1,-1,1)$,
	$\mathcal M_y=\mathrm{diag}(1,1,-1)$ with $\mathcal M_i^2=I_3$ and $[\mathcal M_x,\mathcal M_y]=0$. Each glide reverses the orientation of the four-dimensional parameter space.
	
	\noindent\textit{Synthetic-lattice realization.---}
	Alternatively $q_z,q_w$ are synthetic momenta in coupled internal states~\cite{SM-OzawaPrice2019,SM-Bouhiron2024}. The term $\cos q_z\cos\kappa_x=[\cos(\kappa_x+q_z)+\cos(\kappa_x-q_z)]/2$ represents mixed physical--synthetic hopping. With synthetic translations $\hat T_z,\hat T_w$, staggered gauge transformations $\hat S_j=(-1)^{n_j}$ and reflections $\hat R_i$ about an $A$ site, the ideal translation-invariant lattice admits $\hat G_x=\hat R_x\hat S_z$, $\hat G_y=\hat R_y\hat S_w$. Their projective algebra is
	\begin{equation}
		\hat G_x\hat T_z\hat G_x^{-1}=-\hat T_z,\qquad \hat G_y\hat T_w\hat G_y^{-1}=-\hat T_w,
	\end{equation}
	with $[\hat G_x,\hat T_w]=[\hat G_y,\hat T_z]=0$, $\hat G_i^2=1$ and $[\hat G_x,\hat G_y]=0$, yielding the momentum-space glides~\cite{SM-Chen2022,SM-ZhangKNS2023}.
	
\begin{figure}[t]
		\centering
		\includegraphics[width=0.99\linewidth]
		{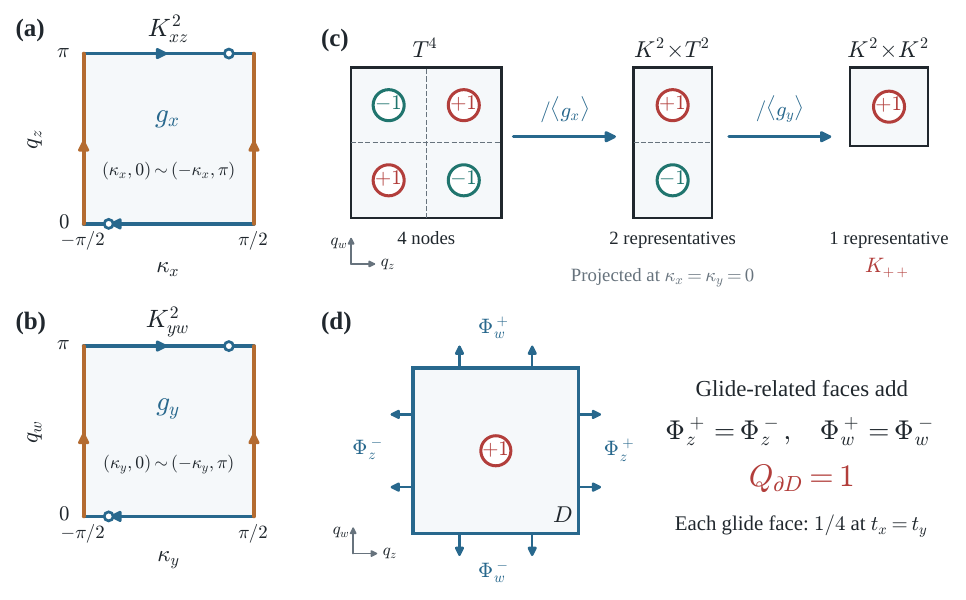}
		\caption{\textbf{Nonorientable Brillouin zone and a single tensor monopole.}
			(a,b) Klein-bottle polygons in the $(\kappa_x,q_z)$ and $(\kappa_y,q_w)$ planes. Orange edges are periodically sewn, blue edges are identified with reversed orientation; open circles mark matching points.
			(c) A single tensor monopole with local charge $+1$ in the orientation of $D$ is represented by four glide-related nodes on the orientable $T^4$ cover.
			(d) Three-dimensional face fluxes of the oriented domain $D$, projected onto $(q_z,q_w)$: glide-related contributions add to $Q_{\partial D}=1$ (each $1/4$ at $t_x=t_y$).}
		\label{SM-fig:glideorbit}
	\end{figure}

	\noindent\textit{Nonorientable Brillouin zone.---}
	The glides generate a free $\mathbb Z_2\times\mathbb Z_2$
	action on the original $T^4$ Brillouin zone, allowing
	a symmetry-reduced description in terms of the
	corresponding quotient space.
	Each identification, e.g.,
	$(\kappa_x,0)\sim(-\kappa_x,\pi)$, reduces the
	corresponding two-torus to a Klein bottle $K^2$.
	Therefore
	\begin{align}
		T^4/\langle g_x\rangle
		&\simeq K^2\times T^2,\\
		T^4/\langle g_x,g_y\rangle
		&\simeq K^2\times K^2.
	\end{align}
	A fundamental domain of the latter is
	\[
	D=[-\pi/2,\pi/2)^2\times[0,\pi)^2,
	\]
	with the boundary identifications of the two
	Klein-bottle factors illustrated in
	SFig.~\ref{SM-fig:glideorbit}(a,b).
	
	The nonorientable BZ hosts a single tensor monopole
	at $K_{++}$ with local charge $+1$ in the orientation
	of $D$. On the orientable $T^4$ cover, this monopole
	is represented by four nodes located at
	\[
	K_{s_zs_w}=(0,0,s_z\pi/2,s_w\pi/2),
	\qquad s_z,s_w=\pm1.
	\]
	Writing $\bm p=\bq_c-K_{s_zs_w}$, the linearized
	Hamiltonian is characterized by
	\begin{align}
		f_{s_zs_w}&=t_x(-s_zp_z+\ii p_x),\\
		g_{s_zs_w}&=t_y(-s_wp_w-\ii p_y).
	\end{align}
	The corresponding Jacobian determinant and DD charge are
	\begin{equation}
		\det\left(\frac{\partial d_a}{\partial p_\mu}\right)
		=s_zs_wt_x^2t_y^2,
		\qquad
		\DD(K_{s_zs_w})=s_zs_w.
	\end{equation}
	
	The glides exchange the monopoles according to
	\[
	g_x:K_{s_zs_w}\mapsto K_{-s_z,s_w},
	\qquad
	g_y:K_{s_zs_w}\mapsto K_{s_z,-s_w}.
	\]
	Each glide reverses the charge relative to the fixed orientation of $T^4$. The four nodes form a single glide orbit, representing one monopole in $K^2\times K^2$ (SFig.~\ref{SM-fig:glideorbit}(c)). Choosing a glide-related fundamental domain can therefore reverse the sign assigned to the same monopole, but leaves its charge magnitude $|\DD|$ unchanged. The same orientation dependence holds for higher-charge tensor monopoles.
	
	\noindent\textit{Monopole charge and boundary flux.---}
	On a closed orientable four-dimensional Brillouin
	zone $X$, a globally defined tensor Berry curvature
	$\cH$ that is closed away from isolated monopoles
	satisfies
	\[
	\sum_i Q_{{\rm DD},i}
	=-\frac{1}{2\pi^2}
	\int_{X\setminus\cup_i B_i}\dd\cH=0,
	\]
	where $B_i$ are small balls enclosing the monopoles.
	The four monopoles on $T^4$ satisfy this constraint.
	
	On a nonorientable BZ there is no global orientation for summing signed charges, as for Weyl points~\cite{SM-FonsecaWeyl2024}. In the oriented cut domain $D=[-\pi/2,\pi/2)^2\times[0,\pi)^2$ with gapped boundary, Stokes' theorem gives
	\begin{equation}
		0=\frac{1}{2\pi^2}
		\int_{\partial(D\setminus B)}\cH
		=Q_{\partial D}-\DD,
		\qquad
		Q_{\partial D}
		=\frac{1}{2\pi^2}\int_{\partial D}\cH,
		\label{SM-eq:boundaryDD104}
	\end{equation}
	where $B$ encloses the monopole $K_{++}$.
	
	Let $F_i^\pm$ denote the upper and lower boundary
	faces of coordinate $i$, with outward-oriented
	fluxes
	\[
	\Phi_i^\pm=\frac{1}{2\pi^2}
	\int_{F_i^\pm}\cH.
	\]
	Opposite faces have opposite outward orientations. Periodic identifications preserve the tangential coordinate orientation, whereas glide identifications reverse it, compensating the outward-orientation sign. Since $g_i^*\cH=\cH$,
	\begin{equation}
		\Phi_x^++\Phi_x^-=
		\Phi_y^++\Phi_y^-=0,
		\qquad
		\Phi_z^+=\Phi_z^-,
		\quad
		\Phi_w^+=\Phi_w^-.
		\label{SM-eq:seamflux104}
	\end{equation}
	As illustrated in SFig.~\ref{SM-fig:glideorbit}(d), the fluxes through the glide-related faces add rather than cancel.
	
	For the lattice Hamiltonian in Eq.~\eqref{SM-eq:dmap},
	these boundary fluxes can be evaluated analytically.
	At $q_z=0$,
	\[
	(d_1,d_2)=t_x(\cos\kappa_x,\sin\kappa_x),
	\]
	while $(d_3,d_4)=(u,v)$ covers the disk
	$u^2+v^2\leq t_y^2$ once.
	Using Eq.~\eqref{SM-eq:H3}, we obtain
	\begin{align}
		\Phi_z^-&=
		\frac{1}{2\pi^2}
		\int_{-\pi/2}^{\pi/2}\dd\kappa_x
		\int_{u^2+v^2\leq t_y^2}
		\frac{t_x^2\,\dd u\,\dd v}
		{(t_x^2+u^2+v^2)^2}
		=\frac{t_y^2}{2(t_x^2+t_y^2)},\\
		\Phi_w^-&=
		\frac{t_x^2}{2(t_x^2+t_y^2)}.
		\label{SM-eq:faceflux104}
	\end{align}
	The total boundary flux is therefore
	\begin{equation}
		Q_{\partial D}
		=2\Phi_z^-+2\Phi_w^-
		=1=\DD.
	\end{equation}
	For $t_x=t_y$ each glide-related face contributes $1/4$. Individual face fluxes depend on hopping parameters, but their sum is fixed. These are fluxes through the cut domain, not a physical boundary of the quotient.
	
	\noindent\textit{Local topology and nonlinear response.---}
	The nonorientable quotient removes the globally signed-charge
	cancellation constraint, but not local integer quantization.
	A separate condition applies if the normalized curvature represents
	an ordinary integral class $h\in H^3(Y;\mathbb Z)$ on the punctured
	quotient $Y=(K^2\times K^2)\setminus\cup_i\operatorname{int}B_i$:
	\[
	\sum_i Q_{{\rm DD},i}\bmod 2
	=\langle\bar h,[\partial Y]_2\rangle=0,
	\]
	where $\bar h$ is the mod-two reduction of $h$ and $[\partial Y]_2$
	is the boundary of the mod-two relative fundamental class of $Y$.
	This parity condition concerns global integrality, not a $\mathbb Z_2$
	classification of local monopole charges. In our model, $\cH$ descends
	as a real three-form, but the single unit charge excludes a global
	ordinary integral DD class with this normalization.
	
	On the oriented $T^4$ cover, the full response cancels for constant
	occupations when all symmetry-related shells are sampled. The nonlinear
	current response instead probes the signed integer DD charge on locally
	oriented resonant shells diffeomorphic to $S^3$.
	
	\subsection{Physical-current projection}
	\label{SM-sec:projSM}
	
	\paragraph*{Directional decomposition of the injection response.}
	
	Before occupation weighting, $\cK_{\rm full}^{mn}=\sum_{\mu=1}^4\cK_\mu^{mn}=\int_{\Sigma_{mn}}\cG^{mn}$. For the occupied lower band, write $\cK_{\mu,m}^{(3)}=\cK_\mu^{m-}$ and
	$\cK_{{\rm full},m}^{(3)}=\cK_m^{(3)}$ as in Sec.~\ref{SM-subsec:shell3}.
	Fixing the output $\mu$ in Sec.~\ref{SM-subsec:generalNtorsion}, the
	contact and endpoint terms cancel on resonance, leaving
	\begin{equation}
		\cK_\mu^{mn}
		=\int_{\mathcal U}
		\delta(\Delta_{mn}-\omega_3)
		(\partial_\mu\Delta_{mn})
		\dd q^\mu\wedge\cG^{mn},
		\quad\text{(no sum on $\mu$)}.
		\label{SM-eq:generalDirectional176}
	\end{equation}
	
	This decomposition requires the ambient three-form, not merely its pullback: adding $\dd\Delta_{mn}\wedge\Lambda$ (a two-form $\Lambda$) preserves the full flux but may redistribute directional contributions. For the three-band model the ambient identity $\cG^{m-}=w_m\cH/2$ at resonance gives
	\begin{equation}
		\cK_{\mu,m}^{(3)}
		=\frac{w_m}{2}\int_{\mathcal U}
		\delta(\Delta_{m-}-\omega_3)
		(\partial_\mu\Delta_{m-})
		\dd q^\mu\wedge\cH,
		\label{SM-eq:directionalResponse}
	\end{equation}
	where $w_m$ is constant on the resonant shell
	and there is no summation over $\mu$.
	
	To express the directional flux, define the dual components
	of the tensor Berry curvature with respect to the chosen
	coordinate volume form,
	\begin{equation*}
		\cH^\mu=\frac{1}{3!}
		\epsilon^{\mu\nu\rho\sigma}\cH_{\nu\rho\sigma},
		\qquad
		\dd q^\mu\wedge\cH=\cH^\mu\dd^4q,
	\end{equation*}
	where there is no summation over $\mu$ in the second identity.
	Using the coarea formula, Eq.~\eqref{SM-eq:directionalResponse} becomes
	\begin{equation*}
		\cK_{\mu,m}^{(3)}
		=\frac{w_m}{2}
		\int_{\Sigma_{m-}}N_\mu\cH^\mu\,\dd S_3,
		\qquad\text{(no sum on $\mu$)},
	\end{equation*}
	where $\bm N=\nabla_{\bq}\Delta_{m-}/
	|\nabla_{\bq}\Delta_{m-}|$ points toward increasing gap,
	and $\dd S_3$ is the induced surface measure.
	The normal and measure use the Euclidean metric in the
	chosen coordinate chart; no physical metric is assumed.
	Define the normalized directional flux
	\begin{equation*}
		\mathcal Q_\mu(\Sigma_{m-})
		=\frac{1}{2\pi^2}
		\int_{\Sigma_{m-}}N_\mu\cH^\mu\,\dd S_3,
		\qquad\text{(no sum on $\mu$)}.
	\end{equation*}
	For a complete shell homologous to the local linking sphere,
	\begin{equation*}
		\cK_{\mu,m}^{(3)}
		=\pi^2w_m\mathcal Q_\mu(\Sigma_{m-}),
		\qquad
		\sum_\mu\mathcal Q_\mu(\Sigma_{m-})=\DD.
	\end{equation*}
	Each directional response thus probes a component
	of the total tensor curvature flux, analogous to
	the directional Berry curvature flux of a 3D Weyl
	monopole (e.g., through opposite faces of a cube).
	Only the total flux is invariant under deformations of
	the linking surface that cross no monopoles; the directional
	fluxes are generally not quantized and depend on the embedding
	and shape of the resonant shell.
	
	\paragraph*{Resonant-shell integration in $\bd$ space.}
	
	The resonant shells [Eq.~\eqref{SM-eq:w}] are spherical in $\bd$ space.
	We use the physical coordinates of Sec.~\ref{SM-subsec:liebModel}.
	For a smooth map
	$\bd=\bd(\bq)$ with invertible Jacobian, write
	\[
	\mathcal J_{a\mu}=\partial_\mu d_a,\qquad
	(\mathcal J^{-1})_{\mu a}=\frac{\partial q^\mu}{\partial d_a}.
	\]
	Here $[\mathcal J^{-1}\bd]_\mu$ denotes the $\mu$th matrix-vector
	component in the $\bq$ coordinates. Using
	$\dd d_a=\mathcal J_{a\mu}\dd q^\mu$ and the cofactor identity
	\[
	\epsilon_{abcd}\mathcal J_{b\nu}\mathcal J_{c\rho}
	\mathcal J_{d\sigma}
	=(\det\mathcal J)(\mathcal J^{-1})_{\mu a}
	\epsilon_{\mu\nu\rho\sigma},
	\]
	Eq.~\eqref{SM-eq:H3} becomes
	\begin{equation}
		\cH=
		\frac{\det\mathcal J}{3!r^4}
		\epsilon_{\mu\nu\rho\sigma}
		[\mathcal J^{-1}\bd]_\mu
		\dd q^\nu\wedge\dd q^\rho\wedge\dd q^\sigma.
		\label{SM-eq:transformedTensorCurvature}
	\end{equation}
	The signed determinant retains the orientation of the map
	[Eq.~\eqref{SM-eq:liebJac157} for the Lieb lattice]. The dual
	components are therefore
	\[
	\cH^\mu=\frac{\det\mathcal J}{r^4}[\mathcal J^{-1}\bd]_\mu.
	\]
	Since $\Delta_{m-}=c_mr$ with $c_m>0$,
	$N_\mu=\partial_\mu r/|\nabla_{\bq}r|$ on either shell. Moreover,
	\[
	\sum_\nu(\partial_\nu r)[\mathcal J^{-1}\bd]_\nu=r,
	\qquad
	\sum_\nu(\partial_\nu r)\cH^\nu
	=\frac{\det\mathcal J}{r^3},
	\]
	using $\partial_\nu r=\sum_a d_a\mathcal J_{a\nu}/r$
	and $\mathcal J\mathcal J^{-1}=I_4$. The local directional
	flux weight is thus
	\begin{equation}
		\beta_\mu
		=\frac{N_\mu\cH^\mu}{\sum_\nu N_\nu\cH^\nu}
		=\frac{\partial_\mu r}{r}[\mathcal J^{-1}\bd]_\mu,
		\qquad\sum_\mu\beta_\mu=1,
		\label{SM-eq:beta}
	\end{equation}
	with no summation over $\mu$ in the definition.
	The denominator is nonzero for an invertible map at $r>0$.
	The weights need not be nonnegative for a general embedding.
	
	Equivalently,
	\[
	(\partial_\mu r)\dd q^\mu\wedge\cH
	=\beta_\mu\,\dd r\wedge\cH,
	\qquad\text{(no sum on $\mu$)}.
	\]
	Substitution into Eq.~\eqref{SM-eq:directionalResponse}
	and use of $c_m\delta(c_mr-\omega_3)=\delta(r-r_m)$
	give the shell integral
	\begin{equation}
		\cK_{\mu,m}^{(3)}
		=\frac{w_m}{2}
		\int_{\Sigma_{m-}}\beta_\mu\cH.
		\label{SM-eq:weightedShellFlux}
	\end{equation}
	In particular, $\mathcal Q_\mu(\Sigma_{m-})=(2\pi^2)^{-1}
	\int_{\Sigma_{m-}}\beta_\mu\cH$.
	For a complete shell mapped diffeomorphically onto the sphere
	$S^3_{r_m}$ in $\bd$ space, the orientation sign cancels in the ratio:
	\[
	\frac{\cK_{\mu,m}^{(3)}}{\cK_{{\rm full},m}^{(3)}}
	=\frac{1}{2\pi^2}
	\int_{S^3}\beta_\mu(r_m\bm n)\dd\Omega_3
	\equiv\langle\beta_\mu\rangle_{S^3_{r_m}},
	\]
	provided the full channel response is nonzero. Here
	$\bm n=\bd/r$, and $\dd\Omega_3$ is the solid-angle measure
	on the unit $S^3$, with $\int_{S^3}\dd\Omega_3=2\pi^2$.
	The weight $\beta_\mu(\bd)$ is evaluated through the
	inverse map $\bq(\bd)$ and hence retains the dependence
	on the parameter-space embedding.
	
	\paragraph*{Universal projection in a linear cone.}
	
	Consider first a linear map with a constant,
	invertible Jacobian,
	\begin{equation}
		d_a=\sum_{\mu=1}^{4}\mathcal J_{a\mu}q^\mu,
		\qquad \det\mathcal J\neq0,
		\label{SM-eq:generalLinearMap}
	\end{equation}
	where the local coordinates are measured from the node.
	Eq.~\eqref{SM-eq:beta} gives
	\begin{equation}
		\beta_\mu=
		\sum_{a,b}\mathcal J_{a\mu}
		(\mathcal J^{-1})_{\mu b}
		\frac{d_ad_b}{r^2},
		\quad\text{(no sum on $\mu$)}.
		\label{SM-eq:linearDirectionalWeight}
	\end{equation}
	
	On a complete resonant sphere, rotational invariance gives
	$\langle d_ad_b/r^2\rangle_{S^3}=\delta_{ab}/4$.
	Hence
	\begin{equation}
		\langle\beta_\mu\rangle_{S^3}
		=\frac14\sum_a
		(\mathcal J^{-1})_{\mu a}\mathcal J_{a\mu}
		=\frac14,
		\quad\text{(no sum on $\mu$)}.
		\label{SM-eq:universalDirectionalProjection}
	\end{equation}
	
	For any invertible linear map, including anisotropic or nondiagonal maps, this holds channel by channel for radial gaps, ambient three-forms proportional to the angular volume form with constant coefficients, complete shells, constant occupations and off-resonant intermediate states. For $D_{\rm phys}$ measured directions,
	\begin{equation}
		\cK_{\rm phys}^{(3)}
		=\frac{D_{\rm phys}}{4}\cK_{\rm full}^{(3)}.
		\label{SM-eq:universalLinearProjection}
	\end{equation}
	Nonlinear embeddings can redistribute the directional contributions without changing the full geometric flux.
	
	\paragraph*{Finite-frequency projection in the Lieb lattice.}
	
	For the Lieb-lattice map in Eq.~\eqref{SM-eq:dmap},
	expressed in the physical coordinates
	$(\kappa_x,\kappa_y,\lambda_x,\lambda_y)$,
	\begin{equation}
		[\mathcal J^{-1}\bd]_x
		=\frac{d_2}{t_x\cos\kappa_x},
		\qquad
		[\mathcal J^{-1}\bd]_y
		=-\frac{d_4}{t_y\cos\kappa_y}.
		\label{SM-eq:inverseJacobianProjection}
	\end{equation}
	Substitution into Eq.~\eqref{SM-eq:beta}
	on a shell of radius $R$ gives
	\begin{align}
		\beta_x=\frac{d_2^2}{R^2}
		\left[1-\frac{d_1^2}{t_x^2-d_2^2}\right],\qquad
		\beta_y=\frac{d_4^2}{R^2}
		\left[1-\frac{d_3^2}{t_y^2-d_4^2}\right].
	\end{align}
	
	Let $\Sigma_R=\{\bq:r(\bq)=R\}$ within the invertible chart.
	The fraction of the full response carried by the two physical
	currents on this shell is
	\begin{equation}
		\begin{aligned}
			\Pi_{xy}(R)
			&=\frac{\mathcal Q_x(\Sigma_R)+\mathcal Q_y(\Sigma_R)}{\DD}
			=\frac{\int_{\Sigma_R}(\beta_x+\beta_y)\cH}
			{\int_{\Sigma_R}\cH}\\
			&=\frac{1}{2\pi^2}\int_{S^3}
			(\beta_x+\beta_y)\dd\Omega_3
			=\langle\beta_x+\beta_y\rangle_{S^3_R}.
		\end{aligned}
		\label{SM-eq:shellProjection}
	\end{equation}
	The angular average is uniform in $\bd$ space for
	$0<R<\min(t_x,t_y)$, for which the resonant shell
	lies entirely within the invertible chart.
	
	For the angular integration use
	\begin{equation}
		\widehat{\bm d}=(\sqrt{u}\cos\theta,\sqrt{u}\sin\theta,\sqrt{1-u}\cos\phi,\sqrt{1-u}\sin\phi)^T,
		\quad \dd\Omega_3=\tfrac12\dd u\,\dd\theta\,\dd\phi,
		\label{SM-eq:angularLiebCoordinates}
	\end{equation}
	with $u\in[0,1]$ and $\theta,\phi\in[0,2\pi)$; the normalized average in Eq.~\eqref{SM-eq:shellProjection} has measure $\dd\Omega_3/(2\pi^2)$.
	For an analytical evaluation, let $X=d_2^2/R^2$, $z_x=R^2/t_x^2$, and $s_x=\sqrt{1-z_x}$. On the uniform sphere, $X$ has density $2X^{-1/2}(1-X)^{1/2}/\pi$ and the conditional mean of $d_1^2/R^2$ is $(1-X)/3$. Thus
	\begin{equation}
		\left\langle\frac{1}{1-z_x X}\right\rangle_{S^3_R}
		=\frac{2}{1+s_x},\qquad
		\langle\beta_x\rangle_{S^3_R}
		=\frac16+\frac{s_x^2}{3(1+s_x)^2},
		\label{SM-eq:sphericalMoments}
	\end{equation}
	where the second identity follows by inserting the conditional mean into $\beta_x$. The same result holds for $y$ with $s_y=\sqrt{1-R^2/t_y^2}$. Consequently,
	\begin{equation}
		\Pi_{xy}(R)=\frac13+\frac13\sum_{i=x,y}\frac{s_i^2}{(1+s_i)^2},
		\qquad s_i=\sqrt{1-R^2/t_i^2}.
		\label{SM-eq:R}
	\end{equation}
	In the low-frequency limit,
	\begin{equation}
		\Pi_{xy}(R)=\frac12
		-\frac{R^2}{24}(t_x^{-2}+t_y^{-2})
		+O(R^4).
		\label{SM-eq:lowFrequencyProjection}
	\end{equation}
	The leading term agrees with
	Eq.~\eqref{SM-eq:universalLinearProjection}
	for $D_{\rm phys}=2$, while the higher-order terms
	describe finite-frequency lattice corrections.
	
	For the two resonant radii in Eq.~\eqref{SM-eq:w}, the physical-current
	responses are
	\begin{equation}
		\cK_{xy,m}^{(3)}
		=\pi^2 w_m\Pi_{xy}(r_m)\DD.
		\label{SM-eq:channelProjection}
	\end{equation}
	
	Summing the two channels and using $\cK_{{\rm full},m}^{(3)}=\pi^2w_m\DD$ yields
	\begin{equation}
		\begin{aligned}
			\mathcal P_{xy}(\omega_3,\xi)
			&\equiv
			\frac{\cK_{xy}^{(3)}}{\cK_{\rm full}^{(3)}}=\frac{w_0\Pi_{xy}(\omega_3)
				+w_+\Pi_{xy}(\omega_3/2)}{w_0+w_+}.
		\end{aligned}
		\label{SM-eq:Rcomb}
	\end{equation}
	The ratio is defined for a nonzero full response. Unlike the DD sum rule,
	its directional projection depends on the embedding.
	
	\subsection{Experimental drives and current readout}
	\label{SM-sec:measurementSM}
	\label{SM-sec:rev58readout}
	\label{SM-sec:actualpop73}
	\label{SM-subsec:bandpop149}
	
	The same coherent driving protocol, based on lattice shaking and hopping
	modulation, admits two readouts of the injected current: direct measurement
	of the center-of-mass (COM) motion (Method I) and reconstruction from band
	populations and group velocities (Method II). We first describe the drives
	and readouts, then extract the cubic response by phase cycling, select the
	sum-frequency resonances, and antisymmetrize and integrate the resulting
	current coefficients to obtain the local DD charge. The finite-pulse
	simulations in Sec.~\ref{SM-sec:dysonSM} use Method II.
	
	\paragraph{State preparation and coherent driving.}
	Prepare a narrow momentum-space wave packet in the lowest band of a
	noninteracting or weakly interacting gas at
	$\bq=(k_x^0,k_y^0,\lambda_x^0,\lambda_y^0)$.
	Optical Lieb lattices support tunable tunneling and sublattice energies~\cite{SM-Taie2015,SM-Taie2020}.
	Combining superlattice dimerization control~\cite{SM-Atala2013} with lattice shaking
	and Bloch acceleration~\cite{SM-Jotzu2014,SM-OzawaLieb2017}, we propose independent
	modulation of $\lambda_x,\lambda_y$ at fixed mean hopping, together with a
	quasimomentum shift. For a current along $x$ ($y$), the three driven coordinates
	are $(k_y,\lambda_x,\lambda_y)$ ($(k_x,\lambda_x,\lambda_y)$).
	To preserve chiral symmetry, relative sublattice energy offsets
	and intrasublattice hoppings should be minimized.
	The phase-locked drives of Eq.~\eqref{SM-eq:generalDrive} have
	$\omega_3=\omega_1+\omega_2$ and a common pulse envelope $s(t)$:
	\begin{equation}
		\bm\alpha(t)=s(t)\sum_{j=1}^3 A_j\bm e_{\mu_j}
		\cos(\omega_jt-\varphi_j).
		\label{SM-eq:LiebThreeTone}
	\end{equation}
	For the $x$ current, one assignment [Fig.~\ref{fig:readout}(a) of the Letter] is
	\begin{equation}
		\begin{aligned}
			k_y(t)&=k_y^0+A_1s(t)\cos(\omega_1t),\quad
			\lambda_x(t)=\lambda_x^0+A_2s(t)\cos(\omega_2t),\\
			\lambda_y(t)&=\lambda_y^0+A_3s(t)\cos(\omega_3t+\Theta).
		\end{aligned}
		\label{SM-eq:pulse}
	\end{equation}
	Here $\Theta=\varphi_1+\varphi_2-\varphi_3$, with
	$\varphi_1=\varphi_2=0$ and $\varphi_3=-\Theta$.
	The hopping amplitudes are
	\begin{equation}
		J_x^\pm(t)=\frac{t_x}{2}[1\pm\lambda_x(t)],
		\qquad
		J_y^\pm(t)=\frac{t_y}{2}[1\mp\lambda_y(t)].
		\label{SM-eq:LiebDrivenHoppings}
	\end{equation}
	The physical controls are $\lambda_i(t)$, with $|\lambda_i(t)|\le1$, not the periodic coordinates $q_z,q_w$.

	\paragraph{Lattice shaking.}
	In the comoving frame, a lattice displacement $X_y^{\rm lat}$ generates
	the inertial force $F_y=-m_{\rm at}\ddot X_y^{\rm lat}$, analogous to an
	electric force on charged particles. Here $m_{\rm at}$ is the atomic mass
	and dots denote laboratory-time derivatives. Restoring the physical Bravais lattice constant
	$a$ (set to $2$ in lattice units in Sec.~\ref{SM-subsec:liebModel}),
	the nearest-neighbor spacing is $a/2$. Let $\tau$ be the laboratory time,
	so that $k_i=(a/2)k_i^{\rm lab}$, $t=\tau/\hbar$, and
	$\omega_j=\hbar\omega_j^{\rm lab}$. The Bloch acceleration theorem gives
	$\hbar\dd k_y^{\rm lab}/\dd\tau=F_y$. A prescribed quasimomentum
	shift $\alpha_y$ is thus generated by
	\[
	F_y=\frac{2\hbar}{a}\frac{\dd\alpha_y}{\dd\tau},\qquad
	\dot X_y^{\rm lat}=-\frac{2\hbar}{m_{\rm at}a}\alpha_y,
	\]
	where the integration constant is fixed by the initially stationary lattice
	with zero quasimomentum shift. Here $\dot X_y^{\rm lat}$ is the lattice
	velocity, not the atomic group velocity. On the flat part of the pulse envelope,
	the force and lattice displacement (up to a constant) are
	\begin{equation}
		F_y=-\frac{2\hbar A_1\omega_1^{\rm lab}}{a}\sin(\omega_1^{\rm lab}\tau-\varphi_1),\qquad
		X_y^{\rm lat}=-\frac{2\hbar A_1}{m_{\rm at}a\omega_1^{\rm lab}}\sin(\omega_1^{\rm lab}\tau-\varphi_1).
		\label{SM-eq:shakingDisplacement}
	\end{equation}
	Equation~\eqref{SM-eq:shakingDisplacement} applies to the assignment in
	Eq.~\eqref{SM-eq:pulse}; for other permutations use the frequency, amplitude,
	and phase assigned to $k_y$. An envelope vanishing at the endpoints
	ensures that the lattice is at rest before and after the pulse; during
	the pulse the force also contains the envelope derivative.
	Exchange the shaking and readout axes for the $y$ current.

	\paragraph{Method I: Direct current measurement.}
	After a pulse of duration $T$ (laboratory duration $T_{\rm lab}=\hbar T$), restore
	the static Hamiltonian and monitor the atomic COM position $X_i^{\rm COM}$
	in the undriven lattice. The physical COM velocity is
	$\dd X_i^{\rm COM}/\dd\tau$. In the convention of
	Sec.~\ref{SM-subsec:injectionPole72}, the current per particle is
	$j_i=(2\hbar/a)\dd X_i^{\rm COM}/\dd\tau$~\cite{SM-AidelsburgerCOM2015},
	in energy units. For a hold time $\tau_h$ starting at the end of the pulse
	($\tau_f$), the measured time-averaged current is
	\[
	\overline j_i(\bq,T;t_h)=\frac{2\hbar}{a}
	\frac{X_i^{\rm COM}(\tau_f+\tau_h)-X_i^{\rm COM}(\tau_f)}{\tau_h},
	\qquad t_h=\tau_h/\hbar.
	\]
	Subtract the initial current to obtain
	$\Delta j_i(\bq,T;t_h)=\overline j_i(\bq,T;t_h)-j_i(\bq,0)$,
	where $j_i(\bq,0)=\partial_{k_i}E_-$ for a narrow wave packet.
	The hold interval should average out interband oscillations
	($t_h\omega_3/2\gg1$ on the target shells), with residual phase-cycled
	coherences negligible compared with the cubic signal, and remain short
	compared with trap and relaxation time scales. We write
	$\Delta j_i(\bq,T)$ after interband averaging. The change in the post-pulse
	COM slope, not the displacement during the drive, measures the injected current.
	
	\paragraph{Method II: Population-based current reconstruction.}
	Alternatively, reconstruct the same current change from the final band
	populations and static-band group velocities. The pulse Hamiltonian and
	propagator are
	\begin{equation}
		H_{\bq}(t)=H[\bq+\bm\alpha(t)],\qquad
		U_{\bq}(T)=\mathcal T
		\exp\left[-\ii\int_0^T H_{\bq}(t)\dd t\right],
		\label{SM-eq:operator73a}
	\end{equation}
	where $\mathcal T$ denotes time ordering. The final state is
	$|\psi_{\bq}(T)\rangle=U_{\bq}(T)|u_-(\bq)\rangle$.
	The populations in the restored static bands are
	\begin{equation}
		P_m(\bq,T)=
		|\langle u_m|U_{\bq}(T)|u_-\rangle|^2,
		\qquad
		P_-=1-P_0-P_+,
		\label{SM-eq:population73}
	\end{equation}
	for $m=0,+$. Band mapping followed by time-of-flight imaging measures
	these populations, normalized by the initial population in each momentum
	bin~\cite{SM-Taie2015,SM-Taie2020}. The physical group velocity in band $m$ is
	$v_i^{(m)}=\hbar^{-1}\partial_{k_i^{\rm lab}}E_m
	=(a/2\hbar)\partial_{k_i}E_m$.
	Using the same current units as in Method I, the population-based
	current change per particle is
	\begin{equation}
		\begin{aligned}
			\Delta j_i
			&=\sum_{m=-,0,+}P_m\partial_{k_i}E_m-\partial_{k_i}E_-\\
			&=\sum_{m=0,+}P_m\partial_{k_i}\Delta_{m-}
			=(P_0+2P_+)\partial_{k_i}r\\
			&=\frac{2\hbar}{a}\sum_{m=0,+}P_m(v_i^{(m)}-v_i^{(-)}).
		\end{aligned}
		\label{SM-eq:comIdentity110}
	\end{equation}
	Since $v_i^{(0)}=0$ and $v_i^{(+)}=-v_i^{(-)}$, the two channel
	contributions are $\Delta j_{i,0}=-(2\hbar/a)P_0v_i^{(-)}$ and
	$\Delta j_{i,+}=-(4\hbar/a)P_+v_i^{(-)}$.
	Transfer to the flat band changes the current by depleting the lowest
	band. The group velocities can be measured independently from the mean velocity
	in sudden-release time-of-flight images~\cite{SM-OzawaLieb2017} or calculated
	from the calibrated static Hamiltonian; only the lowest-band velocity is
	needed here. Together with band mapping, this resolves the two final-band
	contributions, which enter the estimator in Eq.~\eqref{SM-eq:TDSEchannelUnified}.
	
	\paragraph{Equivalence of the two readouts.}
	The microscopic current operator in the static lattice is
	$\partial_{k_i}H$. The time-averaged COM current in Method I is therefore
	\[
	\overline j_i(\bq,T;t_h)=\frac{1}{t_h}\int_0^{t_h}\dd t'\,
	\langle\psi_{\bq}(T+t')|\partial_{k_i}H|\psi_{\bq}(T+t')\rangle,
	\]
	where $|\psi_{\bq}(T+t')\rangle=e^{-\ii Ht'}|\psi_{\bq}(T)\rangle$
	in the noninteracting model after switching off the drives.
	Writing $\psi_m(T)=\langle u_m|\psi_{\bq}(T)\rangle$, with
	$P_m=|\psi_m(T)|^2$, gives
	\begin{align*}
		\overline j_i(\bq,T;t_h)
		=\sum_m P_m\partial_{k_i}E_m+\sum_{m\ne n}\psi_m^*(T)\psi_n(T)V_i^{mn}
		e^{\ii\Delta_{mn}t_h/2}\operatorname{sinc}(\Delta_{mn}t_h/2).
	\end{align*}
	The first term is the population-weighted current; the second describes
	interband beating. For nondegenerate bands the latter vanishes as
	$t_h\to\infty$, leaving $\overline j_i=(2\hbar/a)\sum_m P_m v_i^{(m)}$.
	Subtracting the initial current recovers Eq.~\eqref{SM-eq:comIdentity110}.
	Thus, after interband averaging, the two readouts agree before spectral
	selection for arbitrary pulse durations and amplitudes. For finite wave
	packets, both must use the same initial momentum distribution.
	
	\paragraph{Phase cycling.}
	For each fixed frequency assignment, prepare the initial state anew for
	each of eight phase combinations, independently shifting each drive phase
	by $0$ or $\pi$. For the measured observable $O=\Delta j_i$ (Method I)
	or $O=P_m$ (Method II), the component odd in each drive amplitude is
	\begin{equation}
		O^{[111]}(\bq,T)
		=\frac18\sum_{s_1,s_2,s_3=\pm1}s_1s_2s_3
		O(\bq,T;s_1A_1,s_2A_2,s_3A_3),
		\label{SM-eq:eight}
	\end{equation}
	where $s_j=+1$ and $-1$ correspond to phase shifts of $0$ and $\pi$,
	respectively. The sum cancels all terms even in any drive amplitude;
	the leading surviving term is proportional to $A_1A_2A_3$.
	The normalized cubic coefficient is
	\begin{equation}
		C_O^{(3)}(\bq,T)
		=\lim_{A_j\to0}\frac{O^{[111]}(\bq,T)}{|\alpha_1\alpha_2\alpha_3|}
		=\lim_{A_j\to0}\frac{8O^{[111]}(\bq,T)}{A_1A_2A_3}.
		\label{SM-eq:comCoefficient110}
	\end{equation}
	Here $|\alpha_j|=A_j/2$. At fixed amplitude ratios, the leading finite-amplitude correction to the normalized coefficient is $\mathcal{O}(A^2)$, with $A=\max_j A_j$. In experiments, finite drive amplitudes suffice if the normalized signal remains unchanged upon reducing the drive strength within experimental uncertainty.
	
	At the chosen frequency assignment and reference phase $\Theta$
	[Eq.~\eqref{SM-eq:pulse}], write $I_i^{(3)}\equiv C_{\Delta j_i}^{(3)}$
	for the current coefficient and $C_m^{(3)}\equiv C_{P_m}^{(3)}$
	for the population coefficient, suppressing their dependence on
	$(\bq,T;\Theta)$. After interband averaging,
	Eq.~\eqref{SM-eq:comIdentity110} gives
	\begin{equation}
		\begin{aligned}
			I_i^{(3)}&=\frac{2\hbar}{a}\sum_{m=0,+}
			(v_i^{(m)}-v_i^{(-)})C_m^{(3)}\\
			&=\sum_{m=0,+}(\partial_{k_i}\Delta_{m-})C_m^{(3)}
			=(\partial_{k_i}r)(C_0^{(3)}+2C_+^{(3)}).
		\end{aligned}
		\label{SM-eq:populationCurrentCubic}
	\end{equation}
	At $\Theta=0$, the cubic current change in the Letter is
	$\Delta j_i^{(3)}=|\alpha_1\alpha_2\alpha_3|I_i^{(3)}$
	for this assignment.
	
	\paragraph{Spectral selection.}\phantomsection\label{SM-sec:spectralSelectionSM}
	Phase cycling selects the component odd in all three drives but does not distinguish
	the sum-frequency process from difference-frequency processes
	($\omega_3-\omega_1=\omega_2$ and $\omega_3-\omega_2=\omega_1$)~\cite{SM-Rioux2014,SM-HeRaman2025}.
	To retain the sum-frequency transitions $-\to m$, multiply the measured
	coefficients by spectral windows $\chi_m(\bq)$ centered on
	$\Delta_{m-}=\omega_3$ (unity on resonance and zero near competing
	resonances). The target radii are $r_0=\omega_3$ and $r_+=\omega_3/2$.
	Define the contribution of final band $m$ by
	$I_{i,m}^{(3)}=(\partial_{k_i}\Delta_{m-})C_m^{(3)}$.
	Then $I_i^{(3)}=I_{i,0}^{(3)}+I_{i,+}^{(3)}$, and for disjoint windows
	the two readouts give
	\begin{align*}
		[I_i^{(3)}]_{\rm sel}^{\rm COM}&=(\chi_0+\chi_+)I_i^{(3)},\\
		[I_i^{(3)}]_{\rm sel}^{\rm pop}&=\chi_0 I_{i,0}^{(3)}+\chi_+ I_{i,+}^{(3)}.
	\end{align*}
	The COM readout selects the total current within each window, whereas
	the population readout also resolves the final band. Their difference,
	$\chi_0 I_{i,+}^{(3)}+\chi_+ I_{i,0}^{(3)}$, vanishes in the integrated
	long-time rate if the windows exclude competing resonances in both bands.
	For example, at $\xi=1/3$, the target radii $r/\omega_3=1,1/2$ are
	separated from the other terminal resonances at $1/3,2/3,1/6$.
	For a general transition $n\to m$, denote its window by $\chi_{mn}$
	(so $\chi_m=\chi_{m-}$ here). For a fixed initial band, population
	readout separates overlapping resonances in different final bands;
	competing resonances in the same channel may require a different
	drive configuration.
	
	Dividing the selected cubic population coefficient by the pulse duration
	connects the readout to the transition rate in Sec.~\ref{SM-subsec:injectionPole72}:
	\[
	\frac{\chi_m C_m^{(3)}(\bq,T)}{T}
	\xrightarrow[T\to\infty]{\rm dist.}
	\frac{\Gamma_{m\leftarrow-}^{(3)}(\bq)}{|\alpha_1\alpha_2\alpha_3|}.
	\]
	This holds for isolated resonances after the weak-drive limit, at the same
	reference phase [Eq.~\eqref{SM-eq:poleProb72}]. The limit is taken under
	the parameter-space integral, as in Eq.~\eqref{SM-eq:finiteWidth158}.
	Experimentally, the pulse should be long enough to resolve the target
	resonances while remaining within the coherence time and avoiding
	significant population saturation.
	The estimators below use a rectangular pulse. For a slowly varying common
	envelope, replace $T$ in the rate normalization by $\int s^3(t)\dd t$
	in the adiabatic off-resonant pole approximation.
	
	\paragraph{Frequency permutations and antisymmetrization.}
	Keep the frequency slots $(\omega_1,\omega_2,\omega_3)$ fixed and permute
	their assignments to the three complementary coordinates. Restore the input
	indices $(\nu,\rho,\sigma)$ of the coefficients, writing
	$I_{i;\nu\rho\sigma}^{(3)}$ and $C_{m;\nu\rho\sigma}^{(3)}$
	where $(\nu,\rho,\sigma)$ are the coordinates driven at
	$(\omega_1,\omega_2,\omega_3)$, respectively.
	The indices $x,y,z,w$ refer to $(k_x,k_y,\lambda_x,\lambda_y)$,
	with $\epsilon^{xyzw}=1$. For the $x$ current the signed combination is
	\begin{align*}
		\sum_{\nu\rho\sigma}\epsilon^{x\nu\rho\sigma}I_{x;\nu\rho\sigma}^{(3)}
		=I_{x;yzw}^{(3)}+I_{x;zwy}^{(3)}+I_{x;wyz}^{(3)}-I_{x;ywz}^{(3)}-I_{x;wzy}^{(3)}-I_{x;zyw}^{(3)}.
	\end{align*}
	Apply the same signed combination to the spectrally selected coefficients
	from six separate frequency assignments, each with its own phase cycle. Repeat for the $y$ current with the
	complementary coordinates $(x,z,w)$, with $\epsilon^{yxzw}=-1$.
	Thus the antisymmetrization implements the Levi-Civita contraction of
	Sec.~\ref{SM-subsec:generalNtorsion}, removing the direct quadratic vertex.
	The two currents require $2\times6\times8=96$ drive configurations per
	parameter point and amplitude scale.
	
	\paragraph{Parameter-space integration and extraction of the local DD charge.}
	Scan the initial quasimomenta and hopping imbalances over the region
	$\mathcal U$ containing both complete resonant shells, using the physical
	coordinates $(k_x,k_y,\lambda_x,\lambda_y)$. Both readouts require
	momentum- and control-resolved measurements. At $\Theta=0$, the
	selected cubic current coefficient divided by $T$ gives the normalized
	injection rate; integrating it yields the real part of the tensor in
	Eq.~\eqref{SM-eq:etaSM91}:
	\begin{equation}
		\operatorname{Re}\eta_{\mu;\nu\rho\sigma}^{(3)}=\lim_{T\to\infty}\frac1T\int_{\bq}[I_{\mu;\nu\rho\sigma}^{(3)}]_{\rm sel}.
		\label{SM-eq:currentBridge129}
	\end{equation}
	Using the normalization of Sec.~\ref{SM-subsec:injectionPole72}, the finite-pulse
	antisymmetric estimator for a set $\mathcal M$ of output directions is
	\begin{equation}
		\cK_{\mathcal M}^{(3)}(T)=-\frac{1}{4\pi T}\sum_{\mu\in\mathcal M}\sum_{\nu\rho\sigma}\epsilon^{\mu\nu\rho\sigma}
		\int_{\mathcal U}\dd^4q\,[I_{\mu;\nu\rho\sigma}^{(3)}]_{\rm sel}.
		\label{SM-eq:fullPulseSM129}
	\end{equation}
	For the two measured currents, $\mathcal M=\{x,y\}$ gives
	$\cK_{xy}^{(3)}(T)$. The full estimator $\cK_{\rm full}^{(3)}(T)$ has
	$\mathcal M=\{x,y,z,w\}$; its $z,w$ outputs correspond to the generalized
	observables $\partial_{\lambda_x}H$ and $\partial_{\lambda_y}H$, not COM
	currents. Their population-based coefficients are obtained using the
	corresponding gap derivatives. As in
	Sec.~\ref{SM-subsec:injectionPole72}, the weak-drive limit and parameter
	integration precede the long-time limit; the COM readout also requires
	interband averaging.
	
	For Method II, it is useful to retain individual absorption channels.
	For $n\to m$, define $C_{m\leftarrow n;\nu\rho\sigma}^{(3)}$ by applying
	Eq.~\eqref{SM-eq:comCoefficient110} to
	$P_{m\leftarrow n}=|\langle u_m|U_{\bq}(T)|u_n\rangle|^2$.
	For $\nu_n=1$, $\nu_m=0$, its signed contribution for one output and
	one frequency assignment is
	\begin{equation}
		\cK_{\mu;\nu\rho\sigma}^{mn}(T)=
		-\frac{\epsilon^{\mu\nu\rho\sigma}}{4\pi T}
		\int_{\mathcal U}\dd^4q\,\chi_{mn}(\bq)(\partial_\mu\Delta_{mn})C_{m\leftarrow n;\nu\rho\sigma}^{(3)}(\bq,T;0).
		\label{SM-eq:TDSEchannelUnified}
	\end{equation}
	For the three-band lattice, $n=-$ and
	$C_{m\leftarrow -;\nu\rho\sigma}^{(3)}=C_{m;\nu\rho\sigma}^{(3)}$.
	The channel-resolved two-current response is
	\[
	\cK_{xy,m}^{(3)}(T)=\sum_{\mu=x,y}\sum_{\nu\rho\sigma}
	\cK_{\mu;\nu\rho\sigma}^{m-}(T).
	\]
	Summing over all four outputs and their six input permutations gives the
	full channel response (24 terms). For multiple initially filled bands,
	sum the selected occupied-to-empty channels to estimate the secular
	absorption response (Sec.~\ref{SM-subsec:fourbandResidual64}).
	The measured two-current response must be divided by both the spectral
	weight and the physical-current projection derived in Sec.~\ref{SM-sec:projSM}.
	Using Eqs.~\eqref{SM-eq:fullsumRule157}, \eqref{SM-eq:channelProjection}, and
	\eqref{SM-eq:Rcomb}, the combined and channel-resolved charge estimates are
	\begin{align}
		Q_{\rm opt}^{xy}(T)
		&=-\frac{\cK_{xy}^{(3)}(T)}
		{\pi^2\omega_3^2F(\xi)
			\mathcal P_{xy}(\omega_3,\xi)},\label{SM-eq:combined109}\\
		Q_{\rm opt}^{(m)}(T)
		&=\frac{\cK_{xy,m}^{(3)}(T)}
		{\pi^2w_m\Pi_{xy}(r_m)},
		\quad
		(r_0,r_+)=(\omega_3,\omega_3/2).
		\label{SM-eq:resolved109}
	\end{align}
	For Method I, use Eq.~\eqref{SM-eq:fullPulseSM129} with the COM spectral
	selection; for Method II, $\cK_{xy}^{(3)}(T)=\sum_{m=0,+}\cK_{xy,m}^{(3)}(T)$.
	For complete, isolated shells with nonzero normalization, both yield
	$\DD^{(-)}$ in the secular weak-drive limit of Eq.~\eqref{SM-eq:currentBridge129}.
	The superscript $(m)$ in $Q_{\rm opt}^{(m)}$ labels the final band of the
	readout, not the measured DD charge.
	
	\subsection{Direct quantum dynamics and numerical validation}
	\label{SM-sec:dysonSM}\label{SM-sec:smtwelve}\label{SM-subsec:xiScan116} 
	\paragraph*{Time evolution and response extraction.}
	We implement Method II by numerically solving the
	time-dependent Schr\"odinger equation (TDSE)
	with the full driven Hamiltonian,
	\begin{equation}
		\ii\partial_t|\psi_{n,\bq}(t)\rangle
		=H[\bq+\bm\alpha(t)]|\psi_{n,\bq}(t)\rangle,
		\qquad |\psi_{n,\bq}(0)\rangle=|u_n(\bq)\rangle.
		\label{SM-eq:LiebTDSE}
	\end{equation}
	We use the reduced time $T$ in the evolution and rate formulas, and
	$T_{\rm lab}=\hbar T$ for the laboratory duration (denoted by $T$ in
	the dimensionless time axes of the Letter).
	The raw response is obtained from the propagated populations, phase cycling,
	and static gap derivatives using Eqs.~\eqref{SM-eq:eight},
	\eqref{SM-eq:comCoefficient110}, and \eqref{SM-eq:TDSEchannelUnified}.
	Neither the geometric three-form nor the DD charge enters this calculation;
	analytical weights and projection factors enter only the charge normalization.
	
	We use a fourth-order commutator-free Magnus (CF4) propagator. For a time step $h$, let $H_{1,2}=H[\bq+\bm\alpha(t+h(1/2\mp\sqrt3/6))]$ and $a_\mp=(3\mp2\sqrt3)/12$. The step is
	\begin{equation}
		U(t+h,t)\simeq
		e^{-\ii h(a_-H_1+a_+H_2)}e^{-\ii h(a_+H_1+a_-H_2)}.
	\end{equation}
	This propagator is unitary and has a local error of order $h^5$.
	For a rectangular pulse with commensurate frequencies, let $\tau_d$ be the
	common period and write $T=N_d\tau_d+\tau_r$, with $N_d=\lfloor T/\tau_d\rfloor$
	and $0\le\tau_r<\tau_d$. Periodicity gives
	\begin{equation}
		U_{\bq}(T)=U_{\bq}(\tau_r)[U_{\bq}(\tau_d)]^{N_d}.
		\label{SM-eq:periodicPropagation}
	\end{equation}
	At fixed $T$ and amplitude ratios, scale all drive amplitudes with $A$.
	The phase-cycled and amplitude-normalized response has a leading correction
	of order $A^2$. For a response or linearly normalized charge $Q$, the two-amplitude
	Richardson estimate is
	\begin{equation}
		Q_{A\to0}=\frac{4Q(A)-Q(2A)}{3}=Q(0)+O(A^4).
		\label{SM-eq:weakDriveExtrapolation}
	\end{equation}
	We follow the order of limits in Sec.~\ref{SM-subsec:injectionPole72} and
	assess time-step, amplitude and quadrature convergence separately from
	finite-duration broadening.
	
	\paragraph*{Lieb-lattice integration.}
	We integrate the selected coefficients of Eq.~\eqref{SM-eq:TDSEchannelUnified}
	using the radial and angular coordinates of Eq.~\eqref{SM-eq:angularLiebCoordinates},
	with $\dd^4q=r^3\dd r\,\dd\Omega_3/|\det\mathcal J|$.
	For the isotropic lattice, $t_x=t_y=t$ denotes the common hopping scale.
	In units of $t$ (setting $t=1$), the inverse chart is
	\begin{align}
		\kappa_x&=\arcsin(d_2),&\kappa_y&=-\arcsin(d_4),\notag\\
		\lambda_x&=d_1/\sqrt{1-d_2^2},&\lambda_y&=d_3/\sqrt{1-d_4^2}.
		\label{SM-eq:inverseLiebChart}
	\end{align}
	Time evolution and velocities use the physical Hamiltonian [Eq.~\eqref{SM-eq:physicalModel}],
	with $k_i=\kappa_i+\pi/2$ and the Jacobian in Eq.~\eqref{SM-eq:liebJac157}.
	For $\xi=1/3$, the window $\chi_m$ is unity for
	$|\Delta_{m-}-\omega_3|\le\omega_3/16$ and decreases with a cosine taper
	to zero at $\omega_3/8$. Here the taper is in the transition detuning, not in the radius.
	The windows lie inside the invertible chart and are unity on resonance,
	leaving the selected secular response unchanged.
	We use Gauss--Legendre quadrature in $r,u$ and periodic trapezoidal
	quadrature in $\theta,\phi$.
	
	The angular integral can be reduced using the symmetry
	$(k_i,\lambda_i)\mapsto(\pi-k_i,-\lambda_i)$, which reverses two
	coordinates and is implemented by a constant orbital sign change.
	For $t_x=t_y$, $(k_x,k_y,\lambda_x,\lambda_y)\mapsto
	(k_y,k_x,-\lambda_y,-\lambda_x)$ exchanges the orbitals and preserves
	orientation, giving equal integrated antisymmetric $x$ and $y$ responses,
	and likewise equal $z$ and $w$ responses.
	These reductions apply to signed, phase-cycled contributions, not to
	individual unsigned trajectories.
	
	The frequency-scan parameters are given in Fig.~\ref{fig:readout}
	of the Letter. The duration scan [Fig.~\ref{fig:timeBenchmark128}]
	spans $T_{\rm lab}t/\hbar=100$--$6400$ at $\omega_3/t=0.4$ and $\xi=1/3$.
	All Lieb-lattice charge-extraction calculations use $AT_{\rm lab}t/\hbar=0.075,0.15$ for the weak-drive
	extrapolation, with radial resolution adjusted to the narrowing resonances.
	
	For the duration scan define the common stationary denominator and channel contributions
	\[
	D_{xy}=\pi^2\left[w_0\Pi_{xy}(r_0)+w_+\Pi_{xy}(r_+)\right],\qquad
	\widetilde Q_m(T)=\cK_{xy,m}^{(3)}(T)/D_{xy}.
	\]
	Then $Q_{\rm opt}^{xy}(T)=\widetilde Q_0(T)+\widetilde Q_+(T)$ and $\widetilde Q_m(\infty)=\pi^2w_m\Pi_{xy}(r_m)/D_{xy}$ for the unit-charge lattice. Letter Fig.~\ref{fig:timeBenchmark128}(b) plots $|\widetilde Q_m(T)-\widetilde Q_m(\infty)|$ and $|Q_{\rm opt}^{xy}(T)-1|$.
	
	\paragraph*{Stationary microscopic benchmarks.}
	As a separate check, we evaluate the stationary injection tensor directly,
	without time evolution. For a scalar integrand $b(\bq)$ the delta-function
	integral reduces to
	\begin{equation}
		\int_{\mathcal U}\dd^4q\,\delta(c_mr-\omega_3)b(\bq)
		=\frac{2\pi^2r_m^3}{c_m}\left\langle\frac{b[\bq(r_m\widehat{\bm d})]}{|\det\mathcal J|}\right\rangle_{S^3}.
		\label{SM-eq:microscopicShellIntegral}
	\end{equation}
	We evaluate Eq.~\eqref{SM-eq:etaSM91} retaining all intermediate bands and
	the contact vertex before antisymmetrization. At $\xi=1/3$, the shell
	integrals reproduce Eq.~\eqref{SM-eq:channelProjection} throughout the
	sampled frequency range and provide the stationary reference for the
	finite-pulse calculations.
	
\begin{figure}[!ht]
		\centering\includegraphics[width=0.89\textwidth]{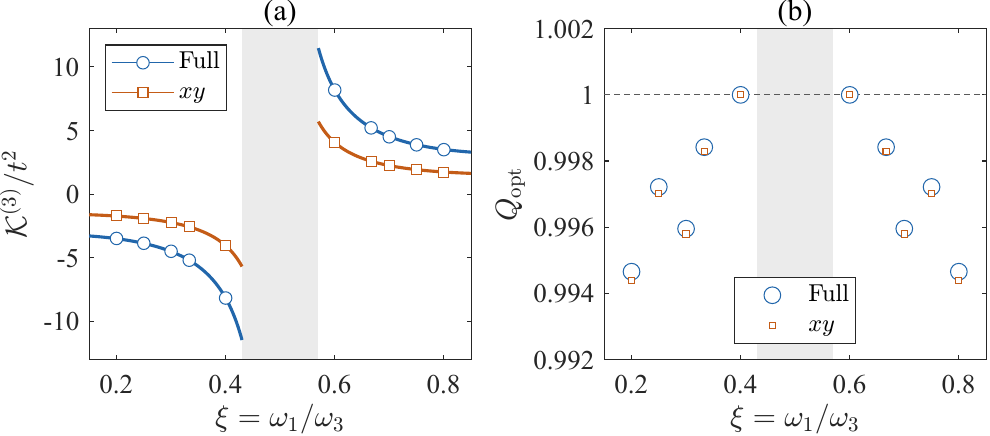}
		\caption{\textbf{Frequency-ratio dependence at fixed sum frequency.}
			(a) Analytic full and two-current responses (lines) and band-resolved
			TDSE estimates (circles and squares).
			(b) Corresponding DD-charge estimates; the dashed line denotes
			$\DD=+1$ and the shaded interval is not sampled.
			Both panels use $t_x=t_y=t$, $\omega_3/t=0.4$ and
			$T_{\rm lab}t/\hbar=6400$. Independent TDSE integrations are performed
			at $\xi=0.20,0.25,0.30,1/3,0.40$; the right-hand points follow
			by exchanging the two lower-frequency slots.}
		\label{SM-fig:xiScan116}
	\end{figure}

	\paragraph*{Frequency-ratio dependence.}
	Exchanging the lower frequencies reverses the injection response but
	leaves the projection factor and DD charge unchanged
	[Eqs.~\eqref{SM-eq:w} and \eqref{SM-eq:Rcomb}]. The signed permutation sum
	changes sign exactly at equal peak amplitudes and zero phases.
	The cosine-tapered windows have detuning half-widths capped at
	$\omega_3/8$ and at $40\%$ of the nearest distinct terminal-resonance
	separation measured in the channel detuning.
	The full-response charge estimate is
	$Q_{\rm opt}^{\rm full}(T)=-\cK_{\rm full}^{(3)}(T)/[\pi^2\omega_3^2F(\xi)]$;
	the two-current estimate is given by Eq.~\eqref{SM-eq:combined109}.
	At $\xi=1/4$, a flat-band two-quantum difference-frequency resonance
	coincides with the upper-band sum-frequency shell; band-resolved
	integration excludes its transient contribution. Both charge estimates agree with unity
	within $0.6\%$ (SFig.~\ref{SM-fig:xiScan116}); the intermediate resonance
	at $\xi=1/2$ is excluded.
	
	\paragraph*{Drive strength and population signal.}\phantomsection\label{SM-subsec:signal156}
	The local signal estimates in \hyperref[app:finitePulse]{Appendix B of the Letter}
	use $\omega_3/t=0.4$, $T_{\rm lab}t/\hbar=1600$, $AT_{\rm lab}t/\hbar=0.60$, and the upper-band
	resonance $\bd/t=(0.1,0.1,0.1,0.1)$ with assignment $(\lambda_x,k_y,\lambda_y)$.
	The smaller intermediate detuning ($0.020t$ at $\xi=0.45$) enhances
	$|P_+^{[111]}|$ at the expense of spectral separation; this local signal
	does not quantify the integrated signal-to-noise ratio.
	
	\FloatBarrier
	
	\section{Four-band tensor monopoles and spectral dependence}
	\label{SM-sec:fourbandSM}
	\subsection{Hamiltonian and fixed band geometry}\label{SM-sec:zgp4band}
	To isolate spectral effects from band geometry, we consider the
	four-band tensor-monopole Hamiltonian of Ref.~\cite{SM-ZhuGoldmanPalumbo2020},
	\begin{align}
		H_a(\bd)&=\sum_{\mu=1}^{4}d_\mu\widetilde\Gamma_\mu(a)=H_0+aH_1,\label{SM-eq:zgpH}
	\end{align}
	where $	\widetilde\Gamma_1=\Gamma_{01}+a\Gamma_{10}$,
	$\widetilde\Gamma_2=\Gamma_{23}+a\Gamma_{32}$,
	$\widetilde\Gamma_3=\Gamma_{02}+a\Gamma_{20}$, and
	$\widetilde\Gamma_4=\Gamma_{13}+a\Gamma_{31}$.
	Here $a$ is a dimensionless spectral parameter ($0<a<1$),
	$\Gamma_{ij}=\sigma_i\otimes\sigma_j$, where
	$\sigma_{1,2,3}=(\sigma_x,\sigma_y,\sigma_z)$ are the Pauli
	matrices and $\sigma_0=I_2$ is the $2\times2$ identity.
	We consider a continuum tensor monopole with $d_\mu=v_\mu q^\mu$
	($v_\mu>0$ are cone slopes, no sum) and unit map degree.
	We focus on the full four-coordinate response, leaving the choice of
	physical momentum and control coordinates to a specific realization.
	The calculations below use $\bd$ as the continuum coordinates, with
	$\partial_\mu\equiv\partial/\partial d_\mu$.
	For $r=|\bd|>0$, the ordered spectrum is
	\begin{equation}
		(E_1,E_2,E_3,E_4)=r(-1-a,-1+a,1-a,1+a).
		\label{SM-eq:zgpenergies}
	\end{equation}
	The Hamiltonian obeys chiral symmetry $\{\Gamma_{33},H_a\}=0$.
	Reordering the original four-component basis as $(1,4,2,3)$
	gives the chiral operator $\mathrm{diag}(I_2,-I_2)$.
	In this basis, the two components read
	\begin{align}
		H_0&=r\begin{pmatrix}0&U\\U^\dagger&0\end{pmatrix},\qquad
		H_1=r\begin{pmatrix}0&U\sigma_x\\\sigma_x U^\dagger&0\end{pmatrix},\notag\\
		U&=\frac1r\begin{pmatrix}d_1-\ii d_3&d_4-\ii d_2\\-d_4-\ii d_2&d_1+\ii d_3\end{pmatrix}\in SU(2).
		\label{SM-eq:fourChiral159}
	\end{align}
	It follows that $[H_0,H_1]=0$ and $H_0^2=H_1^2=r^2 I_4$.
	Let $s_0,s_1=\pm1$ denote the eigenvalues of $H_0/r$ and $H_1/r$,
	respectively. The rank-one joint projectors are
	\begin{equation}
		P_{s_0,s_1}=\tfrac14(I_4+s_0H_0/r)(I_4+s_1H_1/r),
		\label{SM-eq:zgpjointprojectors}
	\end{equation}
	with $(s_0,s_1)=(-,-),(-,+),(+,-),(+,+)$ corresponding to
	bands $n=1,2,3,4$. Set $\varsigma=s_0s_1$ and let $\bm v_{\varsigma}$
	be the normalized eigenvector of $\sigma_x$ with eigenvalue $\varsigma$.
	A normalized joint eigenframe is
	\begin{equation}
		|u_{s_0,s_1}\rangle=\frac1{\sqrt2}\begin{pmatrix}s_0U\bm v_{\varsigma}\\\bm v_{\varsigma}\end{pmatrix},\qquad
		\bm v_{\varsigma}=\frac1{\sqrt2}\begin{pmatrix}1\\\varsigma\end{pmatrix}.
		\label{SM-eq:fourEigen159}
	\end{equation}
	The corresponding energy is $E_{s_0,s_1}=r(s_0+as_1)$.
	Changing $a$ changes these energies but not the joint eigenstates.
	Thus the individual-band projectors $P_n=|u_n\rangle\langle u_n|$
	and the half-filled projector $P_1+P_2=(I_4-H_0/r)/2$ are independent
	of $a$. In particular, the lowest-band quantum geometric tensor (QGT),
	\begin{equation}
		Q^{(1)}_{\mu\nu}=\Tr(P_1\partial_\mu P_1\partial_\nu P_1)=\sum_{m\ne1}\mathcal A^{1m}_\mu\mathcal A^{m1}_\nu,
		\label{SM-eq:zgpquarterQGT}
	\end{equation}
	is independent of $a$ although the transition energies change.
	At $\bd=r\bm e_4$, where $\bm e_4$ is the fourth coordinate unit vector,
	its independent nonzero entries are $Q_{11}^{(1)}=Q_{22}^{(1)}=1/(2r^2)$,
	$Q_{33}^{(1)}=1/(4r^2)$, and $Q_{12}^{(1)}=-\ii/(2r^2)$
	[SFig.~\ref{SM-fig:quartercompare}(b)].
	
	\subsection{Tensor Berry curvature and interband three-forms}
	\label{SM-subsec:fourBandSign72}
	The eigenframe in Eq.~\eqref{SM-eq:fourEigen159} is in the reference
	gauge of Eq.~\eqref{SM-eq:referenceConnection178}, with the reference orbital
	$|e_n\rangle=(0,0,1,0)^T$ in the reordered basis
	($\langle e_n|u_n\rangle=1/2$, so $\vartheta_n=0$).
	For bands $n=1,2$, set $z=s_0U\bm v_{\varsigma}$.
	Using the spinor parametrization in Eq.~\eqref{SM-eq:fgphase57} and the
	tensor potentials in Eq.~\eqref{SM-eq:fgpatch57} with $\kappa_n=-2$, we obtain
	\begin{equation}
		\cH^{(n)}=-2\overline{\mathcal A}^n\wedge\mathcal F^n=-\tfrac12\dd\alpha\wedge\dd\zeta\wedge\dd\beta.
		\label{SM-eq:fourCS159}
	\end{equation}
	Explicitly, the spinor is
	\begin{equation}
		z=\frac{s_0}{\sqrt2r}\begin{pmatrix}d_1+\varsigma d_4-\ii(d_3+\varsigma d_2)\\\varsigma d_1-d_4+\ii(\varsigma d_3-d_2)\end{pmatrix}.
		\label{SM-eq:fourZ159}
	\end{equation}
	The map from $\widehat{\bm d}$ to
	$(\operatorname{Re}z_1,-\operatorname{Im}z_1,\operatorname{Re}z_2,-\operatorname{Im}z_2)^T$
	is orthogonal with determinant $-1$. This orientation reversal cancels
	the minus sign in Eq.~\eqref{SM-eq:fourCS159}, giving
	\begin{equation}
		\cH^{(1)}=\cH^{(2)}=\mathcal V_{\rm out},
		\label{SM-eq:zgpquarterV3}
	\end{equation}
	where $\mathcal V_{\rm out}$ is the angular three-form defined in
	Eq.~\eqref{SM-eq:H3}. Its normalized flux gives the map degree. Thus
	\begin{equation}
		\begin{aligned}
			\DD^{(1)}&=\DD^{(2)}=\deg(\widehat{\bm d}),\\
			\DD^{\rm occ}&\equiv\DD^{(1)}+\DD^{(2)}=2\deg(\widehat{\bm d}),
		\end{aligned}
		\label{SM-eq:4bandSgnDD72}
	\end{equation}
	consistent with Ref.~\cite{SM-ZhuGoldmanPalumbo2020}.
	For a linear node with nonzero velocities, the degree is
	$\operatorname{sgn}(v_1v_2v_3v_4)$, equal to $+1$ for our choice.
	The occupied-band charge $\DD^{\rm occ}$ is the sum of two Abelian
	charges, not an invariant defined from the rank-two projector alone.
	
	\paragraph*{Algebraic relation to interband three-forms.}
	It is convenient to relabel the eigenstates in Eq.~\eqref{SM-eq:fourEigen159}
	by $(s_0,\varsigma)$, since $s_1=s_0\varsigma$.
	In this reference eigenframe, the full Berry connection is
	\begin{equation}
		\mathcal A^{(s_0,\varsigma)(s'_0,\varsigma')}=
		\frac{\ii s_0s'_0}{2}\bm v_{\varsigma}^\dagger U^\dagger\dd U\,\bm v_{\varsigma'}.
		\label{SM-eq:fourConnection178}
	\end{equation}
	For a band $n=(s_0,\varsigma)$, its chiral partner is
	$\bar n=(-s_0,\varsigma)$.
	Label the remaining bands by $p=(s_0,-\varsigma)$ and
	$\bar p=(-s_0,-\varsigma)$, which form the other chiral pair.
	The two chiral pairs are $(1,4)$ and $(2,3)$, with opposite energies
	within each pair. Eq.~\eqref{SM-eq:fourConnection178} gives
	\begin{align}
		\mathcal A^{\bar n n}&=\mathcal A^{n\bar n}=-\mathcal A^n,&
		\mathcal A^{p\bar n}&=-\mathcal A^{pn},\notag\\
		\mathcal A^{n\bar p}&=-\mathcal A^{np},&
		\mathcal A^{\bar p n}&=-\mathcal A^{pn}.
		\label{SM-eq:fourChiralRelations178}
	\end{align}
	In Eq.~\eqref{SM-eq:berryCompleteness178}, the chiral-partner term vanishes
	since $\mathcal A^{n\bar n}\wedge\mathcal A^{\bar n n}=0$,
	and the $p,\bar p$ terms are equal. Hence
	$\mathcal F^n=2\ii\mathcal A^{np}\wedge\mathcal A^{pn}$ and
	\begin{align}
		\tau_{np\bar n}=\operatorname{Re}[\ii\mathcal A^{np}\wedge\mathcal A^{p\bar n}\wedge\mathcal A^{\bar n n}]
		=\ii\mathcal A^n\wedge\mathcal A^{np}\wedge\mathcal A^{pn}
		=\tfrac12\mathcal A^n\wedge\mathcal F^n.
		\label{SM-eq:fourTriangleExample173}
	\end{align}
	The same identity holds for $\tau_{n\bar p\bar n}$.
	For $\tau_{np\bar p}$, use the permutation symmetry of $\tau$ and apply the identity
	with $p$ as the initial band index. Since $\Tr(U^\dagger\dd U)=0$
	and $\bm v_+,\bm v_-$ form an orthonormal basis,
	$\mathcal A^p=-\mathcal A^n$ and $\mathcal F^p=-\mathcal F^n$,
	whereas chiral partners share the same diagonal connection.
	The Chern--Simons forms are therefore identical for all four bands.
	Returning to the general band-index notation, for any three distinct
	bands $n,m,p$ the triangles satisfy
	$\tau_{nmp}=\mathcal A^n\wedge\mathcal F^n/2$ in this reference frame.
	Together with Eqs.~\eqref{SM-eq:fourCS159} and \eqref{SM-eq:zgpquarterV3}, this gives
	\begin{equation}
		\tau_{nmp}=-\tfrac14\mathcal V_{\rm out},\qquad
		\cH^{(n)}=-\tfrac23\sum_{\substack{m,p\ne n\\m\ne p}}\tau_{nmp},\quad n=1,2.
		\label{SM-eq:zgpquartergeometry}
	\end{equation}
	The sum contains six ordered pairs. The final identities are gauge invariant and independent of $a$. In an arbitrary Bloch gauge, the common triangle is $\overline{\mathcal A}^n\wedge\mathcal F^n/2$, as in Eq.~\eqref{SM-eq:generalTriangleCS179}. This follows from the special eigenframe structure, not from chiral symmetry alone. The injection response weights the triangles by Eq.~\eqref{SM-eq:generalw}.
	
	\subsection{Resonant response coefficients at quarter and half filling}
	\label{SM-subsec:zgpquarter}\label{SM-subsec:fourbandWeights}
	Quarter filling ($\nu_1=1$, $\nu_{2,3,4}=0$) selects the three
	absorption channels $1\to2,3,4$, whereas half filling
	($\nu_{1,2}=1$, $\nu_{3,4}=0$) selects the four channels $1,2\to3,4$.
	Let $e_n=E_n/r$, $c_{mn}=e_m-e_n$ and $b_{pn}=e_p-e_n$, with
	$\xi=\omega_1/\omega_3$ as in Sec.~\ref{SM-subsec:shell3}.
	The absorption gap is $\Delta_{mn}=c_{mn}r$ ($c_{mn}>0$),
	and the intermediate gaps are $\Delta_{pn}=b_{pn}r$ and
	$\Delta_{mp}=(c_{mn}-b_{pn})r$.
	For the five distinct absorption channels,
	\begin{equation}
		(c_{21},c_{31},c_{41},c_{32},c_{42})=(2a,2,2(1+a),2(1-a),2).
		\label{SM-eq:zgpCgap}
	\end{equation}
	Each absorption channel probes a resonant shell $\Sigma_{mn}$ of
	radius $r_{mn}=\omega_3/c_{mn}$ in $\bd$ space.
	The virtual sum includes both complementary bands irrespective of
	their occupations; the net injection rate is weighted by $\nu_n-\nu_m$.
	On resonance ($\omega_3=c_{mn}r$), define the dimensionless microscopic
	coefficient $C_{mn}$ from the kernel $T_{\mu;\nu\rho\sigma}^{mn}$
	[Eq.~\eqref{SM-eq:generalT}] in outward-oriented $\bd$ coordinates:
	\begin{equation}
		\operatorname{Re}[\epsilon^{\mu\nu\rho\sigma}T_{\mu;\nu\rho\sigma}^{mn}]=C_{mn}(a,\xi)/r.
		\label{SM-eq:zgpCdefinition}
	\end{equation}
	On resonance, Eqs.~\eqref{SM-eq:generalw} and \eqref{SM-eq:zgpquartergeometry}
	give the ambient three-form identity and the dimensionless spectral
	coefficient $f_{mn}$:
	\begin{align}
		\gamma^{mn}&=-\frac14\sum_{p\ne n,m}w^{mnp},\qquad
		\cG^{mn}=\gamma^{mn}\cH^{(n)},\label{SM-eq:fourAmbientMatch}\\
		f_{mn}(a,\xi)\equiv\frac{\gamma^{mn}}{\omega_3^2}=\frac{C_{mn}(a,\xi)}{c_{mn}^3}
		&=-\frac{1-2\xi}{4}\sum_{p\ne n,m}
		\frac{b_{pn}(c_{mn}-b_{pn})}
		{[b_{pn}-\xi c_{mn}][b_{pn}-(1-\xi)c_{mn}]}.
		\label{SM-eq:fourSpectralGeneral173}
	\end{align}
	The relation $C_{mn}=c_{mn}^3 f_{mn}$ follows from
	Eq.~\eqref{SM-eq:general4form}, using $\dd\Delta_{mn}=c_{mn}\dd r$,
	$\dd r\wedge\mathcal V_{\rm out}=r^{-3}\dd^4d$ and
	$\gamma^{mn}=\omega_3^2 f_{mn}=c_{mn}^2r^2 f_{mn}$.
	Thus $\gamma^{mn}$ sets the spectral weight of the curvature,
	$f_{mn}$ is its dimensionless form, and $C_{mn}$ characterizes the
	microscopic contraction (distinct from the cubic population coefficient
	in Sec.~\ref{SM-sec:measurementSM}).
	
\begin{figure}[!tbp]
		\centering\includegraphics[width=0.89\textwidth]{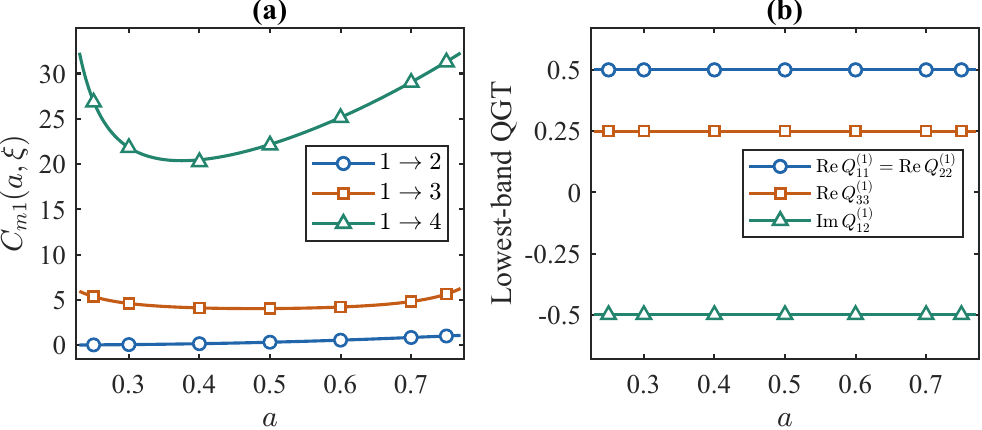}
		\caption{\label{SM-fig:quartercompare}\textbf{Spectral dependence of the four-band response at fixed band geometry.}
			(a) Analytic quarter-filled coefficients $C_{m1}=c_{m1}^3 f_{m1}$ (lines)
			and TDSE results extrapolated to the weak-drive limit (symbols) at
			$\omega_3=0.4$, $\xi=0.15$, and $T=25600$.
			(b) Analytic lowest-band QGT (lines) and QGT from numerical projector
			derivatives (symbols) at $\bd=\bm e_4$.
			Both panels use $a=0.25,0.30,0.40,0.50,0.60,0.70,0.75$.}
	\end{figure}

	For this spectrum $f_{31}=f_{42}$. SFig.~\ref{SM-fig:quartercompare}(a)
	compares the quarter-filled coefficients $C_{m1}$ with TDSE results.
	For $0<\xi<1$ and $\xi\ne1/2$, the intermediate-state resonances occur
	at $\xi=a,1-a$ for the $1\to3$ and $2\to4$ channels, and at
	$\xi=a/(1+a),1/(1+a)$ for the $1\to4$ channel (when these ratios
	lie in the allowed range). The $1\to2$ and $2\to3$ channels have no
	intermediate-state resonances in this interval. Away from these resonances,
	$f_{mn}(a,1-\xi)=-f_{mn}(a,\xi)$.
	Pulling back Eq.~\eqref{SM-eq:fourAmbientMatch} to the resonant shell gives
	\begin{equation}
		\cG^{mn}\big|_{\Sigma_{mn}}=\gamma^{mn}\cH^{(n)}\big|_{\Sigma_{mn}},\qquad
		\gamma^{mn}=\omega_3^2 f_{mn}(a,\xi).
		\label{SM-eq:fourShellMatch141}
	\end{equation}
	The general DD sum rule, Eq.~\eqref{SM-eq:bandResolvedSum175}, then gives
	the channel-resolved response before occupation weighting,
	\begin{equation}
		\cK_{mn}^{(3)}=2\pi^2\gamma^{mn}\DD^{(n)}
		=2\pi^2\omega_3^2 f_{mn}\DD^{(n)},
		\qquad n=1,2.
		\label{SM-eq:fourChannel159}
	\end{equation}
	Denote the total responses at quarter and half filling by
	$\cK_{[1]}^{(3)}=\sum_{m=2}^4\cK_{m1}^{(3)}$ and
	$\cK_4^{(3)}=\sum_{n=1}^2\sum_{m=3}^4\cK_{mn}^{(3)}$,
	respectively. Before using the equality of the occupied-band charges,
	the half-filled response is
	\[
	\cK_4^{(3)}=2\pi^2\omega_3^2\big[(f_{31}+f_{41})\DD^{(1)}
	+(f_{32}+f_{42})\DD^{(2)}\big].
	\]
	Since $\DD^{(1)}=\DD^{(2)}=\DD^{\rm occ}/2$ here, the quarter- and
	half-filled sum rules read
	\begin{align}
		F_1(a,\xi)&=f_{21}+f_{31}+f_{41},\label{SM-eq:zgpquarterF}\\
		\cK_{[1]}^{(3)}&=2\pi^2\omega_3^2F_1(a,\xi)\DD^{(1)},\label{SM-eq:zgpquarterDD}\\
		F_4(a,\xi)&=f_{31}+f_{41}+f_{32}+f_{42},\label{SM-eq:zgp4F}\\
		\cK_4^{(3)}&=\pi^2\omega_3^2F_4(a,\xi)\DD^{\rm occ}.\label{SM-eq:zgp4DDcal}
	\end{align}
	Unlike the three-band model, channels probing the same tensor Berry curvature
	can have opposite spectral weights. Changing the filling can thus reverse
	the response, and cancellation can occur despite nonzero DD charges
	(see \hyperref[app:fourband]{Appendix C of the Letter} for explicit examples).
	The conditions of Sec.~\ref{SM-subsec:generalsuff} apply; the nondegenerate
	formulas exclude $a=0,1$~\cite{SM-ZhuGoldmanPalumbo2020}.
	
	\FloatBarrier
	
	\subsection{Numerical validation and physical-current projection}
	\label{SM-subsec:fourbandResidual64}
	\paragraph*{Physical-current projection.}
	As in the three-band model, the physical-current projection depends on
	the realization. For an invertible linear embedding with $D_{\rm phys}$
	physical momentum directions, Eq.~\eqref{SM-eq:universalLinearProjection}
	applies under the conditions of Sec.~\ref{SM-sec:projSM}:
	\begin{equation}
		\cK_{[1]}^{\rm phys}=\frac{D_{\rm phys}}{4}\cK_{[1]}^{(3)},\qquad
		\cK_4^{\rm phys}=\frac{D_{\rm phys}}{4}\cK_4^{(3)}.
		\label{SM-eq:zgpPhysical34}
	\end{equation}
	Nonlinear embeddings require their own projection factors. Below we
	calculate the full four-coordinate response.
	
	\paragraph*{Stationary response.}
	Microscopic shell integration as in Sec.~\ref{SM-sec:dysonSM} reproduces
	the five channel responses in Eq.~\eqref{SM-eq:fourChannel159}.
	At zeros of $F_1$ or $F_4$, individual channels with nonzero spectral
	weights can still probe the initial-band DD charges.
	
	\paragraph*{Finite-pulse response.}\phantomsection\label{SM-subsec:fourPulse163}
	Following Secs.~\ref{SM-sec:measurementSM} and \ref{SM-sec:dysonSM}, we evolve
	each initially occupied band separately and sum the selected
	occupied-to-empty channels. Transitions between occupied bands need not
	cancel at finite $T$ but have zero secular occupation weight.
	
	The $SU(2)$ action $U\mapsto LU$ ($L\in SU(2)$) in
	Eq.~\eqref{SM-eq:fourChiral159} conjugates $H_a$ by $\mathrm{diag}(L,I_2)$
	and induces orientation-preserving rotations acting transitively on $S^3$.
	The Levi-Civita contraction of the cubic response is thus constant on each
	sphere. Its angular integral equals $2\pi^2$ times its value at $\bd=r\bm e_4$,
	where only the fourth gap derivative is nonzero. Hence six input
	permutations suffice for the weak-drive cubic coefficient.
	
	We use the cosine-tapered windows of Sec.~\ref{SM-sec:dysonSM}, with
	detuning half-width $b_{mn}^{\rm win}$ capped at $0.04$ and at $40\%$
	of the nearest distinct terminal-resonance separation measured in
	$\Delta_{mn}$, including emission. The weak-drive extrapolation uses
	$AT=0.075,0.15$, with $A$ the drive scale in $\bd$ coordinates and $T$
	the reduced pulse duration. The scan parameters are given in
	SFig.~\ref{SM-fig:quartercompare} and Fig.~\ref{fig:fourPulse163} of
	the Letter.
	
	For the unit-degree monopole, the finite-pulse coefficients in
	SFig.~\ref{SM-fig:quartercompare}(a) are
	\[
	C_{m1}(T)=\frac{c_{m1}^3\cK_{m1}^{(3)}(T)}{2\pi^2\omega_3^2},
	\]
	where $\cK_{m1}^{(3)}(T)$ sums the signed contributions in
	Eq.~\eqref{SM-eq:TDSEchannelUnified}. These approach $C_{m1}(a,\xi)$
	as $T\to\infty$. For the narrow $1\to4$ resonance at $a=0.4$,
	doubling $T$ from $25600$ to $51200$ reduces the relative deviation
	from $1.13\%$ to $0.56\%$; quadrature and time-step refinements at
	fixed $T$ give much smaller changes. The QGT in
	SFig.~\ref{SM-fig:quartercompare}(b) is obtained from numerical projector
	derivatives using Eq.~\eqref{SM-eq:zgpquarterQGT}.
	\begin{samepage}
		The finite-pulse DD-charge estimates are
		\begin{equation}
			Q_{\rm opt}^{[1]}(T)=\frac{\cK_{[1]}^{(3)}(T)}
			{2\pi^2\omega_3^2F_1(a,\xi)},\qquad
			Q_{\rm opt}^{\rm occ}(T)=\frac{\cK_4^{(3)}(T)}
			{\pi^2\omega_3^2F_4(a,\xi)}.
			\label{SM-eq:fourFiniteCharges173}
		\end{equation}
		For nonzero spectral factors, these approach $\DD^{(1)}=1$ and
		$\DD^{\rm occ}=2$, respectively [Fig.~\ref{fig:fourPulse163}
		of the Letter].
	\end{samepage}
	
	\FloatBarrier
	
	\begingroup
	\renewcommand{\bibpreamble}{\raggedright\interlinepenalty=10000\relax}
	\makeatletter
\let\@FMN@list\@empty
\let\SMoriginalLabel\label
\renewcommand{\label}[1]{\SMoriginalLabel{SM-#1}}
\renewcommand{\NAT@bibsetnum}[1]{\setlength{\topsep}{\z@}\NATx@bibsetnum{31}}
\makeatother

	\endgroup


\begin{thebibliography}{99}
\bibitem{NoteGauge131} For the lowest band of the chiral three-band model, $\cH=2\overline{\mathcal A}^{-}\wedge\mathcal F^-$, where $\overline{\mathcal A}^{n}=\mathcal A^n+\dd\vartheta_n$, $\vartheta_n=\arg\langle e_n|u_n\rangle$ for the specified reference orbital, and $\mathcal F^n=\dd\mathcal A^n$. In the reference gauge, $\overline{\mathcal A}^{n}=\mathcal A^n$. The tensor curvature $\cH=\dd B$ is invariant under $B\mapsto B+\dd\xi_-$; see SM Secs.~\ref{SM-subsec:generalsuff} and \ref{SM-subsec:fixedGaugeSM}.
\bibitem{NotePhase131} The signed average is $\Delta j^{[111]}=\sum_{s_1,s_2,s_3=\pm1}s_1s_2s_3\Delta j(s_1 A_1,s_2 A_2,s_3 A_3)/8$; the factor 8 in $I^{(3)}$ converts peak to Fourier amplitudes. Sign cycling alone does not select a unique frequency
	combination; see SM Sec.~\ref{SM-sec:measurementSM} (phase cycling and spectral selection).
\end{thebibliography}
\end{document}